\documentclass[pdflatex,sn-nature]{sn-jnl}% 
\usepackage{graphicx}%
\usepackage{multirow}%
\usepackage{amsmath,amssymb,amsfonts}%
\usepackage{amsthm}%
\usepackage{mathrsfs}%
\usepackage[title]{appendix}%
\usepackage{xcolor}%
\usepackage{textcomp}%
\usepackage{manyfoot}%
\usepackage{booktabs}%
\usepackage{algorithm}%
\usepackage{algorithmicx}%
\usepackage{algpseudocode}%
\usepackage{listings}%
\usepackage{array}       
\usepackage{makecell}
\usepackage{subcaption}
\usepackage{longtable}   
\usepackage{float}
\usepackage{placeins}

\theoremstyle{thmstyleone}%

\theoremstyle{thmstyletwo}%

\theoremstyle{thmstylethree}%

\begin{document}
\title[High-density, conformable temporary tattoo electrodes enable decoding hand gestures from intrinsic hand muscles]{High-density, conformable temporary tattoo electrodes enable decoding hand gestures from intrinsic hand muscles}

\author[1]{\fnm{Valentina} \sur{Giannotti}}\email{valentina.giannotti@santannapisa.it}

\author[1]{\fnm{Leonardo} \sur{Magnolfi}}\email{leonardo.magnolfi@santannapisa.it}

\author[1]{\fnm{Marina} \sur{Galliani}}\email{marina.galliani@santannapisa.it}

\author[2]{\fnm{Dario} \sur{Farina}}\email{d.farina@imperial.ac.uk}

\author[1]{\fnm{Francesco} \sur{Greco}}\email{francesco.greco@santannapisa.it}

\author*[3]{\fnm{Deren Y.} \sur{Barsakcioglu}}\email{dyuba@dtu.dk}
\equalcont{These authors contributed equally to this work.}

\author*[1]{\fnm{Laura M.} \sur{Ferrari}}\email{laura.mferrari@santannapisa.it}
\equalcont{These authors contributed equally to this work.}

\affil[1]{\orgdiv{The Biorobotics Institute}, \orgname{Scuola Superiore Sant’Anna}, \orgaddress{\city{Pontedera}, \postcode{56025}, \country{Italy}}}

\affil[2]{\orgdiv{Department of Bioengineering}, \orgname{Imperial College London}, \orgaddress{\city{London}, \postcode{W12 0BZ}, \country{U.K.}}}

\affil[3]{\orgdiv{DTU Engineering Technology}, \orgname{Technical University of Denmark}, \orgaddress{\city{Ballerup}, \postcode{2750}, \country{Denmark}}}

\abstract{The coordinated activation of the intrinsic hand muscles enables the precise force control required for fine manipulation. However, recording their electrophysiological activity non-invasively remains challenging because of their small size, anatomical depth, and close spatial arrangement. The difficulty is further amplified during hand movements, when the skin undergoes substantial bending, stretching, and wrinkling, causing conventional surface electrodes to shift, lose contact, or bridge multiple muscles. Consequently, the bulk, rigidity, and limited conformability of traditional electrode arrays make them poorly suited for stable, muscle-specific recordings during dynamic hand movements, despite recent advances in flexible sensor technologies. Here, we present dry temporary tattoo electrode (TTE) arrays for high-density surface electromyography (HD-sEMG) that enable recording from the intrinsic hand musculature. We further show the decoding of 12 hand gestures under both dynamic and isometric conditions based on these recordings. Designed for both the palmar and dorsal surfaces of the hand, the arrays have a thickness of approximately 5 \textmu m, enabling conformal skin contact with minimal obtrusiveness. Using palmar and dorsal TTE arrays, we acquired a dataset from 17 participants and achieved median gesture classification accuracies of up to 97.5\% and 99.9\% under dynamic and isometric conditions, respectively. In one participant, HD-sEMG recordings enabled the reconstruction of 15 joint angles, with a median normalised mean absolute error (NMAE) of approximately 5.3\%.
These results open new avenues for studying hand biomechanics and neuromechanical control, and support the development of unobtrusive human–machine interfaces and control systems for assistive devices.}


\maketitle
\section{Introduction}\label{intro}
The hand is one of the most complex regions of the human body, capable of a wide range of articulated movements and manipulations. Dexterous manipulation is essential for daily activities and interaction with the surrounding environment \cite{bib1}. Tasks such as grasping and holding objects rely on the synergistic activation of extrinsic and intrinsic hand muscles \cite{bib2}. Extrinsic muscles are located in the forearm’s anterior and posterior compartments, whereas the small, architecturally complex intrinsic muscles lie within the hand’s osseofascial compartments \cite{bib3,bib4}. Intrinsic muscles balance the large excursions generated by extrinsic muscles, ensuring stability and fine control of hand movements \cite{bib5}.

\noindent Despite their central role in dexterity, access to intrinsic muscle activity during natural hand movements is limited. The anatomical complexity of the hand and the small size of these muscles pose substantial challenges to conventional surface electromyography (sEMG) 
technologies \cite{lara_muscle-specific_2022}. Conventional monopolar or bipolar Ag/AgCl electrodes are bulky, limiting hand signal acquisition to fewer than 12 bipolar channels \cite{adewuyi_analysis_2016, li_quantifying_2010}. High-density arrays increase spatial sampling, but maintaining contact with the skin stretching and wrinkling during movement remains challenging \cite{hu_finger_2022, lara_muscle-specific_2022, yang_stretchable_2024}. Hu et al. used skin abrasion and conductive paste together with a thermoplastic support that held the palm in a fixed shape to prevent electrode detachment during finger movements \cite{hu_finger_2022}. Lara et al. developed muscle-specific arrays with 41 bipolar channels. In this proof-of-concept study involving five participants, the authors documented an accuracy of 92.2\% for 10 gestures \cite{lara_muscle-specific_2022}. Their arrays combined a 100~\textmu m substrate with a 120~\textmu m adhesive layer and required skin preparation and conductive paste; prolonged movement or excessive sweating necessitated repositioning to restore electrode-skin contact. This study was done only under isometric conditions, avoiding free-moving hands.

\noindent Besides the few reported studies, EMG-based hand decoding has predominantly relied on extrinsic muscle recordings from the forearm \cite{atzori_electromyography_2014, geng_gesture_2016, malesevic_database_2021}. Geng et al. achieved 99.5\% within-subject classification accuracy for 8 maintained gestures in 18 participants \cite{geng_gesture_2016}. Continuous kinematic reconstruction has also been demonstrated. Ngeo et al. estimated 15 finger joint angles during individual and combined finger flexion and extension in 10 participants, with the wrist and arm held in a fixed position. Mean Pearson correlation coefficients ($\rho$) ranged between 0.73 and 0.85, from distal to proximal joints
\cite{ngeo_estimation_2014}. 
Quivira et al. reconstructed hand pose during repeated finger flexions and a spherical grasp in 7 participants, reporting within-subject mean angular root mean squared error (RMSE) values of approximately 6--15$^\circ$ \cite{quivira_translating_2018}.

\noindent Most of these studies have been conducted under highly controlled experimental conditions, involving isometric contractions, sustained hand postures, or isolated finger movements performed while the wrist and forearm remained stationary. Capturing intrinsic muscle coordination as finger articulation combines with whole-hand movement is a technological bottleneck, requiring dense palmar and dorsal sensing that maintains skin contact without constraining motion.

\begin{figure}[H]
    \centering    \includegraphics[width=\linewidth]{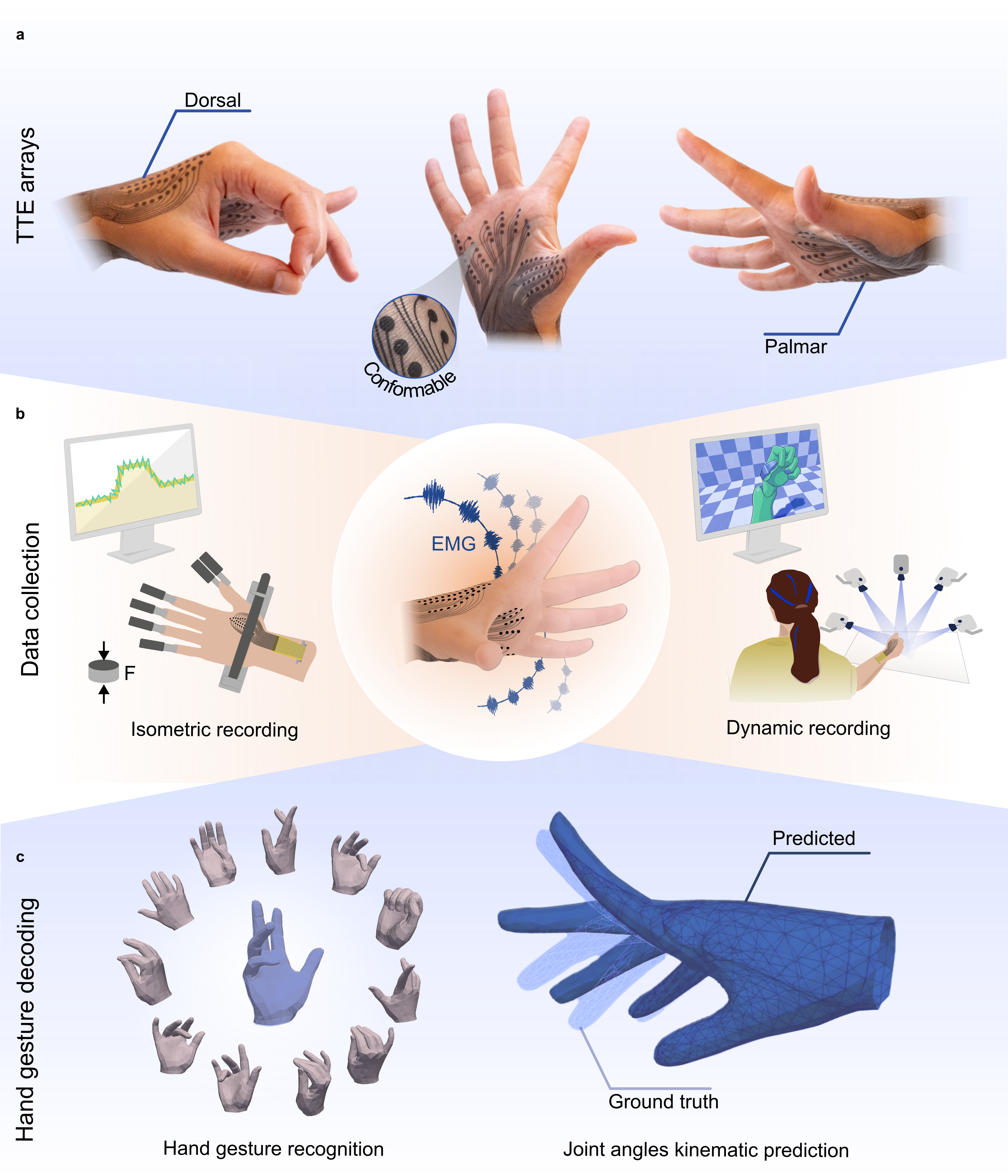}
    \caption{\textbf{The study overview.} \textbf{a}, Temporary tattoo electrode (TTE) arrays on the hand with both dorsal and palmar arrays. \textbf{b}, The isometric and dynamic conditions of the high-density surface electromyography (HD-sEMG) dataset. (left) isometric recording with force data (F), (right) dynamic recording with markerless motion capture. \textbf{c}, Hand gesture decoding. (left) Hand gesture recognition with the classification of 12 gestures, (right) Kinematic regression of dynamic tasks with the 3D hand models reconstructed from the ground-truth (light blue) and predicted (dark blue) joint angles.}
    \label{fig:fig_cover}
\end{figure}

\noindent To address this challenge, we developed ultra-thin temporary tattoo electrode (TTE) arrays for high-density recording during unconstrained three-dimensional hand movements (Fig.~\ref{fig:fig_cover}a). The arrays combine a soft, dry interface with anatomically tailored palmar and dorsal layouts. They are entirely polymeric, with polymer poly(3,4-ethylenedioxythiophene):polystyrene sulfonate (PEDOT:PSS) electrodes and conductive tracks screen-printed onto a transferable tattoo substrate. Once transferred, their thickness of around 5~\textmu m enables intimate conformal contact with the skin \cite{jeong_materials_2013} without any movement obstruction.

\noindent Using these arrays, we acquired high-density surface electromyography (HD-sEMG) from 17 participants during dynamic and isometric tasks (Fig.~\ref{fig:fig_cover}b) and decoded 12 hand gestures, with median repetition-wise accuracies reaching 97.5\% (dynamic) and 99.9\% (isometric). 

\noindent In one participant, we reconstructed the trajectories of 15 finger joints from TTE recordings during unconstrained dynamic hand movements (Fig.~\ref{fig:fig_cover}c). Using concurrent markerless motion capture as the reference, the bidirectional gated recurrent unit (BiGRU) model achieved a median normalised mean absolute error (NMAE) of 5.3\%. To compare our results with earlier work, we calculated performance using each study's metric definitions and aggregation procedure \cite{ngeo_estimation_2014,quivira_translating_2018}. In this participant, pooled correlations ($\rho = 0.90$--$0.93$) were higher and angular RMSE ($7.1^\circ$) was lower than the corresponding values reported in those studies.

\noindent Together these results connect spatially resolved intrinsic muscle activity to both discrete gestures and continuous hand kinematics. The ability to decode both gesture and joint trajectories directly from the moving hand opens new avenues for studying the biomechanics of dexterous control and for developing unobtrusive human–machine interfaces.

\section{Results}\label{results}
\subsection{Temporary tattoo electrode arrays}\label{tt_array}

\subsubsection{Design and fabrication strategy}\label{strategy}
Starting from the anatomy of the human hand, we developed three TTE arrays for HD-sEMG (Fig.~\ref{fig:fig_TTE_results}a).
These comprised one dorsal array with 32 electrodes of 3 mm diameter (D32) and two palmar arrays, one with 48 electrodes of 5 mm diameter (P48) and one with 64 electrodes of 3 mm diameter (P64).
The D32 targeted the first dorsal interosseous (FDI) muscle, while the P48 and P64 targeted the thenar, hypothenar, and lumbrical muscles. The inter-electrode distance (IED) was 5 mm for D32 and P64, and 7 mm for P48.

\noindent TTE arrays were printed onto commercial temporary tattoo paper, a low-cost polymeric transferable substrate, that has already been successfully employed in different electrophysiological recordings \cite{ferrari_temporary_2020}. The electrodes were fabricated by screen printing  (Fig.~\ref{fig:fig_TTE_results}b), a high-throughput technique suitable for scalable and customisable production of printed electronics \cite{gong_recent_2022, soukup_organic_2012}. The conductive polymer PEDOT:PSS was used as functional material to fabricate both the electrodes and the printed tracks connecting the electrodes to the interconnections. 
A laser-patterned, skin-safe acrylic glue sheet (i.e. containing a hole in correspondence with each electrode) was applied on top of the array to improve adhesion and define the electrode areas in direct contact with the epidermis.
Establishing mechanically stable and reliable interconnections between thin, conformable epidermal devices and rigid, bulky external acquisition systems often represents a challenge in epidermal electronics \cite{taccola_toward_2021, ferrari_temporary_2020}, \textit{de facto} limiting their adoption in dynamic tasks and thus in real-life scenarios. For this reason, custom-designed flexible while reliable interconnections were realised, consisting of laser-scribed Ag tracks supported on a thin polyimide sheet.
The interconnections, complemented with an ad hoc 3D printed connector, enable the connection of TTE arrays to the external acquisition system \cite{koutsoftidis_myolink_2022} (Fig.~\ref{fig:fig_TTE_results}c).
\noindent Once assembled, TTE arrays were transferred on the skin by dissolving the sacrificial layer upon wetting with water the back of the temporary tattoo paper. 
\noindent The architecture of TTE arrays combined ease of application and mechanical conformability while minimising relative electrode–skin movement and the physical constraints associated with conventional electrode setups. The monolithic design allowed a large number of electrodes to be positioned simultaneously with high reproducibility. Finally, the optical transparency of the arrays enabled unobstructed visualisation of the hand during motion capture, allowing markerless tracking and extraction of ground-truth joint angles without interfering with natural movement.

\subsubsection{Electrode array characterisation}\label{tt_characterization}
TTEs were characterised in terms of their thickness and signal quality. 
\noindent The thickness of the bare temporary tattoo paper is 3.22 $\pm$ 0.96 \textmu m, while the substrate with the printed electrodes is 5.39 $\pm$ 1.05 \textmu m thick, in agreement with what we previously observed \cite{ferrari_temporary_2020}.
The thickness of TTEs is a key feature to achieve conformability. Indeed, although temporary tattoo paper is not intrinsically stretchable, its low thickness reduces flexural rigidity \cite{jeong_materials_2013, ferrari_ultraconformable_2021}, allowing TTEs to conform to the skin and follow its deformation during movements. 
The TTEs’ ultrathin design and material composition confer breathability \cite{galliani_breathability_2025}, thereby reducing sweat accumulation, skin irritation, detachment, and signal degradation commonly associated with conventional electrodes. \\
 
\noindent TTEs were also characterised by evaluating the effect of electrode size, comparing 3 mm and 5 mm diameters. This analysis was part of preliminary studies conducted prior to the dataset collection, to evaluate signal quality of TTEs (Supplementary Table 1).  
All the results are reported as median [Q1, Q3], where Q1 and Q3 represent the 25th and 75th percentiles, respectively.
TTEs with 5 mm diameters exhibited a higher signal to noise ratio (SNR), reaching 32.9 [25.5, 36.6] dB compared to the 24.8 [19.3, 25.1] dB obtained with 3 mm diameters. This result can be attributed to the larger electrode contact area, which increases the capacitive coupling at the electrode-skin interface and thus reduces the electrode-skin impedance \cite{ferrari_capacitive_2021}. 
On the other hand, the 3 mm diameter allows the integration of a larger number of electrodes and increases the spatial resolution of the array \cite{ibanez_effect_2017}. For this reason, we included both diameters in the three designs, combining the advantages of signal quality and spatial resolution (Fig.~\ref{fig:fig_TTE_results}a).\\

\subsubsection{Activation heatmaps}
\begin{figure}[H]
    \centering
    \includegraphics[width=1\linewidth]{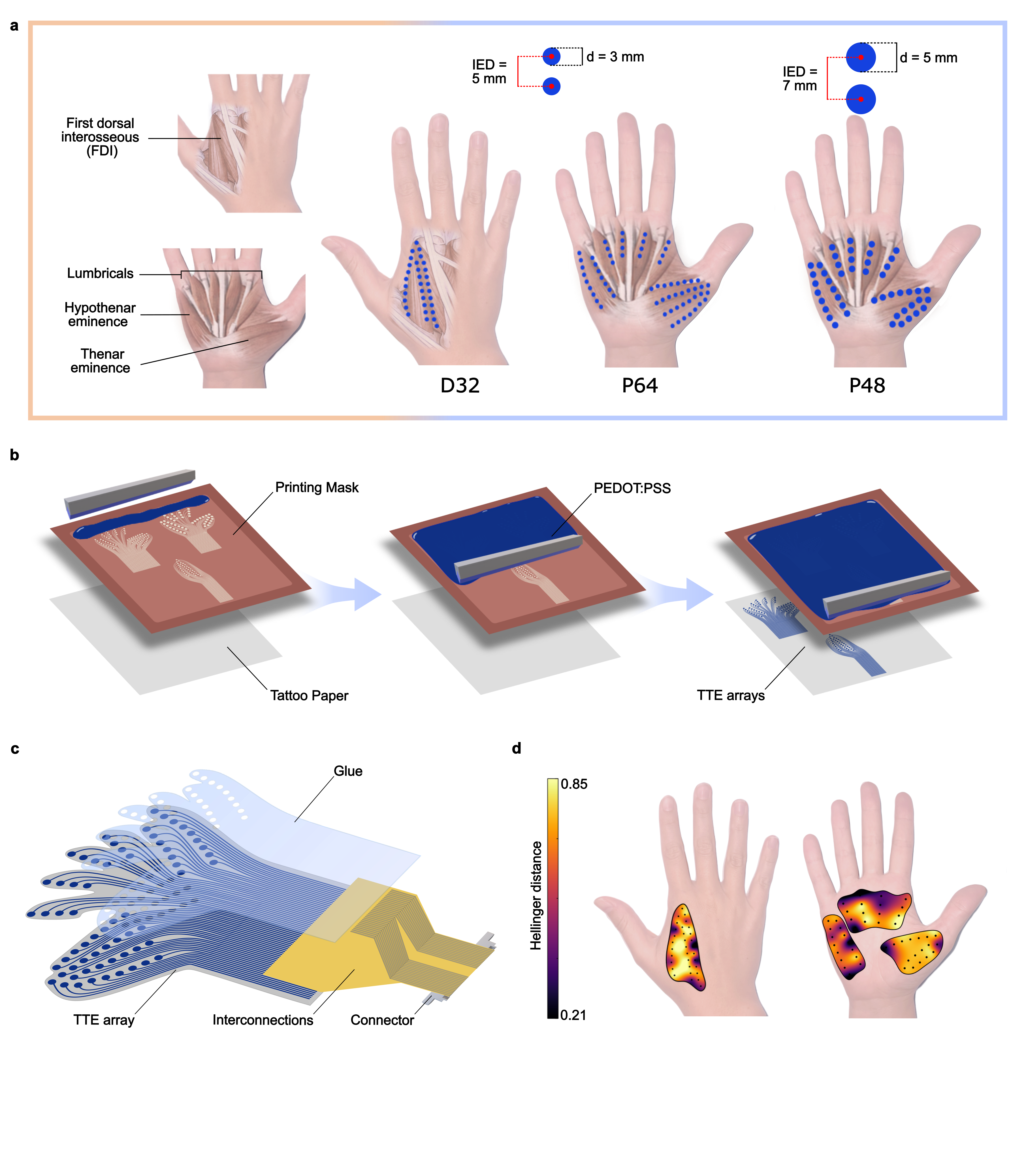}
    \caption{\textbf{TTE array design and fabrication.} \textbf{a}, The design rationale of the three TTE arrays (D32, P64, and P48) with the highlighted reference muscles on the dorsal and palmar sides of the hand. \textbf{b}, The printing process. Temporary tattoo paper is used as substrate, on top of which a screen-printable paste of the conductive polymer PEDOT:PSS is printed through a dedicated screen mesh mask. \textbf{c}, Assembly of printed TTEs with the glue layer and Ag/polyimide interconnections. An ad hoc 3D-printed connector for the specific acquisition system completes the assembly. \textbf{d}, Heatmaps of per-channel Hellinger distances between EMG-envelope distributions at rest and during tripod pinch in a participant wearing P48 and D32. Higher values indicate greater task-related changes in muscle activity across the palmar and dorsal recording sites.} 
    \label{fig:fig_TTE_results}
\end{figure}

Spatial activation patterns during tripod pinch were mapped in a representative participant wearing P48 and D32 (Fig.~\ref{fig:fig_TTE_results}d). For each channel, the Hellinger distance between resting and task EMG envelope distributions was computed and mapped onto the corresponding electrode location. This dimensionless metric ranges from 0 to 1, with higher values indicating greater changes in activity relative to rest.

\noindent Across the two arrays, Hellinger distances ranged from approximately 0.21 to 0.85. The palmar map showed a heterogeneous pattern, with localised peaks in the lumbrical region corresponding to the index and middle fingers, consistent with their involvement in the tripod pinch. Lower values were observed over the hypothenar region than over the thenar and central palmar regions. The dorsal map showed a single, spatially continuous region of increased activity over the FDI.

\noindent These maps reveal distinct palmar and dorsal activation patterns consistent with the coordinated recruitment of intrinsic hand muscles during a functional grasp. The spatial detail captured by the TTE arrays provides a basis for investigating the muscle synergies underlying hand movements.

\subsection{Dataset of intrinsic hand muscle activity} \label{data_set}
To the best of our knowledge, this is the largest HD-sEMG dataset specifically targeting the intrinsic hand musculature, with 17 participants (28.8$\pm$3.9 years old; 7 males and 10 females) and a maximum of 96 electrodes per recording. 

\begin{figure}[H]
    \centering
    \includegraphics[width=\linewidth]{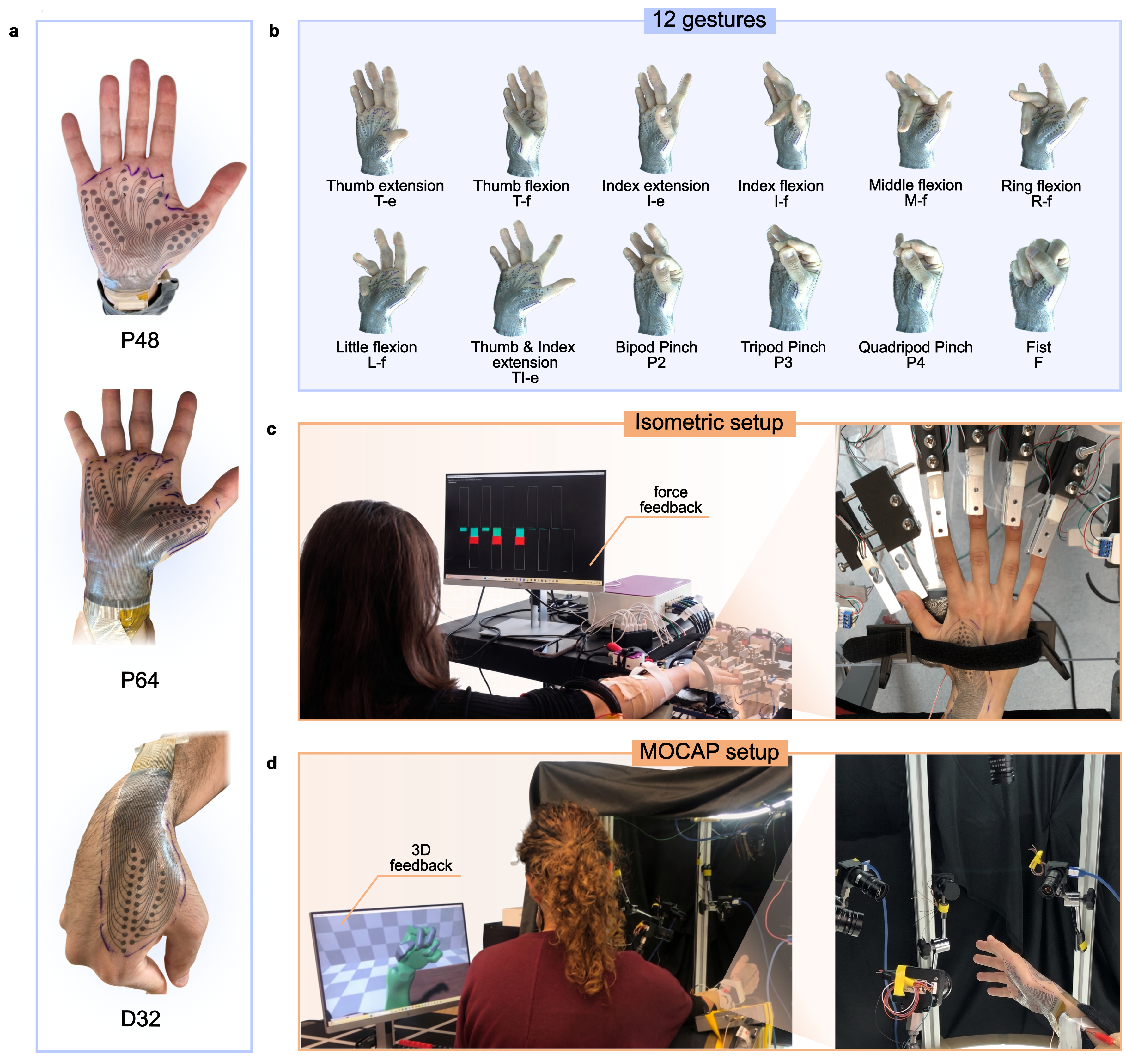}
    \caption{\textbf{Dataset collection.} \textbf{a}, The P48, P64, and D32 worn on a participant's hand. \textbf{b}, Pictures of the 12 gestures performed by a participant, taken from a camera of the motion capture (MOCAP) setup used for the dynamic recordings. \textbf{c}, Setup for the simultaneous HD-sEMG and force recordings during the execution of isometric tasks. Participants performed the 12 gestures at 10\% and 20\% of maximum voluntary contraction (MVC). \textbf{d}, Simultaneous HD-sEMG and MOCAP recordings during the execution of dynamic tasks. Participants followed a 3D animation for visual feedback while executing the 12 gestures.}
    \label{fig:fig_protocol}
\end{figure}

\noindent TTE arrays were applied to the palmar and dorsal surfaces of each participant's right hand (Fig.~\ref{fig:fig_protocol}a) for recording sessions lasting approximately 4~h. The P48 configuration was used in 12 participants and P64 in the remaining five. Dataset metadata, including participant sex, age, hand dimensions, and electrode array configuration, are reported in Supplementary Table 2. Analyses were subject-specific and used the corresponding electrode configuration.\\

\noindent 
The dataset captures intrinsic hand muscle activity across 12 gestures under isometric and dynamic conditions (Fig.~\ref{fig:fig_protocol}b). 
Isometric recordings with simultaneous force control spanned two contraction levels (10\% and 20\% of maximum voluntary contraction (MVC)), enabling assessment of gesture- and force-dependent muscle activation (Fig.~\ref{fig:fig_protocol}c). Dynamic recordings paired HD-sEMG with synchronised multi-camera 3D motion capture (MOCAP) across five repetitions per gesture, in an unconstrained setup (Fig.~\ref{fig:fig_protocol}d). Notably, Fig.~\ref{fig:fig_protocol}b shows the 12 gestures performed by a participant during the dynamic protocol, with images captured by one of the MOCAP cameras.
Together, these recordings support the decoding of gesture, force level, and continuous hand kinematics from intrinsic muscle activity.

\subsection{Gesture and force-level decoding}
\noindent Intrinsic muscle recordings enabled accurate recognition of dynamic hand gestures and discrimination of gesture-force combinations during isometric contractions. Classification comprised 12 dynamic gestures and 24 isometric classes, corresponding to the same gestures performed at 10\% and 20\% MVC (Fig.~\ref{fig:fig_protocol}b). Four classifiers were evaluated: linear discriminant analysis (LDA), multinomial logistic regression (MLR), multilayer perceptron (MLP), and random forest (RF). Sliding windows of 250 and 500~ms were tested with 0\% and 75\% overlap. The 250-ms window was selected to support real-time myoelectric decoding \cite{smith2010}, while the 500-ms window assessed whether additional temporal context improved performance. Accuracy was evaluated at window-wise (W) and repetition-wise (R) levels, the latter obtained by majority voting over the window predictions of each repetition. Results are reported as median [Q1, Q3] across participants ($n=17$ dynamic, 16 isometric). Detailed results are reported in Supplementary Tables~3 and~4.

\noindent For dynamic gestures, LDA achieved the highest W-accuracy averaged over the window configurations, reaching 92.4 [90.1, 95.2]\%, with a maximum of 93.4 [90.8, 95.8]\% at 500~ms with 75\% overlap (Fig.~\ref{fig:fig_class}a). Averaged across window configurations, LDA, MLR, and MLP reached an R-accuracy of 97.1-97.5\% (Fig.~\ref{fig:fig_class}a). RF showed lower performance, with W- and R-accuracies of 89.2 [86.9, 92.0]\% and 95.4 [92.9, 97.1]\%. Differences between classifiers were significant at both evaluation levels, with RF outperformed by every other classifier (Supplementary Table~5).

\noindent For isometric gestures, W-accuracies averaged over the window configurations ranged from 97.4\% to 98.4\%, with LDA significantly outperforming MLR and MLP, achieving an accuracy of 98.3 [97.1, 99.2]\%; the best single configurations were RF and LDA at 500~ms with 75\% overlap, at 98.6\% (Fig.~\ref{fig:fig_class}b). Per repetition, the four classifiers reached 99.4-99.9\% and did not differ significantly, with MLR and MLP achieving median accuracy of 100\% in every single configuration (Fig.~\ref{fig:fig_class}b).

\noindent Accuracy exceeded that obtained during dynamic movements despite the larger number of classes, consistent with the more stable activation patterns of sustained contractions. This difference should also be considered in light of the evaluation protocols: isometric training and test segments were drawn from the same sustained contraction, whereas dynamic evaluation used separate movement repetitions. \\

\noindent High decoding accuracy was retained with short windows and computationally lightweight classifiers. Extending the window from 250 to 500~ms or increasing overlap improved W-accuracy by less than 1 percentage point (pp), significantly except for overlap in isometric gestures, and did not significantly change R-accuracy. R evaluation significantly increased accuracy over W classification in every configuration, by 5.4~pp for dynamic and 1.7~pp for isometric gestures (Supplementary Table~5). Together with the strong W-accuracy of LDA, these findings support the feasibility of low-latency, real-time gesture decoding from intrinsic muscle recordings.\\

\noindent We assessed the contribution of palmar and dorsal TTE arrays to gesture classification accuracy by comparing the results obtained using only palmar, dorsal, and their combination at 250\,ms and 75\% overlap, averaged over the four classifiers (Supplementary Table~6). The combined configuration significantly outperformed both single arrays in both dynamic and isometric conditions, reaching a W-accuracy of 91.3 [88.4, 92.6]\% for dynamic and 98.0 [96.2, 99.1]\% for isometric gestures, with the palmar TTE array significantly outperforming the dorsal one (Supplementary Table~5). The benefit of combined coverage was less evident per repetition: for dynamic gestures, the combined configuration significantly outperformed the dorsal but not the palmar, whereas for isometric gestures all three configurations differed significantly, with the combined configuration exceeding the palmar TTE array by only 0.2~pp.\\

\noindent Under the same conditions (i.e., 250 ms windows and 75\% overlap), we compared the two palmar arrays (i.e., P64 and P48) to evaluate the effect of electrode density on classification performance, using accuracies averaged across the four classifiers.
P48 ($n=12$) reached W-accuracies of 84.6 [82.2, 88.3]\% and 95.1 [93.2, 96.4]\% for dynamic and isometric gestures, and the denser P64 ($n=5$ dynamic, 4 isometric) tended to classify single windows better, by 5.0 and 3.3~pp, with smaller differences after majority voting (2.1 and 0.5~pp). None of these differences was statistically significant after Holm adjustment (Supplementary Table~5).  
\subsection{Hand gesture feature space and separability analysis} \label{featurespace}
\begin{figure}[H]
    \centering
    \includegraphics[width=\textwidth]{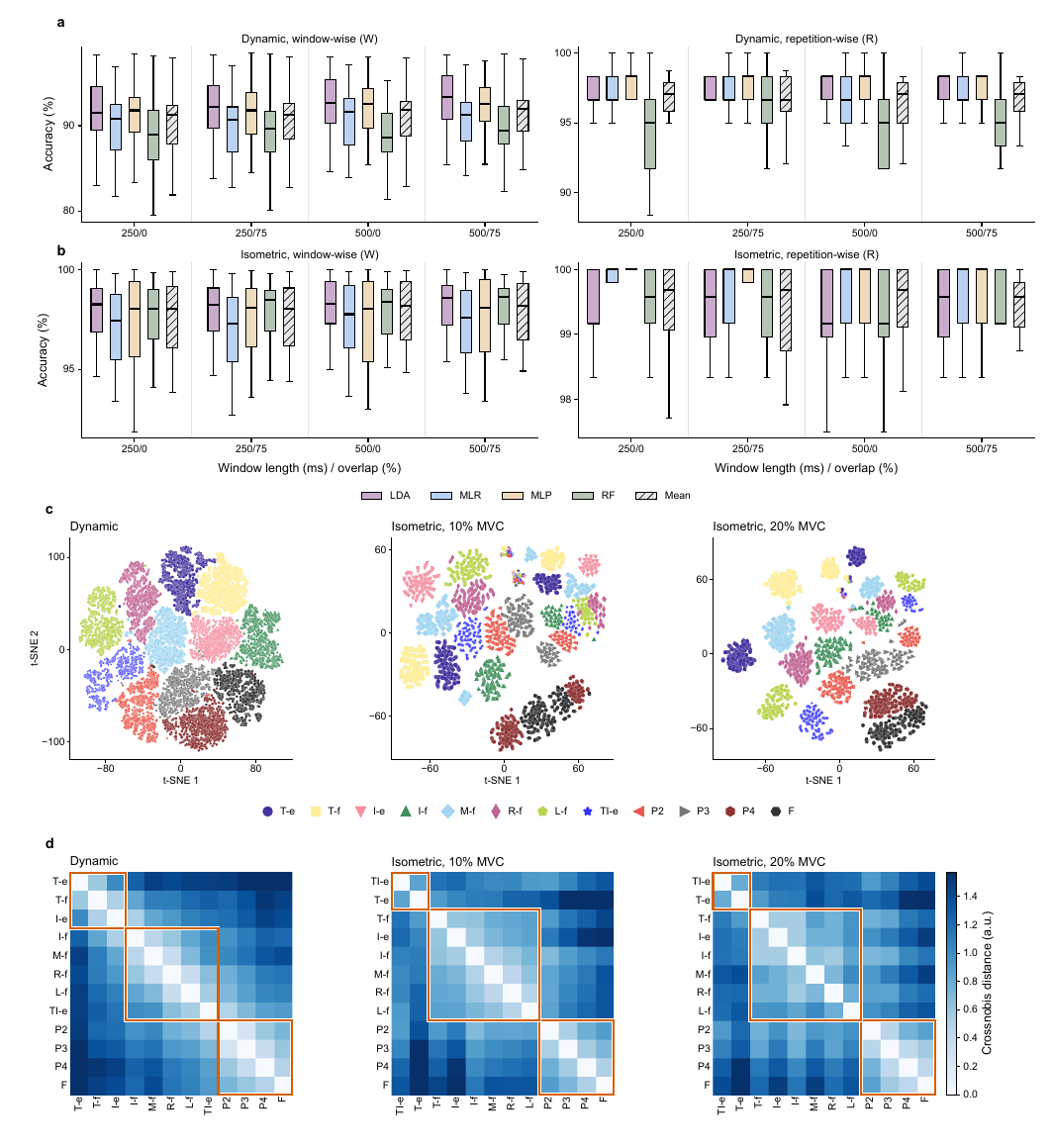}
    \caption{\textbf{Gesture classification and feature-space organisation.} \textbf{a, b}, Accuracy of LDA, MLR, MLP, RF, and their mean (hatched) for each window configuration (window length in ms / overlap in \%), evaluated window-wise (W, left) and repetition-wise (R, right) for dynamic (top) and isometric (bottom) gestures. \textbf{c}, t-SNE projections of HD-sEMG features of single windows of the participant with the highest classification accuracy (s01), for dynamic and isometric gestures at 10\% and 20\% MVC, embedded separately (gesture abbreviations as in Fig.~\ref{fig:fig_protocol}b). 
    \textbf{d}, Crossnobis distance between the 12 gestures, normalised within each participant and averaged across participants, for dynamic and isometric gestures at 10\% and 20\% MVC  (arbitrary units).
    Darker cells indicate more separable gestures; orange boxes indicate the three hierarchical clusters.
    }
    \label{fig:fig_class}
\end{figure}

\noindent Low-dimensional embeddings revealed a structured organisation of the gesture set. t-distributed stochastic neighbour embedding (t-SNE) showed gesture clusters, for dynamic gestures and for isometric gestures at both contraction levels, with clearer separation in the isometric conditions and in participants with higher accuracy.
Fig.~\ref{fig:fig_class}c shows the participant with the highest accuracy (s01), and Supplementary Fig.~1 those with the minimum, first-quartile, median, and third-quartile accuracy.

\noindent To examine how gestures relate to one another in the feature space, we constructed distance matrices from the cross-validated Mahalanobis (crossnobis) distance between gesture pairs for the dynamic condition and for each isometric force level, normalised within each participant and averaged across participants (Supplementary Note~1). Larger distances indicate more separable gestures, shown as darker cells, while boxes mark the groups obtained by hierarchical clustering (Fig.~\ref{fig:fig_class}d).

\noindent In the dynamic condition, clustering revealed three interpretable gesture families: thumb extension and flexion with index extension, single-finger flexions with combined thumb-index extension, and pinches with fist. Under isometric conditions, three groups also emerged at both force levels, broadly preserving the organisation observed during dynamic movements: thumb flexion and index extension grouped with the single-finger flexions, and thumb-index extension with thumb extension. Together, these analyses reveal gesture-specific signatures and similarities shared by related gestures, which are largely preserved across contraction levels.

\subsection{Kinematic regression} \label{kinreg_res}
\noindent The ability to reconstruct hand kinematics from intrinsic muscle activity was assessed in one participant (s04). We predicted 15 joint angles during the 12 dynamic gestures (Fig.~\ref{fig:fig_protocol}b). The optical transparency of the TTE arrays enabled simultaneous markerless video-based hand pose estimation, providing reference joint-angle trajectories for kinematic regression. In the methods~\ref{methods_mocap} we report the full chain for the definition of the video-derived ground-truth estimated from the motion capture.
The reconstructed variables comprised the carpometacarpal (CMC), metacarpophalangeal (MCP), and interphalangeal (IP) angles of the thumb, and the MCP, proximal interphalangeal (PIP), and distal interphalangeal (DIP) angles of the other four digits.

\noindent Four regression models were evaluated: Ridge regression, an MLP, a gated recurrent unit (GRU), and a BiGRU. Ridge and MLP operated on single time windows, whereas GRU and BiGRU incorporated temporal information. 
All models except BiGRU used only current and past inputs, supporting their potential use for real-time decoding; BiGRU also used future inputs and served as an offline reference.
Performance was assessed with the range-of-motion-normalised mean absolute error (NMAE) computed on all joints, and with the $\rho$, computed only on the joints moved during the gesture.
Results are reported as median [Q1, Q3] and differences as Hodges--Lehmann estimates (95\% confidence interval).

\begin{figure}[H]
    \centering
    \includegraphics[width=\linewidth]{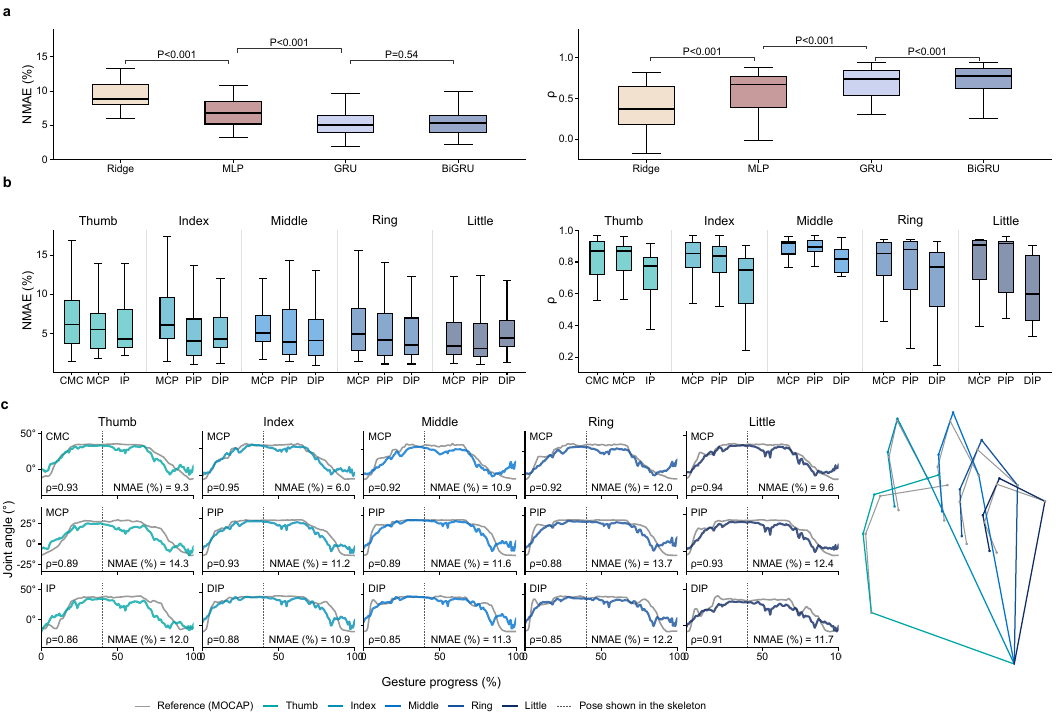}
    \caption{\textbf{Kinematic regression results across models and joints in a subject.}
    \textbf{a}, Performance of the regressors (Ridge, MLP, GRU, and BiGRU) expressed as range-of-motion-normalised mean absolute error (NMAE, computed on all joints; left) and Pearson's $\rho$ (computed on the moving joints during a gesture; right). 
    Brackets report Holm-adjusted $P$ values of Wilcoxon signed-rank tests between models, with significance threshold $P<0.05$.
    \textbf{b}, NMAE (left) and $\rho$ (right) for BiGRU predictions for each joint, grouped by digit.
    \textbf{c}, Example of reference (grey) and predicted (coloured) joint angle trajectories for all 15 degrees of freedom (left) with NMAE and $\rho$ of each joint, and hand configurations at 40\% of the gesture, during a representative fist repetition (right).}
    \label{fig:fig_regr}
\end{figure}

\noindent Fig.~\ref{fig:fig_regr}a compares performance across models. 
NMAE decreased from Ridge (8.8 [8.0, 10.9]\%) to MLP (6.8 [5.2, 8.5]\%) and to the recurrent models, GRU (5.0 [3.9, 6.5]\%) and BiGRU (5.3 [4.0, 6.4]\%); $\rho$ increased accordingly (0.37 [0.18, 0.65], 0.67 [0.39, 0.77], 0.74 [0.54, 0.84], and 0.78 [0.62, 0.87]). Performance improved significantly from Ridge to MLP and from MLP to GRU for both metrics ($P_{\mathrm{Holm}}<0.001$; Supplementary Table~7). BiGRU improved on GRU only in correlation, by 0.04 [0.02, 0.07] ($P_{\mathrm{Holm}}<0.001$), with no significant difference in NMAE ($P_{\mathrm{Holm}}=0.54$).

\noindent To compare our results with previous studies \cite{ngeo_estimation_2014, quivira_translating_2018}, we also extracted $\rho$, RMSE normalised for the range of motion of each joint (NRMSE), and RMSE, following their methodology. Supplementary Table 8 reports these metrics for all regression models. BiGRU exhibited the best performance, with an average $\rho$ of 0.93 compared to the highest 0.85 achieved in \cite{ngeo_estimation_2014}, an NRMSE ranging from 7.6 to 10.4 compared to 5-15 obtained in the same study, and an average RMSE of 7.1$^\circ$ compared to 10$^\circ$ obtained in \cite{quivira_translating_2018}. 

\noindent More recently, a study predicting hand kinematics from forearm HD-sEMG reported $\rho$ for distal joints, averaged across the three axes, with the majority of values between 0.5 and 0.87 \cite{rahimi_simultaneous_2026}, while with BiGRU we obtained $\rho$ ranging between 0.60 and 0.92 across all joints and between 0.60 and 0.82 across distal joints (IP for the thumb and DIP for the four fingers), with only the little-finger DIP below 0.75.

\noindent Reconstruction quality across digits, joints, and gestures was characterised using BiGRU. Fig.~\ref{fig:fig_regr}b shows how performance varied between joints within each digit (Supplementary Table~9). At the digit level, with both metrics averaged over the joints of each digit, the index finger showed both the largest error and the weakest tracking (NMAE = 5.4 [3.5, 7.9]\%, $\rho$ = 0.80 [0.71, 0.90]), whereas the little finger had the lowest NMAE (3.8 [2.7, 6.1]\%) and the middle finger the highest $\rho$ (0.88 [0.83, 0.92]) (Supplementary Table 10). However, the digits were moved in different numbers of gestures ($n$ = 10--35 repetitions for $\rho$, the fewest for the little finger), so these differences should be interpreted descriptively.
 
\noindent Within each repetition, averaged over the digits, the proximal joints (CMC for the thumb and MCP for the four fingers) had a higher $\rho$ than the distal joints (IP and DIP) by 0.14 [0.10, 0.19], but also a higher NMAE by 1.0 [0.5, 1.4]~pp (both $P_{\mathrm{Holm}}<0.001$; Supplementary Table~7). 
Distal joints thus showed smaller errors relative to their range of motion, but their trajectories were tracked less closely.

\noindent Fig.~\ref{fig:fig_regr}c shows, on the left, the evolution of all 15 joint angles during a representative repetition of the fist. Predictions closely followed the reference trajectories, with all 15 joints reaching a $\rho$ of 0.85-0.95 and NMAE of 6.0-14.3\%. 
On the right, the reconstructed and ground truth hand poses at 40\% of the gesture progress are shown. The predicted pose captures the overall hand configuration. Supplementary Video~1 shows five other gestures, with the reconstructed and reference hand poses.

\noindent Across gestures, angle trajectories were tracked more closely in the pinches and the fist (Supplementary Fig.~2) than in the single-finger gestures: the correlation was higher by 0.17 [0.07, 0.28], but the NMAE was also higher by 2.5 [1.7, 3.6]~pp (both $P_{\mathrm{Holm}}<0.001$; Supplementary Table~7).
Their larger joint excursions, involving more joints, may account for the higher errors despite the closer tracking of trajectory shape.

\noindent Overall, intrinsic muscle recordings enabled continuous reconstruction of 15 joint angles. Recurrent models provided the lowest reconstruction errors, and the causal GRU approached the performance of the offline BiGRU reference, supporting further development towards real-time kinematic decoding.

\section{Conclusions}
High-density TTE arrays bring the electrophysiology of intrinsic hand muscles into reach during movement. By conforming to the palmar and dorsal surfaces while preserving the hand’s freedom to articulate, they reveal the activity accompanying gesture formation and coordinated finger motion. Their optical transparency further enables simultaneous electrophysiological recording and markerless tracking, connecting muscle activation with hand kinematics.

\noindent This capability addresses a central challenge in studying hand biomechanics: accessing the muscle activity underlying movement without mechanically constraining its execution. The advance lies in combining dense electrophysiological recordings directly from the hand with freedom of articulation and decoding of both discrete gestures and continuous kinematics. The recordings supported accurate recognition of dynamic gestures and, under isometric conditions, discrimination of gesture–force combinations. Continuous joint-angle reconstruction in one participant demonstrated the potential to recover coordinated finger motion from the same signals. Strong performance with short windows and lightweight classifiers, together with the accuracy of causal regression models, supports further development towards real-time decoding.

\noindent By connecting intrinsic muscle activity with hand function, TTE arrays provide a platform for investigating the neuromechanical coordination underlying dexterity. This access creates opportunities to study how muscle recruitment shapes movement and force, and to develop unobtrusive human–machine interfaces and prosthetic control systems directly informed by the electrophysiology of the hand.
\section{Methods}\label{methods}
\subsection{Temporary tattoo electrode array fabrication and characterisation}
\subsubsection{Printed electrodes}\label{methods_electrodes}
\textbf{Design}. All arrays were done with a right-hand-oriented design, using average anthropometric hand dimensions \cite{garrett_adult_1971}. Hand length was taken as 188.2 mm, considering the distance from the tip of the middle finger to the wrist crease. Hand width was taken as 83.3 mm, considering the distance between the 2nd and 5th MCP joints. The electrodes were arranged within each array according to the anatomical orientation of the target muscles. The P64 included 32 electrodes positioned over the thenar muscles, 16 electrodes over the hypothenar, and 16 over lumbrical muscles. The P48 comprised 17 electrodes over the thenar muscles, 16 over the lumbrical muscles, and 15 over the hypothenar group. In the D32, the electrodes were placed over the FDI muscle. The conductive tracks were designed with curved lines to ensure mechanical stability, given the need to conform to the curved surface of the hand \cite{pan_experimental_2017}. In all the TTE arrays, the tracks were 500 \textmu m wide, extended for 6 cm to terminate at the wrist with a pitch of 900 \textmu m.\\

\noindent \textbf{Fabrication}. Printed electrodes and tracks were fabricated using a semiautomatic screen printer (AUREL C920).
The screen mask, supplied by AUREL, featured a mesh count of 300 (threads per inch) and an open area of 40\%.
PEDOT:PSS paste (ORGACON EL-P5015, Agfa) was used as the functional material and was screen printed onto the commercial temporary tattoo paper (Silhouette America, Inc., USA) used as the substrate. Temporary tattoo paper consists of a multilayer structure comprising a backing paper that acts as a support for the substrate, a sacrificial polyvinyl alcohol (PVA) layer, a polyurethane/allyl resin layer, and a topmost PVA layer. The latter enhances surface wettability, thereby improving printing quality \cite{ferrari_temporary_2020}. The printed TTEs were cured in an oven at 80 °C for 15 min. A skin contact-safe acrylic glue layer from the same temporary tattoo paper kit (Silhouette America, Inc., USA) was laser cut with a UV laser scribing system  (Keyence MD-U1000C, \textit{Pmax} = 2.5 W, laser emission wavelength \(\lambda = 355\,\mathrm{nm}\), nominal beam size 2 µm) to design openings corresponding to the electrode site and electrically isolate the tracks from the hand surface. This layer is safe for skin contact and reinforced the adhesion of the TTE array to the skin \cite{ferrari_temporary_2020}.

\subsubsection{Interconnections}
Three interconnection designs were developed. Each design was tailored to match the PEDOT:PSS tracks of the arrays (Section~\ref{methods_electrodes}) to the pin layout of the acquisition system (width of 300 \textmu m and a pitch of 800 \textmu m). An Ag paste (CI-1036, Nagase ChemteX America, LLC) layer was deposited on a  25 \textmu m thick polyimide sheet (Kapton® HN100 from DuPont)  using an automatic film coater (TQC Sheen Automatic Film Applicator Standard and the Universal Applicator ZUA 2000) by setting a film thickness of 10 \textmu m. The dried deposited Ag layer was patterned through laser ablation with a UV laser scribing system (Keyence MD-U1000C, \textit{Pmax} = 2.5 W, laser emission wavelength \(\lambda = 355\,\mathrm{nm}\), nominal beam size 2 µm). The TTE arrays were then assembled by sandwiching the interconnections between the patterned glue layer and the printed tattoo paper.\\

\noindent The assembly was completed by attaching a custom-made connector at the end of the interconnections to ensure correct interfacing with the Myolink acquisition system \cite{koutsoftidis_myolink_2022}. A single connector was designed for D32, P64, and P48, starting from the CAD model, available on the manufacturer's website, of the commercial KX14-70K5DE connector (JAE Electronics) included in the Myolink. Modifications to the original model were introduced to facilitate insertion and removal by the user.\\

\noindent The connector was fabricated by stereolithography, using a Form 3B+ printer (Formlabs) with Clear V4 and Elastic 50A V2 resins (Formlabs).

\subsubsection{Electrode array characterisation}
\label{electrode_char}
\textbf{Thickness}. TTE samples were recollected onto a Si wafer and measured with a stylus profilometer (P6, KLA Tencor).\\

\noindent \textbf{Electrode size comparison}. Recordings of sEMG were conducted from one participant (female, 27 yrs) using TTEs with 3 and 5 mm diameters connected to an acquisition system (Muovi, OT Bioelettronica, Turin, Italy), sampling at 2000 Hz. The task consisted of two times three repetitions of a pinch contraction at 20\% MVC. Each contraction followed a trapezoidal force trajectory, with a 5-s ramp-up, a 15-s steady-state plateau, and a 5-s ramp-down, followed by 25 s of rest. Visual feedback on the contraction levels was provided to the participant during the task.

\subsubsection{Activation heatmaps}
HD-sEMG envelopes of the isometric recordings were obtained by full-wave rectification and zero-phase low-pass filtering (second-order Butterworth, 5~Hz). Each gesture envelope was clipped at 1.5 IQR, smoothed (Savitzky--Golay filter, 1~s, order 2) and downsampled to 50~Hz; the rest envelope was smoothed and downsampled in the same way. The activation of each channel was the Hellinger distance $H=\lVert\sqrt{p}-\sqrt{q}\rVert_2/\sqrt{2}$ between the envelope distributions at rest ($p$, the intervals between gesture blocks) and during the gesture ($q$, the whole contraction, ramps included), estimated with Freedman--Diaconis histogram bins. Channel values were winsorised (2nd--98th percentile), interpolated across the array with a thin-plate-spline radial basis function (smoothing 0.5), clipped to the range of the channel values, and masked to the outline of each anatomical region.
\subsection{Experimental protocol and data acquisition}
All the experiments on human participants were conducted in accordance with the Declaration of Helsinki and were approved by the Imperial College London Research Ethics Committee (reference number 18IC4685). All participants received written and verbal instructions regarding the experimental procedures and provided written informed consent before participation.

\subsubsection{Hand anthropometry and TTE array placement}
Hand dimensions were measured prior to TTE array application to characterise inter-participant anatomical variability (Supplementary Table 2). Before transfer, each TTE array was placed on the skin to align it with the target region, and its outline was traced with a skin marker to guide the application. The dorsal array was centred over the FDI muscle, with one edge of the array aligned to the index metacarpal bone. The palmar arrays were positioned using the metacarpal bones of the thumb and little finger as physical references, with the edges of the arrays aligned to these two bones. The geometry of the TTE arrays then determined the position of the remaining electrodes over the lumbrical region. After transfer, the arrays were left to dry for approximately 5 min. A strip of medical adhesive tape (Fixomull\textsuperscript{\textregistered} Transparent, Leukoplast, thickness~$\sim$54\textmu m \cite{dallinger_stretchable_2020}) was applied to fix the interconnections to the wrist. A moistened conductive strap placed around the participant’s ankle served as the reference electrode.

\subsubsection{Isometric protocol}
\label{isometric_method}
Hand forces were acquired using ten load cells, with two load cells assigned to each finger to measure forces generated in flexion and extension \cite{grison_intramuscular_2026}. Participants were seated with the right arm supported on a custom-designed hand holder and each finger positioned between the corresponding pair of load cells. A display positioned in front of the participant provided real-time visual feedback of the generated forces. Each load cell was connected to an amplifier (Forza-B) interfaced with the Quattrocento acquisition system (OT Bioelettronica, Italy). The HD-sEMG was recorded with Myolink. The Myolink connector cables were secured to the participant's arm using a self-adherent bandage. EMG and force signals were synchronised through a dedicated channel connected to both acquisition systems. Before recording, load-cell signal integrity, synchronisation and HD-sEMG connections were verified.
The protocol began with MVC assessment during individual finger flexion and extension. Force-tracking trials were subsequently performed at 10\% and 20\% MVC. A trapezoidal reference trajectory provided visual guidance and consisted of 10~s of rest, a 10-s ramp-up, a 20-s steady-state plateau, and a 10-s ramp-down. Each visual bar corresponded to one finger degree of freedom, with the target force range displayed on the screen.

\subsubsection{Dynamic protocol}
\label{dynamic_method}
Dynamic hand movements were recorded using a custom-built MOCAP system developed at Imperial College London (Be.Neural Lab). The system comprised five FLIR machine-vision cameras mounted on an adjustable cylindrical frame, with an Arduino-based hardware trigger enabling synchronised video acquisition. The video recordings from three cameras were used for the analyses.
The MOCAP environment was enclosed by blackout curtains and LED lighting ensured adequate illumination for motion tracking. 
A padded support was available for participants to rest their elbow and forearm on, to reduce fatigue during recording. The arm and hand remained free to move within the motion-capture volume. HD-sEMG and motion-capture recordings were synchronised using a common trigger signal.
Movement instructions were presented on a screen through a 3D animation of a virtual hand. Participants reproduced the displayed movement, with the animation specifying both the gesture and its execution speed. Each trial followed a trapezoidal temporal profile consisting of 10~s of rest, a 10-s movement phase, a 5-s steady-state phase, and a 10-s return phase. Each movement was repeated five times.

\subsection{HD-sEMG processing and feature extraction} 
Signals were zero-phase filtered \cite{benatti2025} with a band-pass (20--450~Hz; second-order Butterworth) and a notch at 50~Hz and its harmonics up to 450~Hz (infinite-impulse-response, quality factor 35). Recordings were split into repetitions: the five repetitions of each dynamic gesture and, in the isometric protocol, five consecutive 4~s segments of each 20~s plateau, so that both protocols had five repetitions per class. Each repetition was divided into sliding windows of 250 or 500~ms with 0\% or 75\% overlap \cite{smith2010}.
Eleven time-domain features were computed for every channel and window \cite{castruita2025}:
mean absolute value, root mean square, waveform length, variance, zero crossings, slope sign changes, skewness, kurtosis, integrated absolute value, simple square integral and Willison amplitude. The three counts (zero crossings, slope sign changes, Willison amplitude) used the window's standardised signal and a threshold of 0.1. A 250~ms window with 75\% overlap gives one feature vector every 62.5~ms (16~Hz). The repetitions of a participant were cut to the number of windows of the shortest one, so that every class had the same number of windows.
\subsection{Cross-validation and feature preprocessing}
Classification, feature-space organisation, and regression were evaluated within participant and leave-one-repetition-out: each of five folds held out one repetition of every gesture and used the other four for fitting, so that every window was tested once. In the isometric protocol, the five repetitions of a class were consecutive segments of one contraction, so that held-out and training windows came from the same plateau; each dynamic repetition was a separate movement. For classification and regression, constant features were removed, non-negative features with skewness above 2 were log-transformed, $\log(x+10^{-6})$, and all features were standardised. These steps, like every fitted quantity, used only the training repetitions. To select a training length or regularisation strength, the four training repetitions were split again leave-one-repetition-out (inner splits, with preprocessing refitted in each), and the model was then refitted on all four.

\subsection{Hand gesture recognition}
Classifiers were trained separately for each participant on single windows, using the concatenated features of all channels ($11N_{\mathrm{ch}}$ values) without dimensionality reduction: $N_{\mathrm{ch}}=80$ or 96 for both arrays and, at 250~ms with 75\% overlap, 48 or 64 for the palmar and 32 for the dorsal array alone. All hyperparameters were fixed a priori (Supplementary Table~11). LDA used automatic (Ledoit--Wolf) shrinkage, MLR an L2 penalty and RF 100 fully grown trees, the last two with balanced class weights. The MLP had one hidden layer of 64 Gaussian error linear units (GELU) with batch normalisation and dropout (0.2) and was trained with AdamW on class-balanced cross-entropy; its number of epochs was the mean of the early-stopping epochs of the four inner splits.
Accuracy was computed per window, taking the class with the highest predicted probability, and per repetition, by majority vote over its windows, and was averaged over the five folds. Each factor (protocol, aggregation level, window length, overlap, classifier) was compared on accuracy averaged over the levels of the others.

\subsection{Feature-space organisation}
For visualisation, each participant's windows (250~ms, 75\% overlap) were embedded with perplexity 30 in two dimensions with t-SNE \cite{vandermaaten2008tsne}
after standardisation and principal component analysis (PCA; 95\% of the variance). Isometric windows kept the two force levels as separate classes. We report the participants with the minimum, Q1, median, Q3 and highest classification accuracy.

\noindent To measure how similar two gestures are, we computed the cross-validated Mahalanobis (crossnobis) distance \cite{walther_reliability_2016} between every pair of the 12 gestures, in each participant and condition (dynamic and isometric at 10\% and 20\% MVC). Unlike an ordinary distance, which noise keeps positive even between identical gestures, it measures the difference between two gestures on independent repetitions (four for training, one left out) and multiplies the two measurements, so that gestures that do not differ have an expected distance of zero (Supplementary Note~1). Small distances therefore indicate gestures that are hard to tell apart. Distances were divided by their mean within each participant, averaged across participants ($n=17$ dynamic, 16 isometric) and clustered hierarchically (average linkage); the number of groups, from two to six, was the one with the highest silhouette score (three in all conditions).

\subsection{Hand kinematic regression}
\subsubsection{Video-based hand kinematics reconstruction}\label{methods_mocap}
Kinematics were reconstructed for participant s04 from camera~1, whose reprojected meshes agreed best with the hand across gestures. Hand Mesh Recovery (HaMeR) \cite{pavlakos_reconstructing_2024} reconstructed a three-dimensional hand mesh (MANO model \cite{romero2017}) and its skeleton from every second frame, and the frames in between were linearly interpolated. Its default hand detector was replaced by  Segment Anything Model 2 (SAM2) \cite{sam2}, which tracked the hand through the whole video from a single mark on the first frame; the hand bounding box was cleaned before use (Supplementary Note~2). Repetitions were segmented manually on the principal components that explained 95\% of the variance of the wrist-centred, standardised joint positions.

\noindent Joint positions were expressed relative to the palm to remove wrist translation and rotation. The angle of each joint was measured between its two bones within the flexion plane of the finger, positive in flexion (Supplementary Note~2). The 15 angles were expressed relative to the first frame and smoothed (Savitzky--Golay filter, 15 frames, order 2). For display (Figs.~\ref{fig:fig_cover}c and \ref{fig:fig_regr}c) the postures were rebuilt from the angles by forward kinematics within the flexion plane of each finger, with the palm and bone lengths of the reference skeleton; in Fig.~\ref{fig:fig_cover}c, a MANO hand of neutral shape was fitted to them \cite{MANO:SIGGRAPHASIA:2017}.

\subsubsection{Joint angles regression}
Regression used participant s04 (P64 and D32; 96 channels) and the features of 250~ms windows with 75\% overlap. The joint angles of each repetition were mapped linearly in time onto its HD-sEMG and averaged over each window, and each angle was scaled to 0--1 by its minimum and range of motion (ROM) in the training repetitions.

\noindent Four models were compared (Supplementary Table~12). Ridge regression served as a baseline; its regularisation strength, the only tuned hyperparameter, was selected in each fold on the inner splits by minimising NMAE with Optuna \cite{akiba2019} (tree-structured Parzen estimator, 25 trials, $10^{-2}$--$10^{5}$ on a logarithmic scale). The MLP had one hidden layer of 64 GELU units. Both predicted the angles of a window from that window alone. The GRU predicted the angles of the current window from a context of 16 windows, the current one and the 15 before it (1,000~ms; zero-padded at the start of a repetition): each window was projected to 64 units and fed to a single-layer GRU of 64 units. The BiGRU had the same structure with a bidirectional GRU and received the 17 windows up to the current one (1,062.5~ms) and, in addition, the 8 following windows (500~ms). All networks were trained with AdamW (learning rate $10^{-3}$, weight decay $10^{-4}$, dropout 0.2) on the mean squared error of the scaled angles, with early stopping on the validation NMAE and a single seed, using the Metal Performance Shaders backend of PyTorch.

\subsubsection{Regression evaluation} \label{meth_regr_ev}
Predictions were evaluated on all 395 windows of each held-out repetition, for every model, including the windows whose past or, for BiGRU, future context was zero-padded at the ends of the repetition. The NMAE, the mean absolute error as a percentage of the joint's ROM in the training repetitions, was computed on all 15 joints. Pearson's $\rho$ was computed only on the joints of the digits that the gesture moves (moved joints), because the trace of a still joint is nearly flat. For model comparisons, each of the 60 held-out repetitions (5 folds $\times$ 12 gestures) contributed one value: NMAE averaged over the 15 joints and $\rho$ averaged over the moved joints after Fisher $z$ transformation. Proximal (MCP and CMC for the thumb) and distal joints (DIP and IP for the thumb) were compared within each repetition, with each metric averaged over the digits. Pinches and fist (20 repetitions) were compared with the single-finger gestures (35 repetitions). At the digit level, both metrics were averaged over the joints of each digit. The repetition shown in Fig.~\ref{fig:fig_regr}c is the one with the median NMAE among the five repetitions of that gesture.

\subsection{Statistical analysis}

All tests were two-sided and non-parametric. In classification, the unit of analysis was the participant ($n=17$ dynamic, 16 isometric; s02 had no usable isometric recording). Paired comparisons (aggregation level, window length and overlap, classifiers, and electrode arrays) used exact Wilcoxon signed-rank tests. Differences were given as Hodges--Lehmann estimates with exact 95\% confidence intervals from test inversion, and effect sizes as rank-biserial correlations (95\% bootstrap confidence interval, 10,000 resamples). P48 and P64, worn by different participants, were compared with exact Mann--Whitney $U$ tests and Cliff's $\delta$. $P$ values were Holm-adjusted within each family, the contrasts of one factor (for classifiers and electrode arrays, in each protocol and at each aggregation level). Confidence intervals were not adjusted (Supplementary Table~5). 
\noindent Regression tests describe the held-out repetitions of a single participant, not the population. Models and proximal versus distal joints were compared on the 60 paired repetitions with exact Wilcoxon signed-rank tests, and multi-finger versus single-finger gestures with Mann--Whitney $U$ tests (20 versus 35 repetitions). Differences were given as Hodges--Lehmann estimates (95\% confidence interval), and effect sizes as rank-biserial correlations (95\% bootstrap confidence interval, 2,000 resamples). $P$ values were Holm-adjusted within each family (Supplementary Table~7): the three consecutive model pairs for the two metrics (six tests), proximal versus distal joints (two tests) and multi- versus single-finger gestures (two tests). Analyses used Python 3.12 with NumPy 2.4, SciPy 1.17, scikit-learn 1.8, PyTorch 2.13 and Optuna 4.7.

\backmatter

\section*{Declarations}

\bmhead{Funding}
\noindent This research was funded by the European Union—NextGenerationEU, within the National Recovery and Resilience Plan (NRRP), Investment 1.5 “Ecosystems of Innovation”, Project Tuscany Health Ecosystem (THE), CUP B83C22003920001 (Spoke 3, Subproject 10), and by BRIEF “Biorobotics Research and Innovation Engineering Facilities” project (Project identification code IR0000036) funded under the National Recovery and Resilience Plan (NRRP), Mission 4 Component 2 Investment 3.1 of the Italian Ministry of University and Research; by the Italian Ministry of Research, under the complementary actions to the PNRR “Fit4MedRob - Fit for Medical Robotics’ Grant (number PNC0000007)”; and by Meta Reality Labs through the Imperial-META Wearable Neural Interfaces Research Centre.
\bmhead{Competing interests}
\noindent L.M.F., F.G., and M.G. are inventors on a patent application (no. 102025000029221, filed on 07/11/2025 by Scuola Superiore Sant'Anna) related to the flexible interconnections. D.F. serves as a paid advisor for Meta, Reality Labs and OT Bioelettronica. He is co-founder of Neubond and AxonCtrl and is listed as an inventor on issued and pending patents on peripheral neural interfacing. The other authors declare no competing interests.
\bmhead{Ethics approval and consent to participate}
\noindent All the experiments on human participants were conducted in accordance with the Declaration of Helsinki and approved by the Imperial College London Research Ethics Committee (reference number 18IC4685). All participants provided written informed consent.

\bmhead{Code availability}
\noindent Codes are available at  \url{https://github.com/lmagnolfi/TTE_PAPER}
\bmhead{Author contribution}
\noindent Conceptualisation, L.M.F., D.Y.B., D.F., F.G.; methodology, V.G., L.M., M.G., D.Y.B., D.F., F.G.; software, L.M. and V.G.; validation, L.M.F., D.Y.B.; formal analysis, F.G., D.F.; investigation, D.Y.B., L.M.F., V.G., L.M.; data curation, L.M., D.Y.B., V.G., L.M.F.; writing—original draft preparation, V.G., L.M., M.G., L.M.F., D.Y.B.; writing—review and editing, all authors; visualisation, V.G., L.M., M.G.; supervision, L.M.F., D.Y.B., D.F., F.G.; funding acquisition, F.G., D.F. All authors have read and agreed to the published version of the manuscript.

\noindent
\bigskip
\bibliography{sn-bibliography}% 

\end{document}

\begin{center}
  {\Large\bfseries Supplementary Information}\par\bigskip
  {\large\bfseries High-density, conformable temporary tattoo electrodes enable decoding hand gestures from intrinsic hand muscles}\par\bigskip
  {Valentina Giannotti$^{1}$, Leonardo Magnolfi$^{1}$, Marina Galliani$^{1}$, Dario Farina$^{2}$, Francesco Greco$^{1}$, Deren Y. Barsakcioglu$^{3,*}$, Laura M. Ferrari$^{1,*}$ \par\medskip
  {\small $^{1}$The Biorobotics Institute, Scuola Superiore Sant’Anna, Pontedera, Italy\par
  $^{2}$Department of Bioengineering, Imperial College London, London, U.K.\par
  $^{3}$DTU Engineering Technology, Technical University of Denmark, Ballerup, Denmark\par
  $^{*}$Corresponding authors: dyuba@dtu.dk, laura.mferrari@santannapisa.it}}
\end{center}

\section*{Supplementary Note 1: Distance between gestures in the feature space}\label{si:note_crossnobis}

\textit{1. Crossnobis distance.} In each fold, the standardisation, the PCA (95\% of the variance, $m$ components), and the covariance within gestures (Ledoit--Wolf shrinkage \cite{ledoit2004}) were estimated on the four training repetitions only. The distance between gestures $a$ and $b$ is defined as:
\begin{equation}\tag{S1}
d_{ab}=\frac{1}{m}\,\bigl(\bar z^{\,\mathrm{train}}_a-\bar z^{\,\mathrm{train}}_b\bigr)^{\!\top}\bigl(\bar z^{\,\mathrm{test}}_a-\bar z^{\,\mathrm{test}}_b\bigr)
\end{equation}
where $\bar z^{\,\mathrm{train}}$ and $\bar z^{\,\mathrm{test}}$ are the mean principal components of a gesture in the training repetitions and in the left-out one, whitened by the covariance within gestures so that noisier components count less. Dividing $d_{ab}$ by $m$ makes distances comparable across participants with different numbers of components. Distances were averaged over the five folds and can be slightly negative.

\textit{2. Clustering.} Each participant's distances are divided by their mean over the 66 gesture pairs to give each participant the same weight in the average. Clustering used the square root of the distances, with negative values set to zero, and it set the order of the rows and columns of each matrix. The best silhouette scores were 0.20–0.22.

\textit{3. t-SNE.} The t-distributed stochastic neighbour embedding (t-SNE) was computed using a perplexity of 30 and initialised from the principal components. Participants were ranked by per-window classification accuracy averaged over the two protocols and the four classifiers.

\clearpage
\section*{Supplementary Note 2: Joint-angle computation from video}\label{si:note_kinematics}

The 15 joint angles, used as regression targets, were obtained from the hand skeleton that Hand Mesh Recovery (HaMeR) returns for each video frame. This procedure has six steps:

\textit{1. Hand tracking and bounding-box cleaning.} In every frame, HaMeR needs a bounding box around the hand. In the first frame, the hand was manually marked with a few clicks, automatically segmented by Segment Anything Model 2 (SAM2) on every fifth frame of the video, and the box enclosing it was taken. The tracked coordinates were noisy, so each was cleaned before use: gaps were filled by linear interpolation; outliers, defined as values more than 5 median absolute deviations from the median of a 25-frame window (Hampel filter), were replaced by linear interpolation; and the coordinate was finally replaced by a least-squares line fitted after discarding its lowest and highest 12.5\% of values, which gives a smooth, stable crop. HaMeR was then run on every second frame of each camera, cropped by the box, returning a three-dimensional hand mesh (MANO model); the 21 skeleton joints were taken as fixed vertices of the mesh. Camera~1 was kept because its reprojected meshes agreed best with the hand in the images across gestures, and the frames in between were filled by linear interpolation.

\textit{2. Segmentation of repetitions.} Joint positions were centred on the wrist, smoothed (Savitzky--Golay filter, 25 frames, order 1), and standardised. The principal components that explained 95\% of their variance were inspected to mark by hand the start and end of each of the five repetitions of each gesture.

\textit{3. Palm-attached frame.} In each frame, positions were re-expressed in a coordinate system attached to the palm: its origin is the wrist and its axes are defined by the index and little-finger metacarpophalangeal (MCP) joints. In this frame the palm is fixed, so global translation and rotation of the hand, which are not finger movements, do not enter the angles.

\textit{4. Flexion plane of each finger.} Each finger was assumed to flex and extend within one plane. For a finger, the positions of its joints were collected over all frames of the gesture in which that finger flexes (I-f, M-f, R-f, L-f for the index, middle, ring, and little finger) or, for the thumb, over all gestures that move the thumb (T-e, T-f, TI-e, P2--P4, F; gesture abbreviations as in Fig.~3b of the main text). The plane normal $\hat{\mathbf{n}}$ was taken as the direction along which these positions vary the least (the singular vector with the smallest singular value), so that the plane contains the main directions of motion. A singular value decomposition defines the normal only up to its sign. The sign was therefore chosen so that flexion gives positive angles: the MCP angle (carpometacarpal (CMC) for the thumb) was computed with the current normal over the frames of the finger's own flexion (I-f, M-f, R-f, L-f; T-f for the thumb), and the normal was reversed if its median was negative.

\textit{5. Angle of each joint.} At each joint, let $\mathbf{v}_p$ be the vector of the bone proximal to the joint (towards the wrist) and $\mathbf{v}_d$ that of the bone distal to it (towards the fingertip). Let $\hat{\mathbf{e}}_1$ and $\hat{\mathbf{e}}_2$ be two orthogonal unit vectors spanning the flexion plane. Each bone vector is first projected onto the plane by removing its component along the normal, and the direction of the projection in the plane is then expressed as an angle with the two-argument arctangent:
\begin{equation}\tag{S2}
\mathbf{v}^{\perp}=\mathbf{v}-(\mathbf{v}\cdot\hat{\mathbf{n}})\,\hat{\mathbf{n}},\qquad
\phi(\mathbf{v})=\operatorname{atan2}\!\bigl(\mathbf{v}^{\perp}\!\cdot\hat{\mathbf{e}}_2,\;\mathbf{v}^{\perp}\!\cdot\hat{\mathbf{e}}_1\bigr).
\end{equation}
The joint angle is the difference between the directions of the distal and proximal bones
\begin{equation}\tag{S3}
\theta=\phi(\mathbf{v}_d)-\phi(\mathbf{v}_p).
\end{equation}
It is zero when the two bones are aligned (straight finger) and positive when the distal bone is rotated towards the palm. The two-argument arctangent keeps the accuracy uniform over the full range $[-180^\circ,180^\circ]$, including near-antiparallel bones. The thumb has three such angles (CMC; MCP; interphalangeal, IP); each of the other four fingers has three (MCP; proximal and distal interphalangeal, PIP and DIP), giving 15 in total.

\textit{6. Reference and smoothing.} The angle of the first frame, $\theta_0$, was subtracted from the whole trajectory, so that all angles are changes from the initial pose, $\theta-\theta_0$, and not absolute anatomical angles. Each trajectory was then smoothed with a Savitzky--Golay filter (window of 15 frames, polynomial order 2), which reduces high-frequency noise while preserving the shape of the movement. The smoothed angles of each repetition were mapped linearly onto the same repetition of the high-density surface electromyography (HD-sEMG) and averaged over the same 250~ms windows used for the HD-sEMG features to give the regression targets.

\clearpage
\section*{Supplementary Table 1: Preliminary studies}\label{si:preliminary_studies}
\begin{table*}[!htbp]\label{pilot_noise}
\centering
\label{tab:pilot_noise}
\resizebox{\textwidth}{!}{%
\begin{tabular}{llcccc}
\toprule
Pilot Study & Electrode & Task & \%MVC &
$V_{\mathrm{noise,rms}}$ ($\mu$V) & SNR (dB) \\
\midrule
P1 & TTE, 5 mm diameter & Thumb abduction & 10 & 7.5\,[6,\,9.9] & 15.58\,[9.83,\,19.23] \\
\midrule
\multirow{2}{*}{P2}
    & \multirow{2}{*}{gelled HD-sEMG}
    & \multirow{2}{*}{Thumb flexion}
    & 10 & 9.4\,[7.9,\,13.3] & 16.71 [13.85, 18.63] \\
    & & & 20 & -- & 20.54 [17.57, 22.38] \\
\midrule
\multirow{4}{*}{P3}
    & \multirow{2}{*}{TTE, 3 mm diameter}
    & \multirow{4}{*}{Pinch}
    & 10 & -- & 16.4 [14.9, 19.3] \\
    & & & 20 & -- & 24.8 [19.3, 25.1] \\
\cmidrule(lr){2-2}
    & \multirow{2}{*}{TTE, 5 mm diameter}
    & & 10 & -- & 22.3 [13.9, 26.9] \\
    & & & 20 & -- & 32.9 [25.5, 36.6]\\
\bottomrule
\end{tabular}%
}
\vspace{-10pt}
\end{table*}

\noindent Preliminary studies were conducted to compare temporary tattoo electrodes (TTEs) with state-of-the-art gelled HD-sEMG electrodes and to evaluate the effects of electrode size on signal quality. The data are presented as median [Q1, Q3], where Q1 is the 25th percentile and Q3 is the 75th percentile.\\

\noindent The signal quality is quantified by the $V_{\mathrm{noise,rms}}$ measured during rest periods (i.e. no muscle activation), and by the signal to noise ratio (SNR) computed for isometric contractions at 10\% and 20\% of the maximum voluntary contraction (MVC). The SNR is defined as the $20log(V_{\mathrm{EMG,rms}}/V_{\mathrm{noise,rms}})$. 
\noindent For both P1 and P2, contractions followed a trapezoidal force trajectory composed of a rest phase of 10 s, a rising phase of 10 s, a plateau phase of 20 s, and a descending phase of 10 s; this trajectory was repeated three times. During these isometric contractions, all participants were provided visual feedback on their contraction levels. All signals were bandpass filtered (Butterworth, 4th order, 20-500 Hz), and the powerline interference and its harmonics were removed by bandstop filtering (Butterworth, 4th order, 4 Hz bandstop bandwidth).\\ 

\noindent For P1, the sEMG signals were acquired from one participant (female, 36 yrs) using a biosignal acquisition system (Quattrocento, OT Bioelettronica, Turin, Italy). For P2, the sEMG were acquired from one participant (male, 36 yrs) using state-of-the-art gelled HD-sEMG electrode arrays (GR04MM1305, 64-channels, 4 mm IED,  OT Bioelettronica, Turin, Italy; electrode dimensions of approximately 2 × 1 mm, measured manually). Two arrays were placed over the thenar muscles and the HD-sEMG signals were acquired with a portable biosignal acquisition system \cite{koutsoftidis2022}. For P3, see Method 4.1.3 of the main text.\\ 

\noindent The noise analysis took into account all recording channels and the root-mean-square (RMS) amplitude of the noise was computed over the rest phase of the collected data where there was no muscle activation. Hence, the noise contributions include electrode-skin interface, as well as instrumentation noise from the recording electronics. The 20s plateau phase of the isometric contractions was used to estimate the RMS amplitude of the recorded signals. For SNR analysis, only the channels covering the thenar muscles were considered. 

\clearpage
\section*{Supplementary Table 2: \textbf{Dataset metadata. Participant sex, age, hand dimensions and palmar electrode array configuration.}}\label{si:info_participant}
\begin{table}[!htbp]
\centering
\small
\setlength{\tabcolsep}{8pt}
\begin{tabular}{lccccc}
\toprule
Participant ID & Sex & Age (years) & Hand length (mm) & Hand width (mm) & Palmar electrodes (n) \\
\midrule
s01 & F & 27 & 169 & 97  & 64 \\
s02 & F & 27 & 184 & 90  & 64 \\
s03 & M & 28 & 195 & 120 & 64 \\
s04 & F & 32 & 173 & 95  & 64 \\
s05 & F & 37 & 172 & 90  & 48 \\
s06 & M & 33 & 200 & 110 & 48 \\
s07 & F & 28 & 180 & 90  & 48 \\
s08 & M & 25 & 182 & 100 & 48 \\
s09 & F & 31 & 171 & 90  & 48 \\
s10 & M & 24 & 180 & 100 & 48 \\
s11 & M & 29 & 195 & 96  & 48 \\
s12 & F & 25 & 185 & 92  & 48 \\
s13 & F & 24 & 168 & 85  & 48 \\
s14 & M & 25 & 190 & 100 & 48 \\
s15 & F & 35 & 185 & 90  & 48 \\
s16 & M & 31 & 186 & 105 & 48 \\
s17 & F & 29 & 174 & 90  & 64 \\
\bottomrule
\end{tabular}

\vspace{4pt}
\begin{minipage}{\textwidth}
\footnotesize
F, female; M, male. Hand length was measured from the tip of the middle finger to the midpoints of the radial and ulnar notches at the wrist. Hand width was measured as the distance between the first metacarpal joint and the fifth metacarpal bone.
\end{minipage}
\end{table}

\clearpage
\section*{Supplementary Table 3: Classification accuracy per classifier and window configuration}\label{si:class_classifiers}
{\footnotesize\setlength{\tabcolsep}{4pt}\setlength{\LTleft}{0pt}\setlength{\LTright}{0pt}\setlength{\LTcapwidth}{\linewidth}
\begin{longtable}{@{\extracolsep{\fill}}lrrrrr@{}}
\toprule
& 250/0 & 250/75 & 500/0 & 500/75 & Pooled \\
\midrule
\endfirsthead
\toprule
& 250/0 & 250/75 & 500/0 & 500/75 & Pooled \\
\midrule
\endhead
\bottomrule
\endlastfoot
\multicolumn{6}{@{}l}{\itshape Dynamic, window-wise (W)}\\
\hspace*{2mm}LDA & 91.5 [89.4, 94.6] & 92.2 [89.7, 94.7] & 92.7 [90.2, 95.4] & 93.4 [90.8, 95.8] & 92.4 [90.1, 95.2] \\
\hspace*{2mm}MLR & 90.8 [87.1, 92.5] & 90.7 [86.9, 92.2] & 91.7 [87.8, 93.2] & 91.3 [88.2, 92.7] & 91.1 [87.5, 92.7] \\
\hspace*{2mm}MLP & 91.8 [89.2, 93.3] & 91.8 [89.0, 93.8] & 92.6 [89.7, 94.3] & 92.5 [90.5, 94.5] & 92.2 [89.8, 93.8] \\
\hspace*{2mm}RF & 88.9 [86.0, 91.8] & 89.6 [86.9, 91.7] & 88.6 [86.9, 91.5] & 89.5 [87.9, 92.3] & 89.2 [86.9, 92.0] \\
\hspace*{2mm}\textbf{Mean} & \textbf{91.3 [87.9, 92.4]} & \textbf{91.3 [88.4, 92.6]} & \textbf{91.9 [88.8, 92.8]} & \textbf{92.0 [89.3, 93.0]} & \textbf{91.6 [88.6, 92.7]} \\
\addlinespace[3pt]\multicolumn{6}{@{}l}{\itshape Dynamic, repetition-wise (R)}\\
\hspace*{2mm}LDA & 96.7 [96.7, 98.3] & 96.7 [96.7, 98.3] & 98.3 [96.7, 98.3] & 98.3 [96.7, 98.3] & 97.1 [96.7, 98.3] \\
\hspace*{2mm}MLR & 96.7 [96.7, 98.3] & 96.7 [96.7, 98.3] & 96.7 [95.0, 98.3] & 96.7 [96.7, 98.3] & 97.5 [96.2, 97.9] \\
\hspace*{2mm}MLP & 98.3 [96.7, 98.3] & 98.3 [96.7, 98.3] & 98.3 [96.7, 98.3] & 98.3 [96.7, 98.3] & 97.5 [96.7, 98.8] \\
\hspace*{2mm}RF & 95.0 [91.7, 96.7] & 96.7 [95.0, 98.3] & 95.0 [91.7, 96.7] & 95.0 [93.3, 96.7] & 95.4 [92.9, 97.1] \\
\hspace*{2mm}\textbf{Mean} & \textbf{97.1 [95.8, 97.9]} & \textbf{96.7 [95.8, 98.3]} & \textbf{97.1 [95.0, 97.9]} & \textbf{97.1 [95.8, 97.9]} & \textbf{97.1 [95.7, 98.2]} \\
\addlinespace[3pt]\multicolumn{6}{@{}l}{\itshape Isometric, window-wise (W)}\\
\hspace*{2mm}LDA & 98.2 [96.8, 99.1] & 98.2 [96.9, 99.1] & 98.3 [97.3, 99.4] & 98.6 [97.2, 99.2] & 98.3 [97.1, 99.2] \\
\hspace*{2mm}MLR & 97.4 [95.5, 98.8] & 97.3 [95.4, 98.6] & 97.8 [96.1, 99.2] & 97.6 [95.8, 99.0] & 97.4 [95.7, 98.8] \\
\hspace*{2mm}MLP & 98.0 [95.6, 99.4] & 98.1 [96.1, 99.0] & 98.0 [95.4, 99.4] & 98.1 [95.9, 99.5] & 98.0 [95.8, 99.3] \\
\hspace*{2mm}RF & 98.0 [96.5, 99.0] & 98.5 [96.9, 99.0] & 98.4 [96.8, 99.0] & 98.6 [97.3, 99.0] & 98.4 [97.0, 99.0] \\
\hspace*{2mm}\textbf{Mean} & \textbf{98.0 [96.1, 99.1]} & \textbf{98.0 [96.2, 99.1]} & \textbf{98.2 [96.5, 99.4]} & \textbf{98.2 [96.5, 99.3]} & \textbf{98.2 [96.3, 99.2]} \\
\addlinespace[3pt]\multicolumn{6}{@{}l}{\itshape Isometric, repetition-wise (R)}\\
\hspace*{2mm}LDA & 99.2 [99.2, 100.0] & 99.6 [99.0, 100.0] & 99.2 [99.0, 100.0] & 99.6 [99.0, 100.0] & 99.4 [99.0, 100.0] \\
\hspace*{2mm}MLR & 100.0 [99.8, 100.0] & 100.0 [99.2, 100.0] & 100.0 [99.2, 100.0] & 100.0 [99.2, 100.0] & 99.8 [99.3, 100.0] \\
\hspace*{2mm}MLP & 100.0 [100.0, 100.0] & 100.0 [99.8, 100.0] & 100.0 [99.2, 100.0] & 100.0 [99.2, 100.0] & 99.9 [99.8, 100.0] \\
\hspace*{2mm}RF & 99.6 [99.2, 100.0] & 99.6 [99.0, 100.0] & 99.2 [99.0, 100.0] & 99.2 [99.2, 100.0] & 99.6 [99.0, 100.0] \\
\hspace*{2mm}\textbf{Mean} & \textbf{99.7 [99.1, 100.0]} & \textbf{99.7 [98.8, 100.0]} & \textbf{99.7 [99.1, 100.0]} & \textbf{99.6 [99.1, 99.8]} & \textbf{99.7 [98.9, 99.9]} \\
\end{longtable}}

\noindent
Accuracy (\%) as median [Q1, Q3] across participants ($n=17$ dynamic, 16 isometric) of each participant's mean over the five leave-one-repetition-out folds, with both arrays (palmar + dorsal). Columns: window length (ms) / overlap (\%) and pooled (the per-participant mean of the four configurations). Mean is the per-participant mean of the four classifiers. Isometric, 24 classes (12 gestures at 10\% and 20\% MVC). LDA, linear discriminant analysis; MLR, multinomial logistic regression; MLP, multilayer perceptron; RF, random forest.

\clearpage
\begin{landscape}
\section*{Supplementary Table 4: Classification accuracy per participant}\label{si:class_subjects}
{\footnotesize\setlength{\tabcolsep}{4pt}\setlength{\LTleft}{0pt}\setlength{\LTright}{0pt}\setlength{\LTcapwidth}{\linewidth}
\begin{longtable}{@{\extracolsep{\fill}}c@{\hspace{2mm}}lrrrrrrrr@{}}
\toprule
& & \multicolumn{4}{c}{Dynamic} & \multicolumn{4}{c}{Isometric} \\
\cmidrule(lr){3-6}\cmidrule(lr){7-10}
 & & 250/0 & 250/75 & 500/0 & 500/75 & 250/0 & 250/75 & 500/0 & 500/75 \\
\midrule
\endfirsthead
\toprule
& & \multicolumn{4}{c}{Dynamic} & \multicolumn{4}{c}{Isometric} \\
\cmidrule(lr){3-6}\cmidrule(lr){7-10}
 & & 250/0 & 250/75 & 500/0 & 500/75 & 250/0 & 250/75 & 500/0 & 500/75 \\
\midrule
\endhead
\bottomrule
\endlastfoot
\multicolumn{10}{@{}l}{\bfseries s01}\\
W & LDA & 98.3$\,\pm\,$3.0 & 98.4$\,\pm\,$3.0 & 98.1$\,\pm\,$3.4 & 98.3$\,\pm\,$3.0 & 99.0$\,\pm\,$1.8 & 98.9$\,\pm\,$1.9 & 99.4$\,\pm\,$1.4 & 99.1$\,\pm\,$1.7 \\
 & MLR & 96.9$\,\pm\,$5.6 & 97.0$\,\pm\,$5.4 & 97.1$\,\pm\,$5.3 & 97.1$\,\pm\,$5.4 & 99.2$\,\pm\,$1.2 & 99.3$\,\pm\,$1.0 & 99.8$\,\pm\,$0.5 & 99.7$\,\pm\,$0.7 \\
 & MLP & 98.4$\,\pm\,$3.4 & 98.5$\,\pm\,$2.8 & 98.1$\,\pm\,$3.5 & 97.6$\,\pm\,$5.0 & 99.4$\,\pm\,$1.3 & 99.1$\,\pm\,$1.6 & 99.4$\,\pm\,$1.1 & 99.5$\,\pm\,$1.0 \\
 & RF & 98.2$\,\pm\,$2.8 & 98.4$\,\pm\,$2.7 & 98.4$\,\pm\,$3.0 & 98.4$\,\pm\,$2.8 & 99.1$\,\pm\,$1.3 & 98.9$\,\pm\,$1.5 & 99.1$\,\pm\,$0.9 & 99.0$\,\pm\,$1.4 \\
 & \textbf{Mean} & \textbf{98.0$\,\pm\,$3.7} & \textbf{98.1$\,\pm\,$3.4} & \textbf{97.9$\,\pm\,$3.8} & \textbf{97.9$\,\pm\,$4.1} & \textbf{99.2$\,\pm\,$1.3} & \textbf{99.1$\,\pm\,$1.5} & \textbf{99.4$\,\pm\,$0.9} & \textbf{99.3$\,\pm\,$1.1} \\
R & LDA & 98.3$\,\pm\,$3.7 & 98.3$\,\pm\,$3.7 & 98.3$\,\pm\,$3.7 & 98.3$\,\pm\,$3.7 & 100.0$\,\pm\,$0.0 & 100.0$\,\pm\,$0.0 & 100.0$\,\pm\,$0.0 & 100.0$\,\pm\,$0.0 \\
 & MLR & 98.3$\,\pm\,$3.7 & 98.3$\,\pm\,$3.7 & 98.3$\,\pm\,$3.7 & 98.3$\,\pm\,$3.7 & 100.0$\,\pm\,$0.0 & 100.0$\,\pm\,$0.0 & 100.0$\,\pm\,$0.0 & 100.0$\,\pm\,$0.0 \\
 & MLP & 100.0$\,\pm\,$0.0 & 98.3$\,\pm\,$3.7 & 98.3$\,\pm\,$3.7 & 98.3$\,\pm\,$3.7 & 100.0$\,\pm\,$0.0 & 100.0$\,\pm\,$0.0 & 100.0$\,\pm\,$0.0 & 100.0$\,\pm\,$0.0 \\
 & RF & 98.3$\,\pm\,$3.7 & 98.3$\,\pm\,$3.7 & 98.3$\,\pm\,$3.7 & 98.3$\,\pm\,$3.7 & 100.0$\,\pm\,$0.0 & 100.0$\,\pm\,$0.0 & 100.0$\,\pm\,$0.0 & 100.0$\,\pm\,$0.0 \\
 & \textbf{Mean} & \textbf{98.8$\,\pm\,$2.8} & \textbf{98.3$\,\pm\,$3.7} & \textbf{98.3$\,\pm\,$3.7} & \textbf{98.3$\,\pm\,$3.7} & \textbf{100.0$\,\pm\,$0.0} & \textbf{100.0$\,\pm\,$0.0} & \textbf{100.0$\,\pm\,$0.0} & \textbf{100.0$\,\pm\,$0.0} \\
\addlinespace[3pt]\multicolumn{10}{@{}l}{\bfseries s02}\\
W & LDA & 94.6$\,\pm\,$6.2 & 94.7$\,\pm\,$6.3 & 95.8$\,\pm\,$4.8 & 95.8$\,\pm\,$5.0 & -- & -- & -- & -- \\
 & MLR & 93.7$\,\pm\,$6.1 & 93.8$\,\pm\,$5.9 & 94.6$\,\pm\,$5.8 & 94.7$\,\pm\,$5.6 & -- & -- & -- & -- \\
 & MLP & 94.1$\,\pm\,$6.5 & 94.2$\,\pm\,$5.5 & 95.4$\,\pm\,$5.3 & 95.7$\,\pm\,$4.9 & -- & -- & -- & -- \\
 & RF & 91.8$\,\pm\,$7.3 & 91.4$\,\pm\,$8.4 & 91.8$\,\pm\,$7.9 & 92.9$\,\pm\,$7.1 & -- & -- & -- & -- \\
 & \textbf{Mean} & \textbf{93.5$\,\pm\,$6.5} & \textbf{93.5$\,\pm\,$6.5} & \textbf{94.4$\,\pm\,$5.9} & \textbf{94.8$\,\pm\,$5.6} & \textbf{--} & \textbf{--} & \textbf{--} & \textbf{--} \\
R & LDA & 98.3$\,\pm\,$3.7 & 98.3$\,\pm\,$3.7 & 98.3$\,\pm\,$3.7 & 98.3$\,\pm\,$3.7 & -- & -- & -- & -- \\
 & MLR & 100.0$\,\pm\,$0.0 & 100.0$\,\pm\,$0.0 & 100.0$\,\pm\,$0.0 & 100.0$\,\pm\,$0.0 & -- & -- & -- & -- \\
 & MLP & 100.0$\,\pm\,$0.0 & 100.0$\,\pm\,$0.0 & 98.3$\,\pm\,$3.7 & 98.3$\,\pm\,$3.7 & -- & -- & -- & -- \\
 & RF & 96.7$\,\pm\,$4.6 & 96.7$\,\pm\,$4.6 & 95.0$\,\pm\,$7.5 & 96.7$\,\pm\,$4.6 & -- & -- & -- & -- \\
 & \textbf{Mean} & \textbf{98.8$\,\pm\,$1.9} & \textbf{98.8$\,\pm\,$1.9} & \textbf{97.9$\,\pm\,$2.9} & \textbf{98.3$\,\pm\,$2.7} & \textbf{--} & \textbf{--} & \textbf{--} & \textbf{--} \\
\addlinespace[3pt]\multicolumn{10}{@{}l}{\bfseries s03}\\
W & LDA & 89.4$\,\pm\,$10.1 & 89.9$\,\pm\,$9.7 & 90.2$\,\pm\,$9.2 & 90.8$\,\pm\,$8.7 & 97.8$\,\pm\,$2.2 & 98.0$\,\pm\,$1.9 & 98.2$\,\pm\,$1.9 & 98.4$\,\pm\,$1.7 \\
 & MLR & 90.1$\,\pm\,$9.7 & 89.7$\,\pm\,$9.5 & 90.1$\,\pm\,$9.6 & 89.8$\,\pm\,$9.4 & 97.2$\,\pm\,$3.2 & 96.9$\,\pm\,$3.5 & 96.7$\,\pm\,$3.8 & 97.1$\,\pm\,$3.6 \\
 & MLP & 89.4$\,\pm\,$10.3 & 89.1$\,\pm\,$10.7 & 90.3$\,\pm\,$8.9 & 90.5$\,\pm\,$9.0 & 98.1$\,\pm\,$1.9 & 98.3$\,\pm\,$1.8 & 97.6$\,\pm\,$2.1 & 98.2$\,\pm\,$1.2 \\
 & RF & 87.0$\,\pm\,$13.0 & 89.2$\,\pm\,$11.0 & 87.7$\,\pm\,$11.9 & 88.0$\,\pm\,$12.4 & 96.7$\,\pm\,$3.7 & 97.4$\,\pm\,$3.3 & 96.5$\,\pm\,$3.5 & 98.0$\,\pm\,$2.7 \\
 & \textbf{Mean} & \textbf{89.0$\,\pm\,$10.7} & \textbf{89.5$\,\pm\,$10.1} & \textbf{89.6$\,\pm\,$9.9} & \textbf{89.8$\,\pm\,$9.8} & \textbf{97.4$\,\pm\,$2.6} & \textbf{97.7$\,\pm\,$2.5} & \textbf{97.2$\,\pm\,$2.7} & \textbf{97.9$\,\pm\,$2.2} \\
R & LDA & 96.7$\,\pm\,$4.6 & 96.7$\,\pm\,$4.6 & 96.7$\,\pm\,$4.6 & 96.7$\,\pm\,$4.6 & 99.2$\,\pm\,$1.9 & 100.0$\,\pm\,$0.0 & 99.2$\,\pm\,$1.9 & 100.0$\,\pm\,$0.0 \\
 & MLR & 95.0$\,\pm\,$7.5 & 95.0$\,\pm\,$7.5 & 95.0$\,\pm\,$7.5 & 93.3$\,\pm\,$9.1 & 100.0$\,\pm\,$0.0 & 99.2$\,\pm\,$1.9 & 99.2$\,\pm\,$1.9 & 100.0$\,\pm\,$0.0 \\
 & MLP & 96.7$\,\pm\,$4.6 & 96.7$\,\pm\,$4.6 & 96.7$\,\pm\,$4.6 & 96.7$\,\pm\,$4.6 & 100.0$\,\pm\,$0.0 & 100.0$\,\pm\,$0.0 & 99.2$\,\pm\,$1.9 & 100.0$\,\pm\,$0.0 \\
 & RF & 91.7$\,\pm\,$11.8 & 95.0$\,\pm\,$7.5 & 91.7$\,\pm\,$11.8 & 93.3$\,\pm\,$10.9 & 99.2$\,\pm\,$1.9 & 99.2$\,\pm\,$1.9 & 99.2$\,\pm\,$1.9 & 99.2$\,\pm\,$1.9 \\
 & \textbf{Mean} & \textbf{95.0$\,\pm\,$6.8} & \textbf{95.8$\,\pm\,$5.9} & \textbf{95.0$\,\pm\,$6.8} & \textbf{95.0$\,\pm\,$7.0} & \textbf{99.6$\,\pm\,$0.6} & \textbf{99.6$\,\pm\,$0.6} & \textbf{99.2$\,\pm\,$1.4} & \textbf{99.8$\,\pm\,$0.5} \\
\addlinespace[3pt]\multicolumn{10}{@{}l}{\bfseries s04}\\
W & LDA & 96.3$\,\pm\,$5.7 & 96.8$\,\pm\,$5.1 & 97.0$\,\pm\,$4.8 & 97.2$\,\pm\,$4.5 & 100.0$\,\pm\,$0.0 & 100.0$\,\pm\,$0.0 & 100.0$\,\pm\,$0.0 & 100.0$\,\pm\,$0.0 \\
 & MLR & 93.0$\,\pm\,$8.3 & 92.9$\,\pm\,$8.2 & 93.6$\,\pm\,$8.0 & 93.2$\,\pm\,$8.1 & 99.8$\,\pm\,$0.3 & 99.8$\,\pm\,$0.3 & 99.9$\,\pm\,$0.2 & 99.9$\,\pm\,$0.2 \\
 & MLP & 93.7$\,\pm\,$8.5 & 94.6$\,\pm\,$6.7 & 94.8$\,\pm\,$7.0 & 95.1$\,\pm\,$6.5 & 100.0$\,\pm\,$0.0 & 99.9$\,\pm\,$0.1 & 100.0$\,\pm\,$0.0 & 100.0$\,\pm\,$0.0 \\
 & RF & 94.8$\,\pm\,$6.6 & 94.7$\,\pm\,$7.0 & 95.2$\,\pm\,$6.2 & 94.7$\,\pm\,$7.0 & 99.8$\,\pm\,$0.3 & 99.8$\,\pm\,$0.5 & 99.9$\,\pm\,$0.2 & 99.7$\,\pm\,$0.6 \\
 & \textbf{Mean} & \textbf{94.5$\,\pm\,$7.2} & \textbf{94.7$\,\pm\,$6.7} & \textbf{95.2$\,\pm\,$6.5} & \textbf{95.1$\,\pm\,$6.5} & \textbf{99.9$\,\pm\,$0.1} & \textbf{99.9$\,\pm\,$0.2} & \textbf{99.9$\,\pm\,$0.1} & \textbf{99.9$\,\pm\,$0.2} \\
R & LDA & 98.3$\,\pm\,$3.7 & 98.3$\,\pm\,$3.7 & 98.3$\,\pm\,$3.7 & 98.3$\,\pm\,$3.7 & 100.0$\,\pm\,$0.0 & 100.0$\,\pm\,$0.0 & 100.0$\,\pm\,$0.0 & 100.0$\,\pm\,$0.0 \\
 & MLR & 96.7$\,\pm\,$4.6 & 96.7$\,\pm\,$4.6 & 96.7$\,\pm\,$4.6 & 98.3$\,\pm\,$3.7 & 100.0$\,\pm\,$0.0 & 100.0$\,\pm\,$0.0 & 100.0$\,\pm\,$0.0 & 100.0$\,\pm\,$0.0 \\
 & MLP & 98.3$\,\pm\,$3.7 & 96.7$\,\pm\,$4.6 & 96.7$\,\pm\,$4.6 & 96.7$\,\pm\,$4.6 & 100.0$\,\pm\,$0.0 & 100.0$\,\pm\,$0.0 & 100.0$\,\pm\,$0.0 & 100.0$\,\pm\,$0.0 \\
 & RF & 96.7$\,\pm\,$4.6 & 96.7$\,\pm\,$4.6 & 96.7$\,\pm\,$4.6 & 96.7$\,\pm\,$4.6 & 100.0$\,\pm\,$0.0 & 100.0$\,\pm\,$0.0 & 100.0$\,\pm\,$0.0 & 100.0$\,\pm\,$0.0 \\
 & \textbf{Mean} & \textbf{97.5$\,\pm\,$3.4} & \textbf{97.1$\,\pm\,$4.1} & \textbf{97.1$\,\pm\,$4.1} & \textbf{97.5$\,\pm\,$3.4} & \textbf{100.0$\,\pm\,$0.0} & \textbf{100.0$\,\pm\,$0.0} & \textbf{100.0$\,\pm\,$0.0} & \textbf{100.0$\,\pm\,$0.0} \\
\addlinespace[3pt]\multicolumn{10}{@{}l}{\bfseries s05}\\
W & LDA & 92.5$\,\pm\,$7.4 & 92.8$\,\pm\,$7.0 & 92.9$\,\pm\,$7.4 & 93.7$\,\pm\,$7.0 & 96.4$\,\pm\,$4.0 & 96.8$\,\pm\,$3.5 & 97.1$\,\pm\,$3.3 & 97.2$\,\pm\,$2.9 \\
 & MLR & 91.9$\,\pm\,$6.5 & 91.6$\,\pm\,$6.6 & 92.6$\,\pm\,$6.9 & 92.5$\,\pm\,$6.2 & 95.4$\,\pm\,$3.8 & 95.5$\,\pm\,$3.6 & 96.1$\,\pm\,$3.8 & 95.9$\,\pm\,$3.1 \\
 & MLP & 93.2$\,\pm\,$6.0 & 93.6$\,\pm\,$6.3 & 94.2$\,\pm\,$5.5 & 93.4$\,\pm\,$5.9 & 95.2$\,\pm\,$4.3 & 95.6$\,\pm\,$4.2 & 95.2$\,\pm\,$4.6 & 95.9$\,\pm\,$3.6 \\
 & RF & 92.0$\,\pm\,$6.4 & 92.3$\,\pm\,$6.8 & 91.5$\,\pm\,$7.5 & 92.3$\,\pm\,$7.1 & 97.5$\,\pm\,$3.2 & 97.1$\,\pm\,$2.6 & 98.2$\,\pm\,$2.2 & 98.4$\,\pm\,$1.8 \\
 & \textbf{Mean} & \textbf{92.4$\,\pm\,$6.6} & \textbf{92.6$\,\pm\,$6.6} & \textbf{92.8$\,\pm\,$6.8} & \textbf{93.0$\,\pm\,$6.4} & \textbf{96.1$\,\pm\,$3.7} & \textbf{96.3$\,\pm\,$3.4} & \textbf{96.7$\,\pm\,$3.3} & \textbf{96.9$\,\pm\,$2.7} \\
R & LDA & 96.7$\,\pm\,$4.6 & 98.3$\,\pm\,$3.7 & 96.7$\,\pm\,$4.6 & 96.7$\,\pm\,$4.6 & 99.2$\,\pm\,$1.9 & 99.2$\,\pm\,$1.9 & 99.2$\,\pm\,$1.9 & 99.2$\,\pm\,$1.9 \\
 & MLR & 100.0$\,\pm\,$0.0 & 100.0$\,\pm\,$0.0 & 100.0$\,\pm\,$0.0 & 100.0$\,\pm\,$0.0 & 100.0$\,\pm\,$0.0 & 100.0$\,\pm\,$0.0 & 100.0$\,\pm\,$0.0 & 99.2$\,\pm\,$1.9 \\
 & MLP & 98.3$\,\pm\,$3.7 & 98.3$\,\pm\,$3.7 & 100.0$\,\pm\,$0.0 & 98.3$\,\pm\,$3.7 & 100.0$\,\pm\,$0.0 & 100.0$\,\pm\,$0.0 & 100.0$\,\pm\,$0.0 & 100.0$\,\pm\,$0.0 \\
 & RF & 96.7$\,\pm\,$4.6 & 98.3$\,\pm\,$3.7 & 96.7$\,\pm\,$4.6 & 96.7$\,\pm\,$4.6 & 100.0$\,\pm\,$0.0 & 99.2$\,\pm\,$1.9 & 100.0$\,\pm\,$0.0 & 100.0$\,\pm\,$0.0 \\
 & \textbf{Mean} & \textbf{97.9$\,\pm\,$2.9} & \textbf{98.8$\,\pm\,$2.8} & \textbf{98.3$\,\pm\,$2.3} & \textbf{97.9$\,\pm\,$2.9} & \textbf{99.8$\,\pm\,$0.5} & \textbf{99.6$\,\pm\,$0.6} & \textbf{99.8$\,\pm\,$0.5} & \textbf{99.6$\,\pm\,$0.9} \\
\addlinespace[3pt]\multicolumn{10}{@{}l}{\bfseries s06}\\
W & LDA & 91.1$\,\pm\,$9.2 & 91.5$\,\pm\,$9.1 & 91.6$\,\pm\,$8.4 & 92.0$\,\pm\,$8.8 & 99.4$\,\pm\,$1.3 & 99.5$\,\pm\,$1.1 & 99.5$\,\pm\,$1.2 & 99.6$\,\pm\,$1.0 \\
 & MLR & 91.9$\,\pm\,$7.5 & 91.9$\,\pm\,$7.6 & 92.4$\,\pm\,$7.8 & 92.3$\,\pm\,$7.2 & 99.3$\,\pm\,$0.9 & 99.4$\,\pm\,$1.0 & 99.7$\,\pm\,$0.5 & 99.7$\,\pm\,$0.6 \\
 & MLP & 91.8$\,\pm\,$7.7 & 91.8$\,\pm\,$8.1 & 92.3$\,\pm\,$8.2 & 93.1$\,\pm\,$7.4 & 99.8$\,\pm\,$0.3 & 99.6$\,\pm\,$0.8 & 99.5$\,\pm\,$0.6 & 99.7$\,\pm\,$0.6 \\
 & RF & 91.4$\,\pm\,$9.7 & 91.7$\,\pm\,$9.2 & 91.2$\,\pm\,$10.2 & 92.1$\,\pm\,$8.4 & 99.4$\,\pm\,$1.3 & 99.0$\,\pm\,$1.3 & 99.6$\,\pm\,$0.9 & 99.4$\,\pm\,$1.3 \\
 & \textbf{Mean} & \textbf{91.5$\,\pm\,$8.5} & \textbf{91.7$\,\pm\,$8.5} & \textbf{91.9$\,\pm\,$8.6} & \textbf{92.4$\,\pm\,$7.9} & \textbf{99.5$\,\pm\,$0.9} & \textbf{99.4$\,\pm\,$1.0} & \textbf{99.6$\,\pm\,$0.8} & \textbf{99.6$\,\pm\,$0.8} \\
R & LDA & 95.0$\,\pm\,$7.5 & 96.7$\,\pm\,$7.5 & 98.3$\,\pm\,$3.7 & 98.3$\,\pm\,$3.7 & 99.2$\,\pm\,$1.9 & 99.2$\,\pm\,$1.9 & 99.2$\,\pm\,$1.9 & 99.2$\,\pm\,$1.9 \\
 & MLR & 98.3$\,\pm\,$3.7 & 98.3$\,\pm\,$3.7 & 96.7$\,\pm\,$7.5 & 96.7$\,\pm\,$7.5 & 100.0$\,\pm\,$0.0 & 100.0$\,\pm\,$0.0 & 100.0$\,\pm\,$0.0 & 100.0$\,\pm\,$0.0 \\
 & MLP & 98.3$\,\pm\,$3.7 & 98.3$\,\pm\,$3.7 & 98.3$\,\pm\,$3.7 & 98.3$\,\pm\,$3.7 & 100.0$\,\pm\,$0.0 & 100.0$\,\pm\,$0.0 & 100.0$\,\pm\,$0.0 & 100.0$\,\pm\,$0.0 \\
 & RF & 100.0$\,\pm\,$0.0 & 100.0$\,\pm\,$0.0 & 100.0$\,\pm\,$0.0 & 100.0$\,\pm\,$0.0 & 99.2$\,\pm\,$1.9 & 100.0$\,\pm\,$0.0 & 100.0$\,\pm\,$0.0 & 99.2$\,\pm\,$1.9 \\
 & \textbf{Mean} & \textbf{97.9$\,\pm\,$3.6} & \textbf{98.3$\,\pm\,$3.7} & \textbf{98.3$\,\pm\,$3.7} & \textbf{98.3$\,\pm\,$3.7} & \textbf{99.6$\,\pm\,$0.9} & \textbf{99.8$\,\pm\,$0.5} & \textbf{99.8$\,\pm\,$0.5} & \textbf{99.6$\,\pm\,$0.9} \\
\addlinespace[3pt]\multicolumn{10}{@{}l}{\bfseries s07}\\
W & LDA & 83.4$\,\pm\,$16.7 & 83.8$\,\pm\,$16.4 & 84.6$\,\pm\,$16.4 & 85.4$\,\pm\,$15.6 & 95.0$\,\pm\,$4.4 & 95.6$\,\pm\,$4.5 & 96.1$\,\pm\,$4.4 & 96.8$\,\pm\,$4.0 \\
 & MLR & 83.6$\,\pm\,$15.5 & 83.8$\,\pm\,$15.5 & 84.4$\,\pm\,$15.5 & 84.1$\,\pm\,$16.0 & 93.5$\,\pm\,$4.0 & 94.0$\,\pm\,$4.9 & 94.5$\,\pm\,$4.4 & 95.0$\,\pm\,$4.8 \\
 & MLP & 85.5$\,\pm\,$13.7 & 87.1$\,\pm\,$12.6 & 86.1$\,\pm\,$13.4 & 86.4$\,\pm\,$12.6 & 91.9$\,\pm\,$4.8 & 93.6$\,\pm\,$4.5 & 93.0$\,\pm\,$4.5 & 94.5$\,\pm\,$4.8 \\
 & RF & 75.3$\,\pm\,$16.8 & 76.3$\,\pm\,$18.0 & 76.6$\,\pm\,$18.0 & 77.8$\,\pm\,$17.3 & 94.9$\,\pm\,$6.0 & 95.8$\,\pm\,$6.3 & 95.9$\,\pm\,$5.8 & 96.4$\,\pm\,$6.1 \\
 & \textbf{Mean} & \textbf{81.9$\,\pm\,$15.5} & \textbf{82.8$\,\pm\,$15.4} & \textbf{82.9$\,\pm\,$15.7} & \textbf{83.4$\,\pm\,$15.2} & \textbf{93.8$\,\pm\,$4.8} & \textbf{94.7$\,\pm\,$5.0} & \textbf{94.9$\,\pm\,$4.7} & \textbf{95.7$\,\pm\,$4.9} \\
R & LDA & 85.0$\,\pm\,$18.1 & 85.0$\,\pm\,$18.1 & 85.0$\,\pm\,$18.1 & 86.7$\,\pm\,$17.3 & 99.2$\,\pm\,$1.9 & 98.3$\,\pm\,$3.7 & 98.3$\,\pm\,$3.7 & 98.3$\,\pm\,$3.7 \\
 & MLR & 90.0$\,\pm\,$14.9 & 91.7$\,\pm\,$14.4 & 88.3$\,\pm\,$12.6 & 90.0$\,\pm\,$18.1 & 97.5$\,\pm\,$5.6 & 98.3$\,\pm\,$3.7 & 97.5$\,\pm\,$5.6 & 96.7$\,\pm\,$5.4 \\
 & MLP & 90.0$\,\pm\,$14.9 & 91.7$\,\pm\,$14.4 & 90.0$\,\pm\,$10.9 & 90.0$\,\pm\,$10.9 & 97.5$\,\pm\,$5.6 & 98.3$\,\pm\,$3.7 & 97.5$\,\pm\,$3.7 & 98.3$\,\pm\,$3.7 \\
 & RF & 80.0$\,\pm\,$22.5 & 81.7$\,\pm\,$23.9 & 78.3$\,\pm\,$22.5 & 80.0$\,\pm\,$22.5 & 96.7$\,\pm\,$7.5 & 96.7$\,\pm\,$7.5 & 97.5$\,\pm\,$5.6 & 97.5$\,\pm\,$5.6 \\
 & \textbf{Mean} & \textbf{86.2$\,\pm\,$17.2} & \textbf{87.5$\,\pm\,$17.4} & \textbf{85.4$\,\pm\,$15.7} & \textbf{86.7$\,\pm\,$16.8} & \textbf{97.7$\,\pm\,$5.1} & \textbf{97.9$\,\pm\,$4.7} & \textbf{97.7$\,\pm\,$4.6} & \textbf{97.7$\,\pm\,$4.6} \\
\addlinespace[3pt]\multicolumn{10}{@{}l}{\bfseries s08}\\
W & LDA & 95.2$\,\pm\,$4.5 & 95.3$\,\pm\,$4.4 & 95.4$\,\pm\,$5.0 & 95.9$\,\pm\,$4.6 & 96.5$\,\pm\,$3.1 & 96.9$\,\pm\,$3.0 & 97.3$\,\pm\,$3.3 & 96.9$\,\pm\,$3.7 \\
 & MLR & 91.4$\,\pm\,$7.6 & 91.3$\,\pm\,$7.8 & 92.1$\,\pm\,$7.3 & 91.3$\,\pm\,$8.2 & 95.5$\,\pm\,$3.7 & 95.1$\,\pm\,$4.6 & 96.6$\,\pm\,$3.8 & 96.2$\,\pm\,$4.3 \\
 & MLP & 92.9$\,\pm\,$5.7 & 93.8$\,\pm\,$5.7 & 94.0$\,\pm\,$6.2 & 94.5$\,\pm\,$5.6 & 96.2$\,\pm\,$3.8 & 96.3$\,\pm\,$3.5 & 95.9$\,\pm\,$4.2 & 96.9$\,\pm\,$3.7 \\
 & RF & 88.9$\,\pm\,$8.5 & 89.7$\,\pm\,$7.8 & 89.0$\,\pm\,$7.9 & 90.2$\,\pm\,$7.8 & 94.1$\,\pm\,$5.2 & 94.4$\,\pm\,$5.1 & 95.9$\,\pm\,$4.1 & 95.5$\,\pm\,$4.3 \\
 & \textbf{Mean} & \textbf{92.1$\,\pm\,$6.4} & \textbf{92.5$\,\pm\,$6.2} & \textbf{92.7$\,\pm\,$6.4} & \textbf{93.0$\,\pm\,$6.3} & \textbf{95.6$\,\pm\,$3.9} & \textbf{95.7$\,\pm\,$4.0} & \textbf{96.4$\,\pm\,$3.7} & \textbf{96.4$\,\pm\,$3.9} \\
R & LDA & 98.3$\,\pm\,$3.7 & 98.3$\,\pm\,$3.7 & 98.3$\,\pm\,$3.7 & 98.3$\,\pm\,$3.7 & 98.3$\,\pm\,$2.3 & 98.3$\,\pm\,$2.3 & 98.3$\,\pm\,$3.7 & 98.3$\,\pm\,$2.3 \\
 & MLR & 98.3$\,\pm\,$3.7 & 98.3$\,\pm\,$3.7 & 96.7$\,\pm\,$4.6 & 98.3$\,\pm\,$3.7 & 100.0$\,\pm\,$0.0 & 100.0$\,\pm\,$0.0 & 100.0$\,\pm\,$0.0 & 100.0$\,\pm\,$0.0 \\
 & MLP & 98.3$\,\pm\,$3.7 & 100.0$\,\pm\,$0.0 & 98.3$\,\pm\,$3.7 & 98.3$\,\pm\,$3.7 & 100.0$\,\pm\,$0.0 & 100.0$\,\pm\,$0.0 & 100.0$\,\pm\,$0.0 & 100.0$\,\pm\,$0.0 \\
 & RF & 96.7$\,\pm\,$4.6 & 96.7$\,\pm\,$4.6 & 96.7$\,\pm\,$4.6 & 95.0$\,\pm\,$7.5 & 96.7$\,\pm\,$3.5 & 96.7$\,\pm\,$3.5 & 98.3$\,\pm\,$2.3 & 97.5$\,\pm\,$2.3 \\
 & \textbf{Mean} & \textbf{97.9$\,\pm\,$3.6} & \textbf{98.3$\,\pm\,$2.7} & \textbf{97.5$\,\pm\,$3.7} & \textbf{97.5$\,\pm\,$4.5} & \textbf{98.7$\,\pm\,$1.4} & \textbf{98.7$\,\pm\,$1.4} & \textbf{99.2$\,\pm\,$1.4} & \textbf{99.0$\,\pm\,$1.0} \\
\addlinespace[3pt]\multicolumn{10}{@{}l}{\bfseries s09}\\
W & LDA & 93.3$\,\pm\,$7.1 & 93.7$\,\pm\,$7.1 & 94.3$\,\pm\,$6.5 & 94.8$\,\pm\,$6.3 & 99.7$\,\pm\,$0.6 & 99.8$\,\pm\,$0.5 & 99.9$\,\pm\,$0.2 & 99.9$\,\pm\,$0.3 \\
 & MLR & 92.5$\,\pm\,$7.6 & 92.2$\,\pm\,$7.8 & 93.2$\,\pm\,$7.0 & 92.7$\,\pm\,$7.5 & 98.6$\,\pm\,$1.9 & 98.3$\,\pm\,$2.3 & 99.0$\,\pm\,$1.8 & 98.5$\,\pm\,$2.2 \\
 & MLP & 93.3$\,\pm\,$7.2 & 93.4$\,\pm\,$7.7 & 94.3$\,\pm\,$6.5 & 93.8$\,\pm\,$7.6 & 99.5$\,\pm\,$0.8 & 99.5$\,\pm\,$0.6 & 99.8$\,\pm\,$0.5 & 99.8$\,\pm\,$0.4 \\
 & RF & 89.1$\,\pm\,$12.4 & 89.6$\,\pm\,$11.7 & 88.5$\,\pm\,$13.1 & 89.4$\,\pm\,$12.2 & 98.8$\,\pm\,$1.3 & 98.6$\,\pm\,$1.8 & 99.0$\,\pm\,$1.5 & 99.0$\,\pm\,$1.2 \\
 & \textbf{Mean} & \textbf{92.1$\,\pm\,$8.5} & \textbf{92.2$\,\pm\,$8.5} & \textbf{92.6$\,\pm\,$8.2} & \textbf{92.7$\,\pm\,$8.4} & \textbf{99.1$\,\pm\,$1.1} & \textbf{99.1$\,\pm\,$1.3} & \textbf{99.4$\,\pm\,$1.0} & \textbf{99.3$\,\pm\,$1.0} \\
R & LDA & 98.3$\,\pm\,$3.7 & 98.3$\,\pm\,$3.7 & 98.3$\,\pm\,$3.7 & 98.3$\,\pm\,$3.7 & 100.0$\,\pm\,$0.0 & 100.0$\,\pm\,$0.0 & 100.0$\,\pm\,$0.0 & 100.0$\,\pm\,$0.0 \\
 & MLR & 98.3$\,\pm\,$3.7 & 98.3$\,\pm\,$3.7 & 98.3$\,\pm\,$3.7 & 96.7$\,\pm\,$7.5 & 99.2$\,\pm\,$1.9 & 99.2$\,\pm\,$1.9 & 99.2$\,\pm\,$1.9 & 99.2$\,\pm\,$1.9 \\
 & MLP & 96.7$\,\pm\,$7.5 & 96.7$\,\pm\,$7.5 & 98.3$\,\pm\,$3.7 & 98.3$\,\pm\,$3.7 & 100.0$\,\pm\,$0.0 & 100.0$\,\pm\,$0.0 & 100.0$\,\pm\,$0.0 & 100.0$\,\pm\,$0.0 \\
 & RF & 98.3$\,\pm\,$3.7 & 98.3$\,\pm\,$3.7 & 96.7$\,\pm\,$7.5 & 96.7$\,\pm\,$4.6 & 100.0$\,\pm\,$0.0 & 99.2$\,\pm\,$1.9 & 99.2$\,\pm\,$1.9 & 100.0$\,\pm\,$0.0 \\
 & \textbf{Mean} & \textbf{97.9$\,\pm\,$4.7} & \textbf{97.9$\,\pm\,$4.7} & \textbf{97.9$\,\pm\,$3.6} & \textbf{97.5$\,\pm\,$4.5} & \textbf{99.8$\,\pm\,$0.5} & \textbf{99.6$\,\pm\,$0.9} & \textbf{99.6$\,\pm\,$0.9} & \textbf{99.8$\,\pm\,$0.5} \\
\addlinespace[3pt]\multicolumn{10}{@{}l}{\bfseries s10}\\
W & LDA & 89.8$\,\pm\,$8.4 & 89.9$\,\pm\,$8.6 & 91.1$\,\pm\,$7.9 & 91.4$\,\pm\,$8.1 & 97.0$\,\pm\,$3.7 & 97.5$\,\pm\,$3.3 & 97.5$\,\pm\,$3.4 & 97.6$\,\pm\,$3.6 \\
 & MLR & 87.3$\,\pm\,$7.9 & 86.9$\,\pm\,$7.7 & 88.8$\,\pm\,$7.6 & 88.3$\,\pm\,$7.5 & 95.7$\,\pm\,$4.1 & 95.7$\,\pm\,$3.5 & 95.9$\,\pm\,$3.4 & 95.5$\,\pm\,$4.3 \\
 & MLP & 89.2$\,\pm\,$6.8 & 89.3$\,\pm\,$7.5 & 91.4$\,\pm\,$6.8 & 90.9$\,\pm\,$6.4 & 95.1$\,\pm\,$4.2 & 95.6$\,\pm\,$4.1 & 95.2$\,\pm\,$4.1 & 95.5$\,\pm\,$4.4 \\
 & RF & 85.1$\,\pm\,$11.1 & 85.5$\,\pm\,$11.0 & 86.0$\,\pm\,$11.3 & 86.7$\,\pm\,$10.4 & 96.9$\,\pm\,$3.0 & 97.4$\,\pm\,$3.1 & 97.3$\,\pm\,$3.2 & 97.3$\,\pm\,$3.3 \\
 & \textbf{Mean} & \textbf{87.8$\,\pm\,$8.4} & \textbf{87.9$\,\pm\,$8.6} & \textbf{89.3$\,\pm\,$8.2} & \textbf{89.4$\,\pm\,$7.9} & \textbf{96.1$\,\pm\,$3.6} & \textbf{96.6$\,\pm\,$3.4} & \textbf{96.5$\,\pm\,$3.4} & \textbf{96.5$\,\pm\,$3.8} \\
R & LDA & 96.7$\,\pm\,$4.6 & 96.7$\,\pm\,$4.6 & 96.7$\,\pm\,$4.6 & 96.7$\,\pm\,$4.6 & 98.3$\,\pm\,$3.7 & 98.3$\,\pm\,$3.7 & 98.3$\,\pm\,$3.7 & 98.3$\,\pm\,$3.7 \\
 & MLR & 96.7$\,\pm\,$4.6 & 96.7$\,\pm\,$4.6 & 100.0$\,\pm\,$0.0 & 98.3$\,\pm\,$3.7 & 99.2$\,\pm\,$1.9 & 99.2$\,\pm\,$1.9 & 99.2$\,\pm\,$1.9 & 99.2$\,\pm\,$1.9 \\
 & MLP & 100.0$\,\pm\,$0.0 & 96.7$\,\pm\,$4.6 & 100.0$\,\pm\,$0.0 & 98.3$\,\pm\,$3.7 & 98.3$\,\pm\,$2.3 & 98.3$\,\pm\,$2.3 & 99.2$\,\pm\,$1.9 & 98.3$\,\pm\,$3.7 \\
 & RF & 95.0$\,\pm\,$7.5 & 96.7$\,\pm\,$7.5 & 93.3$\,\pm\,$9.1 & 95.0$\,\pm\,$7.5 & 99.2$\,\pm\,$1.9 & 99.2$\,\pm\,$1.9 & 99.2$\,\pm\,$1.9 & 99.2$\,\pm\,$1.9 \\
 & \textbf{Mean} & \textbf{97.1$\,\pm\,$4.1} & \textbf{96.7$\,\pm\,$4.8} & \textbf{97.5$\,\pm\,$3.4} & \textbf{97.1$\,\pm\,$4.6} & \textbf{98.7$\,\pm\,$2.3} & \textbf{98.7$\,\pm\,$2.3} & \textbf{99.0$\,\pm\,$2.3} & \textbf{98.8$\,\pm\,$2.8} \\
\addlinespace[3pt]\multicolumn{10}{@{}l}{\bfseries s11}\\
W & LDA & 82.9$\,\pm\,$10.7 & 84.2$\,\pm\,$10.3 & 85.0$\,\pm\,$10.4 & 86.6$\,\pm\,$10.9 & 94.6$\,\pm\,$5.8 & 94.7$\,\pm\,$6.1 & 95.0$\,\pm\,$5.6 & 95.4$\,\pm\,$5.5 \\
 & MLR & 81.8$\,\pm\,$8.8 & 82.8$\,\pm\,$8.0 & 83.9$\,\pm\,$9.9 & 84.8$\,\pm\,$9.1 & 93.4$\,\pm\,$4.7 & 92.7$\,\pm\,$5.4 & 93.6$\,\pm\,$4.3 & 93.8$\,\pm\,$3.9 \\
 & MLP & 83.4$\,\pm\,$7.8 & 84.5$\,\pm\,$6.9 & 85.4$\,\pm\,$9.5 & 85.5$\,\pm\,$9.5 & 93.5$\,\pm\,$6.6 & 93.8$\,\pm\,$5.8 & 93.8$\,\pm\,$5.7 & 93.4$\,\pm\,$5.6 \\
 & RF & 79.5$\,\pm\,$11.6 & 80.0$\,\pm\,$11.7 & 81.4$\,\pm\,$12.3 & 82.3$\,\pm\,$12.5 & 96.1$\,\pm\,$5.3 & 96.3$\,\pm\,$5.2 & 96.9$\,\pm\,$4.2 & 97.1$\,\pm\,$4.3 \\
 & \textbf{Mean} & \textbf{81.9$\,\pm\,$9.6} & \textbf{82.9$\,\pm\,$9.2} & \textbf{83.9$\,\pm\,$10.5} & \textbf{84.8$\,\pm\,$10.4} & \textbf{94.4$\,\pm\,$5.5} & \textbf{94.4$\,\pm\,$5.5} & \textbf{94.8$\,\pm\,$4.8} & \textbf{94.9$\,\pm\,$4.6} \\
R & LDA & 96.7$\,\pm\,$4.6 & 96.7$\,\pm\,$4.6 & 95.0$\,\pm\,$7.5 & 96.7$\,\pm\,$4.6 & 96.7$\,\pm\,$5.4 & 96.7$\,\pm\,$3.5 & 97.5$\,\pm\,$3.7 & 98.3$\,\pm\,$3.7 \\
 & MLR & 96.7$\,\pm\,$4.6 & 96.7$\,\pm\,$4.6 & 95.0$\,\pm\,$7.5 & 96.7$\,\pm\,$4.6 & 100.0$\,\pm\,$0.0 & 99.2$\,\pm\,$1.9 & 98.3$\,\pm\,$2.3 & 100.0$\,\pm\,$0.0 \\
 & MLP & 98.3$\,\pm\,$3.7 & 98.3$\,\pm\,$3.7 & 96.7$\,\pm\,$4.6 & 95.0$\,\pm\,$7.5 & 98.3$\,\pm\,$3.7 & 98.3$\,\pm\,$3.7 & 98.3$\,\pm\,$3.7 & 99.2$\,\pm\,$1.9 \\
 & RF & 90.0$\,\pm\,$9.1 & 90.0$\,\pm\,$9.1 & 91.7$\,\pm\,$10.2 & 91.7$\,\pm\,$10.2 & 98.3$\,\pm\,$3.7 & 98.3$\,\pm\,$3.7 & 98.3$\,\pm\,$3.7 & 99.2$\,\pm\,$1.9 \\
 & \textbf{Mean} & \textbf{95.4$\,\pm\,$5.0} & \textbf{95.4$\,\pm\,$5.0} & \textbf{94.6$\,\pm\,$6.7} & \textbf{95.0$\,\pm\,$6.0} & \textbf{98.3$\,\pm\,$3.2} & \textbf{98.1$\,\pm\,$2.6} & \textbf{98.1$\,\pm\,$3.1} & \textbf{99.2$\,\pm\,$1.9} \\
\addlinespace[3pt]\multicolumn{10}{@{}l}{\bfseries s12}\\
W & LDA & 91.5$\,\pm\,$7.9 & 92.2$\,\pm\,$7.8 & 92.7$\,\pm\,$7.6 & 93.4$\,\pm\,$6.8 & 97.1$\,\pm\,$3.0 & 96.9$\,\pm\,$3.1 & 97.3$\,\pm\,$3.2 & 97.2$\,\pm\,$3.1 \\
 & MLR & 90.5$\,\pm\,$7.5 & 90.5$\,\pm\,$7.5 & 91.7$\,\pm\,$7.5 & 91.2$\,\pm\,$7.6 & 95.0$\,\pm\,$4.5 & 94.6$\,\pm\,$3.8 & 95.6$\,\pm\,$3.5 & 95.1$\,\pm\,$4.5 \\
 & MLP & 91.3$\,\pm\,$7.9 & 90.8$\,\pm\,$7.4 & 92.6$\,\pm\,$7.7 & 92.5$\,\pm\,$7.4 & 95.8$\,\pm\,$3.9 & 96.4$\,\pm\,$3.1 & 95.4$\,\pm\,$3.3 & 95.9$\,\pm\,$3.3 \\
 & RF & 84.7$\,\pm\,$15.1 & 86.1$\,\pm\,$14.8 & 86.5$\,\pm\,$13.6 & 87.9$\,\pm\,$13.5 & 95.9$\,\pm\,$4.3 & 96.1$\,\pm\,$4.3 & 95.1$\,\pm\,$4.3 & 95.6$\,\pm\,$4.0 \\
 & \textbf{Mean} & \textbf{89.5$\,\pm\,$9.6} & \textbf{89.9$\,\pm\,$9.3} & \textbf{90.9$\,\pm\,$9.0} & \textbf{91.3$\,\pm\,$8.7} & \textbf{96.0$\,\pm\,$3.9} & \textbf{96.0$\,\pm\,$3.5} & \textbf{95.9$\,\pm\,$3.5} & \textbf{95.9$\,\pm\,$3.6} \\
R & LDA & 98.3$\,\pm\,$3.7 & 98.3$\,\pm\,$3.7 & 98.3$\,\pm\,$3.7 & 98.3$\,\pm\,$3.7 & 99.2$\,\pm\,$1.9 & 99.2$\,\pm\,$1.9 & 99.2$\,\pm\,$1.9 & 99.2$\,\pm\,$1.9 \\
 & MLR & 96.7$\,\pm\,$7.5 & 96.7$\,\pm\,$7.5 & 96.7$\,\pm\,$7.5 & 96.7$\,\pm\,$7.5 & 98.3$\,\pm\,$2.3 & 98.3$\,\pm\,$2.3 & 99.2$\,\pm\,$1.9 & 98.3$\,\pm\,$2.3 \\
 & MLP & 98.3$\,\pm\,$3.7 & 98.3$\,\pm\,$3.7 & 98.3$\,\pm\,$3.7 & 98.3$\,\pm\,$3.7 & 100.0$\,\pm\,$0.0 & 99.2$\,\pm\,$1.9 & 100.0$\,\pm\,$0.0 & 100.0$\,\pm\,$0.0 \\
 & RF & 91.7$\,\pm\,$14.4 & 91.7$\,\pm\,$14.4 & 91.7$\,\pm\,$14.4 & 95.0$\,\pm\,$11.2 & 99.2$\,\pm\,$1.9 & 98.3$\,\pm\,$3.7 & 97.5$\,\pm\,$5.6 & 97.5$\,\pm\,$3.7 \\
 & \textbf{Mean} & \textbf{96.3$\,\pm\,$7.3} & \textbf{96.3$\,\pm\,$7.3} & \textbf{96.3$\,\pm\,$7.3} & \textbf{97.1$\,\pm\,$6.5} & \textbf{99.2$\,\pm\,$1.4} & \textbf{98.7$\,\pm\,$2.3} & \textbf{99.0$\,\pm\,$1.8} & \textbf{98.7$\,\pm\,$1.7} \\
\addlinespace[3pt]\multicolumn{10}{@{}l}{\bfseries s13}\\
W & LDA & 88.8$\,\pm\,$13.9 & 89.5$\,\pm\,$13.6 & 89.7$\,\pm\,$13.0 & 90.9$\,\pm\,$11.7 & 98.3$\,\pm\,$2.0 & 98.5$\,\pm\,$1.7 & 98.0$\,\pm\,$2.1 & 98.8$\,\pm\,$1.5 \\
 & MLR & 87.1$\,\pm\,$14.7 & 87.4$\,\pm\,$14.2 & 87.2$\,\pm\,$14.5 & 88.2$\,\pm\,$14.1 & 96.6$\,\pm\,$3.7 & 96.4$\,\pm\,$3.8 & 97.6$\,\pm\,$2.6 & 96.9$\,\pm\,$3.4 \\
 & MLP & 89.3$\,\pm\,$11.7 & 90.0$\,\pm\,$11.2 & 89.7$\,\pm\,$11.9 & 91.1$\,\pm\,$10.5 & 98.2$\,\pm\,$1.9 & 98.5$\,\pm\,$1.8 & 98.6$\,\pm\,$0.9 & 98.0$\,\pm\,$2.7 \\
 & RF & 86.3$\,\pm\,$12.4 & 87.9$\,\pm\,$11.7 & 87.4$\,\pm\,$10.5 & 88.4$\,\pm\,$11.3 & 99.0$\,\pm\,$1.0 & 99.0$\,\pm\,$1.2 & 98.9$\,\pm\,$1.1 & 99.1$\,\pm\,$1.0 \\
 & \textbf{Mean} & \textbf{87.9$\,\pm\,$13.1} & \textbf{88.7$\,\pm\,$12.6} & \textbf{88.5$\,\pm\,$12.4} & \textbf{89.6$\,\pm\,$11.8} & \textbf{98.0$\,\pm\,$2.1} & \textbf{98.1$\,\pm\,$2.0} & \textbf{98.3$\,\pm\,$1.6} & \textbf{98.2$\,\pm\,$2.0} \\
R & LDA & 93.3$\,\pm\,$10.9 & 93.3$\,\pm\,$10.9 & 96.7$\,\pm\,$4.6 & 95.0$\,\pm\,$7.5 & 100.0$\,\pm\,$0.0 & 100.0$\,\pm\,$0.0 & 100.0$\,\pm\,$0.0 & 100.0$\,\pm\,$0.0 \\
 & MLR & 96.7$\,\pm\,$7.5 & 96.7$\,\pm\,$7.5 & 95.0$\,\pm\,$11.2 & 96.7$\,\pm\,$7.5 & 100.0$\,\pm\,$0.0 & 100.0$\,\pm\,$0.0 & 100.0$\,\pm\,$0.0 & 100.0$\,\pm\,$0.0 \\
 & MLP & 98.3$\,\pm\,$3.7 & 100.0$\,\pm\,$0.0 & 93.3$\,\pm\,$10.9 & 96.7$\,\pm\,$7.5 & 100.0$\,\pm\,$0.0 & 100.0$\,\pm\,$0.0 & 100.0$\,\pm\,$0.0 & 99.2$\,\pm\,$1.9 \\
 & RF & 95.0$\,\pm\,$7.5 & 95.0$\,\pm\,$7.5 & 95.0$\,\pm\,$7.5 & 95.0$\,\pm\,$7.5 & 100.0$\,\pm\,$0.0 & 100.0$\,\pm\,$0.0 & 100.0$\,\pm\,$0.0 & 100.0$\,\pm\,$0.0 \\
 & \textbf{Mean} & \textbf{95.8$\,\pm\,$6.4} & \textbf{96.2$\,\pm\,$5.6} & \textbf{95.0$\,\pm\,$7.5} & \textbf{95.8$\,\pm\,$6.4} & \textbf{100.0$\,\pm\,$0.0} & \textbf{100.0$\,\pm\,$0.0} & \textbf{100.0$\,\pm\,$0.0} & \textbf{99.8$\,\pm\,$0.5} \\
\addlinespace[3pt]\multicolumn{10}{@{}l}{\bfseries s14}\\
W & LDA & 87.8$\,\pm\,$9.7 & 88.0$\,\pm\,$9.4 & 89.5$\,\pm\,$9.6 & 89.7$\,\pm\,$9.6 & 98.2$\,\pm\,$2.5 & 98.3$\,\pm\,$2.5 & 98.3$\,\pm\,$2.4 & 98.2$\,\pm\,$2.5 \\
 & MLR & 86.5$\,\pm\,$11.2 & 86.6$\,\pm\,$10.9 & 87.8$\,\pm\,$11.7 & 87.4$\,\pm\,$10.8 & 97.7$\,\pm\,$2.4 & 97.7$\,\pm\,$2.5 & 97.9$\,\pm\,$2.2 & 98.1$\,\pm\,$2.1 \\
 & MLP & 86.8$\,\pm\,$9.9 & 86.6$\,\pm\,$10.6 & 87.0$\,\pm\,$10.5 & 88.4$\,\pm\,$9.8 & 98.1$\,\pm\,$2.4 & 98.5$\,\pm\,$2.1 & 97.7$\,\pm\,$2.5 & 97.9$\,\pm\,$2.6 \\
 & RF & 86.0$\,\pm\,$11.2 & 86.9$\,\pm\,$10.7 & 86.9$\,\pm\,$9.0 & 87.9$\,\pm\,$9.7 & 98.4$\,\pm\,$2.4 & 98.8$\,\pm\,$1.4 & 98.4$\,\pm\,$2.2 & 98.5$\,\pm\,$2.3 \\
 & \textbf{Mean} & \textbf{86.8$\,\pm\,$10.4} & \textbf{87.0$\,\pm\,$10.3} & \textbf{87.8$\,\pm\,$10.1} & \textbf{88.4$\,\pm\,$9.8} & \textbf{98.1$\,\pm\,$2.4} & \textbf{98.3$\,\pm\,$2.0} & \textbf{98.1$\,\pm\,$2.3} & \textbf{98.2$\,\pm\,$2.3} \\
R & LDA & 91.7$\,\pm\,$11.8 & 91.7$\,\pm\,$11.8 & 93.3$\,\pm\,$10.9 & 93.3$\,\pm\,$10.9 & 99.2$\,\pm\,$1.9 & 99.2$\,\pm\,$1.9 & 99.2$\,\pm\,$1.9 & 99.2$\,\pm\,$1.9 \\
 & MLR & 93.3$\,\pm\,$10.9 & 95.0$\,\pm\,$7.5 & 93.3$\,\pm\,$10.9 & 95.0$\,\pm\,$7.5 & 100.0$\,\pm\,$0.0 & 100.0$\,\pm\,$0.0 & 99.2$\,\pm\,$1.9 & 99.2$\,\pm\,$1.9 \\
 & MLP & 91.7$\,\pm\,$10.2 & 91.7$\,\pm\,$11.8 & 88.3$\,\pm\,$12.6 & 93.3$\,\pm\,$7.0 & 100.0$\,\pm\,$0.0 & 100.0$\,\pm\,$0.0 & 99.2$\,\pm\,$1.9 & 100.0$\,\pm\,$0.0 \\
 & RF & 88.3$\,\pm\,$13.9 & 90.0$\,\pm\,$10.9 & 93.3$\,\pm\,$9.1 & 91.7$\,\pm\,$8.3 & 99.2$\,\pm\,$1.9 & 100.0$\,\pm\,$0.0 & 99.2$\,\pm\,$1.9 & 99.2$\,\pm\,$1.9 \\
 & \textbf{Mean} & \textbf{91.3$\,\pm\,$11.4} & \textbf{92.1$\,\pm\,$10.4} & \textbf{92.1$\,\pm\,$10.4} & \textbf{93.3$\,\pm\,$7.9} & \textbf{99.6$\,\pm\,$0.9} & \textbf{99.8$\,\pm\,$0.5} & \textbf{99.2$\,\pm\,$1.9} & \textbf{99.4$\,\pm\,$1.4} \\
\addlinespace[3pt]\multicolumn{10}{@{}l}{\bfseries s15}\\
W & LDA & 92.6$\,\pm\,$7.3 & 92.7$\,\pm\,$7.5 & 93.5$\,\pm\,$6.8 & 93.7$\,\pm\,$6.8 & 98.3$\,\pm\,$0.8 & 98.2$\,\pm\,$0.8 & 99.2$\,\pm\,$0.6 & 98.9$\,\pm\,$0.9 \\
 & MLR & 90.8$\,\pm\,$7.8 & 90.7$\,\pm\,$7.9 & 91.5$\,\pm\,$8.2 & 91.5$\,\pm\,$7.7 & 97.9$\,\pm\,$0.6 & 97.8$\,\pm\,$0.5 & 99.1$\,\pm\,$0.4 & 98.8$\,\pm\,$0.5 \\
 & MLP & 91.9$\,\pm\,$7.8 & 91.9$\,\pm\,$8.0 & 92.9$\,\pm\,$7.5 & 92.5$\,\pm\,$7.8 & 97.7$\,\pm\,$0.9 & 97.4$\,\pm\,$1.6 & 98.4$\,\pm\,$1.0 & 98.7$\,\pm\,$0.6 \\
 & RF & 89.8$\,\pm\,$10.2 & 89.8$\,\pm\,$10.0 & 90.0$\,\pm\,$10.9 & 90.3$\,\pm\,$10.6 & 98.1$\,\pm\,$1.6 & 98.3$\,\pm\,$1.1 & 98.3$\,\pm\,$2.1 & 98.8$\,\pm\,$1.6 \\
 & \textbf{Mean} & \textbf{91.3$\,\pm\,$8.3} & \textbf{91.3$\,\pm\,$8.3} & \textbf{92.0$\,\pm\,$8.3} & \textbf{92.0$\,\pm\,$8.2} & \textbf{98.0$\,\pm\,$0.8} & \textbf{97.9$\,\pm\,$0.8} & \textbf{98.8$\,\pm\,$0.7} & \textbf{98.8$\,\pm\,$0.7} \\
R & LDA & 96.7$\,\pm\,$4.6 & 96.7$\,\pm\,$4.6 & 98.3$\,\pm\,$3.7 & 98.3$\,\pm\,$3.7 & 100.0$\,\pm\,$0.0 & 100.0$\,\pm\,$0.0 & 100.0$\,\pm\,$0.0 & 100.0$\,\pm\,$0.0 \\
 & MLR & 98.3$\,\pm\,$3.7 & 96.7$\,\pm\,$4.6 & 98.3$\,\pm\,$3.7 & 96.7$\,\pm\,$4.6 & 100.0$\,\pm\,$0.0 & 100.0$\,\pm\,$0.0 & 100.0$\,\pm\,$0.0 & 100.0$\,\pm\,$0.0 \\
 & MLP & 96.7$\,\pm\,$7.5 & 95.0$\,\pm\,$7.5 & 95.0$\,\pm\,$7.5 & 98.3$\,\pm\,$3.7 & 100.0$\,\pm\,$0.0 & 100.0$\,\pm\,$0.0 & 100.0$\,\pm\,$0.0 & 100.0$\,\pm\,$0.0 \\
 & RF & 95.0$\,\pm\,$11.2 & 95.0$\,\pm\,$11.2 & 91.7$\,\pm\,$11.8 & 93.3$\,\pm\,$10.9 & 100.0$\,\pm\,$0.0 & 100.0$\,\pm\,$0.0 & 99.2$\,\pm\,$1.9 & 99.2$\,\pm\,$1.9 \\
 & \textbf{Mean} & \textbf{96.7$\,\pm\,$6.4} & \textbf{95.8$\,\pm\,$6.4} & \textbf{95.8$\,\pm\,$6.4} & \textbf{96.7$\,\pm\,$4.8} & \textbf{100.0$\,\pm\,$0.0} & \textbf{100.0$\,\pm\,$0.0} & \textbf{99.8$\,\pm\,$0.5} & \textbf{99.8$\,\pm\,$0.5} \\
\addlinespace[3pt]\multicolumn{10}{@{}l}{\bfseries s16}\\
W & LDA & 95.4$\,\pm\,$6.0 & 95.9$\,\pm\,$5.7 & 95.7$\,\pm\,$5.7 & 96.1$\,\pm\,$5.6 & 99.7$\,\pm\,$0.3 & 99.9$\,\pm\,$0.3 & 100.0$\,\pm\,$0.0 & 99.9$\,\pm\,$0.1 \\
 & MLR & 94.4$\,\pm\,$5.7 & 94.3$\,\pm\,$5.5 & 94.8$\,\pm\,$5.4 & 94.4$\,\pm\,$5.9 & 99.5$\,\pm\,$0.6 & 99.4$\,\pm\,$0.8 & 99.6$\,\pm\,$0.7 & 99.5$\,\pm\,$0.6 \\
 & MLP & 95.1$\,\pm\,$5.3 & 95.1$\,\pm\,$6.8 & 95.3$\,\pm\,$5.4 & 95.7$\,\pm\,$5.1 & 99.4$\,\pm\,$0.6 & 99.0$\,\pm\,$0.8 & 99.4$\,\pm\,$0.4 & 99.7$\,\pm\,$0.5 \\
 & RF & 92.1$\,\pm\,$7.1 & 93.0$\,\pm\,$6.7 & 92.3$\,\pm\,$6.4 & 92.5$\,\pm\,$6.7 & 99.1$\,\pm\,$0.7 & 99.4$\,\pm\,$0.6 & 99.3$\,\pm\,$0.7 & 99.4$\,\pm\,$0.7 \\
 & \textbf{Mean} & \textbf{94.3$\,\pm\,$6.0} & \textbf{94.6$\,\pm\,$6.1} & \textbf{94.5$\,\pm\,$5.7} & \textbf{94.7$\,\pm\,$5.7} & \textbf{99.4$\,\pm\,$0.5} & \textbf{99.4$\,\pm\,$0.5} & \textbf{99.6$\,\pm\,$0.4} & \textbf{99.6$\,\pm\,$0.4} \\
R & LDA & 98.3$\,\pm\,$3.7 & 98.3$\,\pm\,$3.7 & 98.3$\,\pm\,$3.7 & 98.3$\,\pm\,$3.7 & 100.0$\,\pm\,$0.0 & 100.0$\,\pm\,$0.0 & 100.0$\,\pm\,$0.0 & 100.0$\,\pm\,$0.0 \\
 & MLR & 100.0$\,\pm\,$0.0 & 98.3$\,\pm\,$3.7 & 100.0$\,\pm\,$0.0 & 98.3$\,\pm\,$3.7 & 100.0$\,\pm\,$0.0 & 100.0$\,\pm\,$0.0 & 100.0$\,\pm\,$0.0 & 100.0$\,\pm\,$0.0 \\
 & MLP & 98.3$\,\pm\,$3.7 & 98.3$\,\pm\,$3.7 & 98.3$\,\pm\,$3.7 & 98.3$\,\pm\,$3.7 & 100.0$\,\pm\,$0.0 & 100.0$\,\pm\,$0.0 & 100.0$\,\pm\,$0.0 & 100.0$\,\pm\,$0.0 \\
 & RF & 96.7$\,\pm\,$4.6 & 98.3$\,\pm\,$3.7 & 96.7$\,\pm\,$4.6 & 96.7$\,\pm\,$4.6 & 100.0$\,\pm\,$0.0 & 100.0$\,\pm\,$0.0 & 100.0$\,\pm\,$0.0 & 100.0$\,\pm\,$0.0 \\
 & \textbf{Mean} & \textbf{98.3$\,\pm\,$2.7} & \textbf{98.3$\,\pm\,$3.7} & \textbf{98.3$\,\pm\,$2.7} & \textbf{97.9$\,\pm\,$3.6} & \textbf{100.0$\,\pm\,$0.0} & \textbf{100.0$\,\pm\,$0.0} & \textbf{100.0$\,\pm\,$0.0} & \textbf{100.0$\,\pm\,$0.0} \\
\addlinespace[3pt]\multicolumn{10}{@{}l}{\bfseries s17}\\
W & LDA & 89.7$\,\pm\,$11.6 & 89.7$\,\pm\,$11.5 & 90.4$\,\pm\,$11.6 & 90.5$\,\pm\,$11.7 & 98.5$\,\pm\,$1.3 & 98.6$\,\pm\,$1.3 & 98.6$\,\pm\,$1.5 & 98.9$\,\pm\,$1.2 \\
 & MLR & 87.1$\,\pm\,$13.1 & 86.9$\,\pm\,$13.2 & 87.8$\,\pm\,$12.3 & 87.6$\,\pm\,$13.4 & 97.6$\,\pm\,$1.6 & 97.7$\,\pm\,$1.5 & 98.3$\,\pm\,$1.1 & 98.6$\,\pm\,$1.0 \\
 & MLP & 87.7$\,\pm\,$13.1 & 88.5$\,\pm\,$12.4 & 88.6$\,\pm\,$13.1 & 89.0$\,\pm\,$13.2 & 98.0$\,\pm\,$1.3 & 97.9$\,\pm\,$1.2 & 98.3$\,\pm\,$1.2 & 98.2$\,\pm\,$0.9 \\
 & RF & 87.3$\,\pm\,$11.7 & 88.4$\,\pm\,$11.1 & 88.6$\,\pm\,$12.1 & 89.5$\,\pm\,$11.8 & 98.0$\,\pm\,$2.1 & 98.6$\,\pm\,$1.2 & 98.4$\,\pm\,$1.3 & 98.9$\,\pm\,$1.3 \\
 & \textbf{Mean} & \textbf{88.0$\,\pm\,$12.3} & \textbf{88.4$\,\pm\,$12.0} & \textbf{88.8$\,\pm\,$12.2} & \textbf{89.1$\,\pm\,$12.5} & \textbf{98.0$\,\pm\,$1.5} & \textbf{98.2$\,\pm\,$1.2} & \textbf{98.4$\,\pm\,$1.2} & \textbf{98.7$\,\pm\,$1.0} \\
R & LDA & 96.7$\,\pm\,$7.5 & 96.7$\,\pm\,$7.5 & 96.7$\,\pm\,$7.5 & 96.7$\,\pm\,$7.5 & 100.0$\,\pm\,$0.0 & 100.0$\,\pm\,$0.0 & 100.0$\,\pm\,$0.0 & 100.0$\,\pm\,$0.0 \\
 & MLR & 96.7$\,\pm\,$7.5 & 96.7$\,\pm\,$7.5 & 96.7$\,\pm\,$7.5 & 96.7$\,\pm\,$7.5 & 100.0$\,\pm\,$0.0 & 100.0$\,\pm\,$0.0 & 100.0$\,\pm\,$0.0 & 99.2$\,\pm\,$1.9 \\
 & MLP & 96.7$\,\pm\,$7.5 & 96.7$\,\pm\,$7.5 & 96.7$\,\pm\,$7.5 & 95.0$\,\pm\,$11.2 & 100.0$\,\pm\,$0.0 & 100.0$\,\pm\,$0.0 & 100.0$\,\pm\,$0.0 & 99.2$\,\pm\,$1.9 \\
 & RF & 95.0$\,\pm\,$7.5 & 95.0$\,\pm\,$7.5 & 95.0$\,\pm\,$7.5 & 96.7$\,\pm\,$7.5 & 100.0$\,\pm\,$0.0 & 100.0$\,\pm\,$0.0 & 100.0$\,\pm\,$0.0 & 100.0$\,\pm\,$0.0 \\
 & \textbf{Mean} & \textbf{96.2$\,\pm\,$7.3} & \textbf{96.2$\,\pm\,$7.3} & \textbf{96.2$\,\pm\,$7.3} & \textbf{96.2$\,\pm\,$8.4} & \textbf{100.0$\,\pm\,$0.0} & \textbf{100.0$\,\pm\,$0.0} & \textbf{100.0$\,\pm\,$0.0} & \textbf{99.6$\,\pm\,$0.9} \\
\end{longtable}}
Accuracy (\%) for each participant, classifier and window configuration (window length in ms / overlap in \%), reported per window (W) and per repetition (R). Values are expressed as mean$\,\pm\,$s.d. across the five leave-one-repetition-out folds, with both arrays (palmar + dorsal). Mean, mean of the four classifiers; --, no recording (participant s02, isometric protocol). LDA, linear discriminant analysis; MLR, multinomial logistic regression; MLP, multilayer perceptron; RF, random forest.
\end{landscape}

\clearpage
\begin{landscape}
\section*{Supplementary Table 5: Statistical comparison of classification accuracy.}\label{si:class_stats}
{\footnotesize\setlength{\tabcolsep}{4pt}\setlength{\LTleft}{0pt}\setlength{\LTright}{0pt}\setlength{\LTcapwidth}{\linewidth}
\begin{longtable}{@{\extracolsep{\fill}}llrrrrrr@{}}
\toprule
Contrast & Condition & $n$ & Statistic & $P$ & $P_{\mathrm{Holm}}$ & Diff. (pp) [95\% CI] & $r$ [95\% CI] \\
\midrule
\endfirsthead
\toprule
Contrast & Condition & $n$ & Statistic & $P$ & $P_{\mathrm{Holm}}$ & Diff. (pp) [95\% CI] & $r$ [95\% CI] \\
\midrule
\endhead
\bottomrule
\endlastfoot
\multicolumn{8}{@{}l}{\bfseries Classifier pairs, pooled over the four window configurations}\\
\hspace*{2mm}LDA $-$ MLR & Dyn, W & 17 & \textit{Z}\,=\,3.48 & 7.6\,\texttimes\,10\textsuperscript{\textminus{}5} & \textbf{3.8\,\texttimes\,10\textsuperscript{\textminus{}4}} & 1.5 [1.0, 2.2] & 0.96 [0.82, 1.00] \\
\hspace*{2mm}LDA $-$ MLP & Dyn, W & 17 & \textit{Z}\,=\,1.63 & 0.109 & 0.109 & 0.4 [\textminus{}0.1, 1.0] & 0.45 [\textminus{}0.06, 0.91] \\
\hspace*{2mm}LDA $-$ RF & Dyn, W & 17 & \textit{Z}\,=\,3.48 & 7.6\,\texttimes\,10\textsuperscript{\textminus{}5} & \textbf{3.8\,\texttimes\,10\textsuperscript{\textminus{}4}} & 3.0 [1.9, 4.3] & 0.96 [0.80, 1.00] \\
\hspace*{2mm}MLR $-$ MLP & Dyn, W & 17 & \textit{Z}\,=\,\textminus{}3.57 & 3.1\,\texttimes\,10\textsuperscript{\textminus{}5} & \textbf{1.8\,\texttimes\,10\textsuperscript{\textminus{}4}} & \textminus{}1.2 [\textminus{}1.7, \textminus{}0.8] & \textminus{}0.99 [\textminus{}1.00, \textminus{}0.92] \\
\hspace*{2mm}MLR $-$ RF & Dyn, W & 17 & \textit{Z}\,=\,2.63 & 0.007 & \textbf{0.013} & 1.3 [0.3, 2.5] & 0.73 [0.32, 0.99] \\
\hspace*{2mm}MLP $-$ RF & Dyn, W & 17 & \textit{Z}\,=\,3.29 & 2.9\,\texttimes\,10\textsuperscript{\textminus{}4} & \textbf{8.7\,\texttimes\,10\textsuperscript{\textminus{}4}} & 2.5 [1.3, 3.9] & 0.91 [0.67, 1.00] \\
\hspace*{2mm}LDA $-$ MLR & Dyn, R & 17 & \textit{Z}\,=\,\textminus{}1.33 & 0.196 & 0.589 & \textminus{}0.4 [\textminus{}1.5, 0.2] & \textminus{}0.42 [\textminus{}0.89, 0.21] \\
\hspace*{2mm}LDA $-$ MLP & Dyn, R & 17 & \textit{Z}\,=\,\textminus{}1.32 & 0.200 & 0.589 & \textminus{}0.4 [\textminus{}1.2, 0.2] & \textminus{}0.40 [\textminus{}0.85, 0.21] \\
\hspace*{2mm}LDA $-$ RF & Dyn, R & 17 & \textit{Z}\,=\,2.79 & 0.003 & \textbf{0.012} & 1.9 [0.8, 3.3] & 0.82 [0.42, 1.00] \\
\hspace*{2mm}MLR $-$ MLP & Dyn, R & 17 & \textit{Z}\,=\,\textminus{}0.10 & 0.930 & 0.930 & 0.0 [\textminus{}0.8, 0.6] & \textminus{}0.03 [\textminus{}0.60, 0.53] \\
\hspace*{2mm}MLR $-$ RF & Dyn, R & 17 & \textit{Z}\,=\,3.10 & 6.4\,\texttimes\,10\textsuperscript{\textminus{}4} & \textbf{0.003} & 2.3 [1.2, 3.5] & 0.88 [0.58, 1.00] \\
\hspace*{2mm}MLP $-$ RF & Dyn, R & 17 & \textit{Z}\,=\,3.16 & 5.2\,\texttimes\,10\textsuperscript{\textminus{}4} & \textbf{0.003} & 2.1 [1.0, 3.8] & 0.90 [0.61, 1.00] \\
\hspace*{2mm}LDA $-$ MLR & Iso, W & 16 & \textit{Z}\,=\,3.15 & 5.8\,\texttimes\,10\textsuperscript{\textminus{}4} & \textbf{0.003} & 0.9 [0.5, 1.3] & 0.90 [0.63, 1.00] \\
\hspace*{2mm}LDA $-$ MLP & Iso, W & 16 & \textit{Z}\,=\,2.95 & 0.002 & \textbf{0.008} & 0.6 [0.2, 1.2] & 0.84 [0.51, 1.00] \\
\hspace*{2mm}LDA $-$ RF & Iso, W & 16 & \textit{Z}\,=\,1.34 & 0.193 & 0.578 & 0.2 [\textminus{}0.2, 0.6] & 0.38 [\textminus{}0.16, 0.87] \\
\hspace*{2mm}MLR $-$ MLP & Iso, W & 16 & \textit{Z}\,=\,\textminus{}1.03 & 0.323 & 0.645 & \textminus{}0.2 [\textminus{}0.6, 0.1] & \textminus{}0.29 [\textminus{}0.76, 0.26] \\
\hspace*{2mm}MLR $-$ RF & Iso, W & 16 & \textit{Z}\,=\,\textminus{}2.02 & 0.044 & 0.177 & \textminus{}0.6 [\textminus{}1.3, 0.0] & \textminus{}0.57 [\textminus{}0.93, \textminus{}0.07] \\
\hspace*{2mm}MLP $-$ RF & Iso, W & 16 & \textit{Z}\,=\,\textminus{}1.03 & 0.323 & 0.645 & \textminus{}0.3 [\textminus{}1.2, 0.3] & \textminus{}0.29 [\textminus{}0.74, 0.29] \\
\hspace*{2mm}LDA $-$ MLR & Iso, R & 16 & \textit{Z}\,=\,\textminus{}0.92 & 0.391 & 1.000 & \textminus{}0.2 [\textminus{}0.7, 0.2] & \textminus{}0.33 [\textminus{}0.90, 0.40] \\
\hspace*{2mm}LDA $-$ MLP & Iso, R & 16 & \textit{Z}\,=\,\textminus{}2.05 & 0.042 & 0.237 & \textminus{}0.3 [\textminus{}0.6, 0.0] & \textminus{}0.70 [\textminus{}1.00, \textminus{}0.15] \\
\hspace*{2mm}LDA $-$ RF & Iso, R & 16 & \textit{Z}\,=\,0.49 & 0.654 & 1.000 & 0.0 [\textminus{}0.3, 0.5] & 0.17 [\textminus{}0.53, 0.78] \\
\hspace*{2mm}MLR $-$ MLP & Iso, R & 16 & \textit{Z}\,=\,\textminus{}0.72 & 0.516 & 1.000 & \textminus{}0.1 [\textminus{}0.3, 0.1] & \textminus{}0.27 [\textminus{}1.00, 0.47] \\
\hspace*{2mm}MLR $-$ RF & Iso, R & 16 & \textit{Z}\,=\,2.14 & 0.043 & 0.237 & 0.2 [0.0, 0.4] & 0.75 [0.20, 1.00] \\
\hspace*{2mm}MLP $-$ RF & Iso, R & 16 & \textit{Z}\,=\,2.05 & 0.040 & 0.237 & 0.3 [0.0, 0.7] & 0.67 [0.11, 1.00] \\
\addlinespace[3pt]\multicolumn{8}{@{}l}{\bfseries Window length and overlap, pooled over the other window factor}\\
\hspace*{2mm}Length, 500 $-$ 250~ms & Dyn, W & 17 & \textit{Z}\,=\,3.57 & 3.1\,\texttimes\,10\textsuperscript{\textminus{}5} & \textbf{2.1\,\texttimes\,10\textsuperscript{\textminus{}4}} & 0.8 [0.5, 1.0] & 0.99 [0.92, 1.00] \\
\hspace*{2mm}Overlap, 75 $-$ 0\% & Dyn, W & 17 & \textit{Z}\,=\,3.62 & 1.5\,\texttimes\,10\textsuperscript{\textminus{}5} & \textbf{1.2\,\texttimes\,10\textsuperscript{\textminus{}4}} & 0.3 [0.2, 0.5] & 1.00 [1.00, 1.00] \\
\hspace*{2mm}Length, 500 $-$ 250~ms & Dyn, R & 17 & \textit{Z}\,=\,\textminus{}1.45 & 0.159 & 0.480 & \textminus{}0.2 [\textminus{}0.4, 0.1] & \textminus{}0.44 [\textminus{}0.94, 0.13] \\
\hspace*{2mm}Overlap, 75 $-$ 0\% & Dyn, R & 17 & \textit{Z}\,=\,1.71 & 0.097 & 0.480 & 0.2 [0.0, 0.4] & 0.51 [\textminus{}0.03, 0.92] \\
\hspace*{2mm}Length, 500 $-$ 250~ms & Iso, W & 16 & \textit{Z}\,=\,3.15 & 5.8\,\texttimes\,10\textsuperscript{\textminus{}4} & \textbf{0.003} & 0.3 [0.1, 0.5] & 0.90 [0.63, 1.00] \\
\hspace*{2mm}Overlap, 75 $-$ 0\% & Iso, W & 16 & \textit{Z}\,=\,1.68 & 0.096 & 0.480 & 0.1 [0.0, 0.2] & 0.48 [\textminus{}0.07, 0.87] \\
\hspace*{2mm}Length, 500 $-$ 250~ms & Iso, R & 16 & \textit{Z}\,=\,\textminus{}0.71 & 0.510 & 1.000 & \textminus{}0.1 [\textminus{}0.1, 0.1] & \textminus{}0.25 [\textminus{}1.00, 0.44] \\
\hspace*{2mm}Overlap, 75 $-$ 0\% & Iso, R & 16 & \textit{Z}\,=\,0.05 & 0.988 & 1.000 & 0.0 [\textminus{}0.1, 0.1] & 0.02 [\textminus{}0.76, 0.67] \\
\addlinespace[3pt]\multicolumn{8}{@{}l}{\bfseries Repetition $-$ window, per window configuration}\\
\hspace*{2mm}R $-$ W & Dyn, 250/0 & 17 & \textit{Z}\,=\,3.62 & 1.5\,\texttimes\,10\textsuperscript{\textminus{}5} & \textbf{1.2\,\texttimes\,10\textsuperscript{\textminus{}4}} & 5.8 [4.8, 7.2] & 1.00 [1.00, 1.00] \\
\hspace*{2mm}R $-$ W & Dyn, 250/75 & 17 & \textit{Z}\,=\,3.62 & 1.5\,\texttimes\,10\textsuperscript{\textminus{}5} & \textbf{1.2\,\texttimes\,10\textsuperscript{\textminus{}4}} & 5.8 [4.7, 7.0] & 1.00 [1.00, 1.00] \\
\hspace*{2mm}R $-$ W & Dyn, 500/0 & 17 & \textit{Z}\,=\,3.62 & 1.5\,\texttimes\,10\textsuperscript{\textminus{}5} & \textbf{1.2\,\texttimes\,10\textsuperscript{\textminus{}4}} & 5.1 [3.8, 6.3] & 1.00 [1.00, 1.00] \\
\hspace*{2mm}R $-$ W & Dyn, 500/75 & 17 & \textit{Z}\,=\,3.62 & 1.5\,\texttimes\,10\textsuperscript{\textminus{}5} & \textbf{1.2\,\texttimes\,10\textsuperscript{\textminus{}4}} & 4.9 [4.0, 6.0] & 1.00 [1.00, 1.00] \\
\hspace*{2mm}R $-$ W & Iso, 250/0 & 16 & \textit{Z}\,=\,3.52 & 3.1\,\texttimes\,10\textsuperscript{\textminus{}5} & \textbf{1.2\,\texttimes\,10\textsuperscript{\textminus{}4}} & 2.0 [1.3, 2.8] & 1.00 [1.00, 1.00] \\
\hspace*{2mm}R $-$ W & Iso, 250/75 & 16 & \textit{Z}\,=\,3.52 & 3.1\,\texttimes\,10\textsuperscript{\textminus{}5} & \textbf{1.2\,\texttimes\,10\textsuperscript{\textminus{}4}} & 1.9 [1.2, 2.6] & 1.00 [1.00, 1.00] \\
\hspace*{2mm}R $-$ W & Iso, 500/0 & 16 & \textit{Z}\,=\,3.52 & 3.1\,\texttimes\,10\textsuperscript{\textminus{}5} & \textbf{1.2\,\texttimes\,10\textsuperscript{\textminus{}4}} & 1.7 [0.9, 2.3] & 1.00 [1.00, 1.00] \\
\hspace*{2mm}R $-$ W & Iso, 500/75 & 16 & \textit{Z}\,=\,3.52 & 3.1\,\texttimes\,10\textsuperscript{\textminus{}5} & \textbf{1.2\,\texttimes\,10\textsuperscript{\textminus{}4}} & 1.5 [0.9, 2.2] & 1.00 [1.00, 1.00] \\
\addlinespace[3pt]\multicolumn{8}{@{}l}{\bfseries Repetition $-$ window, pooled over the four window configurations}\\
\hspace*{2mm}R $-$ W & Dyn & 17 & \textit{Z}\,=\,3.62 & 1.5\,\texttimes\,10\textsuperscript{\textminus{}5} & \textbf{3.1\,\texttimes\,10\textsuperscript{\textminus{}5}} & 5.4 [4.3, 6.6] & 1.00 [1.00, 1.00] \\
\hspace*{2mm}R $-$ W & Iso & 16 & \textit{Z}\,=\,3.52 & 3.1\,\texttimes\,10\textsuperscript{\textminus{}5} & \textbf{3.1\,\texttimes\,10\textsuperscript{\textminus{}5}} & 1.7 [1.0, 2.4] & 1.00 [1.00, 1.00] \\
\addlinespace[3pt]\multicolumn{8}{@{}l}{\bfseries Electrode arrays, 250~ms windows with 75\% overlap}\\
\hspace*{2mm}P+D $-$ P & Dyn, W & 17 & \textit{Z}\,=\,3.62 & 1.5\,\texttimes\,10\textsuperscript{\textminus{}5} & \textbf{4.6\,\texttimes\,10\textsuperscript{\textminus{}5}} & 4.0 [2.7, 5.4] & 1.00 [1.00, 1.00] \\
\hspace*{2mm}P+D $-$ D & Dyn, W & 17 & \textit{Z}\,=\,3.62 & 1.5\,\texttimes\,10\textsuperscript{\textminus{}5} & \textbf{4.6\,\texttimes\,10\textsuperscript{\textminus{}5}} & 7.4 [5.3, 9.4] & 1.00 [1.00, 1.00] \\
\hspace*{2mm}P $-$ D & Dyn, W & 17 & \textit{Z}\,=\,2.30 & 0.020 & \textbf{0.020} & 2.6 [0.6, 5.6] & 0.63 [0.15, 0.96] \\
\hspace*{2mm}P+D $-$ P & Dyn, R & 17 & \textit{Z}\,=\,2.00 & 0.045 & 0.089 & 0.8 [0.0, 2.3] & 0.63 [0.09, 1.00] \\
\hspace*{2mm}P+D $-$ D & Dyn, R & 17 & \textit{Z}\,=\,3.01 & 0.001 & \textbf{0.004} & 3.1 [1.5, 4.8] & 0.83 [0.52, 1.00] \\
\hspace*{2mm}P $-$ D & Dyn, R & 17 & \textit{Z}\,=\,1.85 & 0.066 & 0.089 & 2.1 [0.0, 4.0] & 0.51 [0.01, 0.90] \\
\hspace*{2mm}P+D $-$ P & Iso, W & 16 & \textit{Z}\,=\,3.52 & 3.1\,\texttimes\,10\textsuperscript{\textminus{}5} & \textbf{9.2\,\texttimes\,10\textsuperscript{\textminus{}5}} & 1.5 [0.8, 2.7] & 1.00 [1.00, 1.00] \\
\hspace*{2mm}P+D $-$ D & Iso, W & 16 & \textit{Z}\,=\,3.52 & 3.1\,\texttimes\,10\textsuperscript{\textminus{}5} & \textbf{9.2\,\texttimes\,10\textsuperscript{\textminus{}5}} & 10.0 [5.6, 27.0] & 1.00 [1.00, 1.00] \\
\hspace*{2mm}P $-$ D & Iso, W & 16 & \textit{Z}\,=\,3.36 & 1.5\,\texttimes\,10\textsuperscript{\textminus{}4} & \textbf{1.5\,\texttimes\,10\textsuperscript{\textminus{}4}} & 8.4 [3.3, 25.5] & 0.96 [0.78, 1.00] \\
\hspace*{2mm}P+D $-$ P & Iso, R & 16 & \textit{Z}\,=\,2.40 & 0.016 & \textbf{0.016} & 0.2 [0.0, 1.0] & 0.85 [0.43, 1.00] \\
\hspace*{2mm}P+D $-$ D & Iso, R & 16 & \textit{Z}\,=\,3.34 & 1.8\,\texttimes\,10\textsuperscript{\textminus{}4} & \textbf{5.5\,\texttimes\,10\textsuperscript{\textminus{}4}} & 2.5 [1.2, 5.6] & 0.95 [0.77, 1.00] \\
\hspace*{2mm}P $-$ D & Iso, R & 16 & \textit{Z}\,=\,2.61 & 0.006 & \textbf{0.013} & 2.1 [0.6, 5.3] & 0.77 [0.33, 1.00] \\
\addlinespace[3pt]\multicolumn{8}{@{}l}{\bfseries P64 $-$ P48 palmar arrays, 250~ms windows with 75\% overlap (independent groups)}\\
\hspace*{2mm}P64 $-$ P48 & Dyn, W & 5 vs 12 & \textit{U}\,=\,50 & 0.037 & 0.089 & 5.0 [0.6, 11.8] & 0.67 [0.20, 0.97] \\
\hspace*{2mm}P64 $-$ P48 & Dyn, R & 5 vs 12 & \textit{U}\,=\,42 & 0.245 & 0.245 & 2.1 [\textminus{}1.7, 6.7] & 0.38 [\textminus{}0.20, 0.85] \\
\hspace*{2mm}P64 $-$ P48 & Iso, W & 4 vs 12 & \textit{U}\,=\,42 & 0.030 & 0.089 & 3.3 [0.4, 6.6] & 0.75 [0.33, 1.00] \\
\hspace*{2mm}P64 $-$ P48 & Iso, R & 4 vs 12 & \textit{U}\,=\,43 & 0.016 & 0.066 & 0.5 [0.0, 3.1] & 0.79 [0.48, 1.00] \\
\end{longtable}}
The table reports all tests supporting the statements in the Results, including every contrast of each Holm family, on each participant's accuracy (mean over the five leave-one-repetition-out folds; mean of the four classifiers except for classifier pairs). Condition: Dyn, dynamic; Iso, isometric; W, window-wise; R, repetition-wise; window length (ms) / overlap (\%). P, palmar; D, dorsal; P48 and P64, palmar arrays with 48 and 64 electrodes; $n$, participants. Paired contrasts, two-sided exact Wilcoxon signed-rank tests ($Z$, tie-corrected normal approximation of the statistic); P64 $-$ P48, two-sided exact Mann--Whitney $U$ tests. Difference, Hodges--Lehmann estimate (percentage points) with exact 95\% confidence interval (CI) from test inversion, unadjusted. $r$, rank-biserial correlation (for P64 $-$ P48, equal to Cliff's $\delta$) with 95\% bootstrap CI (10,000 resamples); $r=\pm1.00$, same direction in every participant. $P_{\mathrm{Holm}}$, Holm-adjusted within each family: the six classifier pairs and the three array contrasts at each protocol and aggregation level; the eight window length and overlap contrasts; the eight per-configuration and, separately, the two pooled repetition $-$ window contrasts; the four P64 $-$ P48 contrasts. Bold, $P_{\mathrm{Holm}}<0.05$. LDA, linear discriminant analysis; MLR, multinomial logistic regression; MLP, multilayer perceptron; RF, random forest.
\end{landscape}

\clearpage
\section*{Supplementary Table 6: Classification accuracy per electrode array}\label{si:class_arrays}
{\footnotesize\setlength{\tabcolsep}{4pt}\setlength{\LTleft}{0pt}\setlength{\LTright}{0pt}\setlength{\LTcapwidth}{\linewidth}
\begin{longtable}{@{\extracolsep{\fill}}lrrrrr@{}}
\toprule
& P+D & P & D & P48 & P64 \\
\midrule
\endfirsthead
\toprule
& P+D & P & D & P48 & P64 \\
\midrule
\endhead
\bottomrule
\endlastfoot
\multicolumn{6}{@{}l}{\itshape Dynamic}\\
\hspace*{2mm}W & 91.3 [88.4, 92.6] & 87.4 [82.7, 88.9] & 82.5 [78.7, 88.1] & 84.6 [82.2, 88.3] & 88.9 [87.6, 93.2] \\
\hspace*{2mm}R & 96.7 [95.8, 98.3] & 95.8 [92.9, 97.9] & 93.3 [90.8, 96.2] & 95.4 [92.3, 97.3] & 97.1 [95.0, 98.3] \\
\hspace*{2mm}\itshape n & \itshape 17 & \itshape 17 & \itshape 17 & \itshape 12 & \itshape 5 \\
\addlinespace[3pt]\multicolumn{6}{@{}l}{\itshape Isometric}\\
\hspace*{2mm}W & 98.0 [96.2, 99.1] & 96.2 [93.9, 98.1] & 89.4 [80.6, 93.9] & 95.1 [93.2, 96.4] & 98.3 [97.8, 98.9] \\
\hspace*{2mm}R & 99.7 [98.8, 100.0] & 99.6 [98.0, 100.0] & 97.2 [95.6, 98.8] & 99.4 [97.5, 99.6] & 100.0 [100.0, 100.0] \\
\hspace*{2mm}\itshape n & \itshape 16 & \itshape 16 & \itshape 16 & \itshape 12 & \itshape 4 \\
\end{longtable}}
Accuracy (\%) obtained using 250~ms windows with 75\% overlap. For each participant, accuracy was averaged across the five leave-one-repetition-out folds and the four classifiers and results are reported as median [Q1, Q3] across participants, separately for window-wise (W) and repetition-wise (R) analysis. P+D, palmar and dorsal arrays; P, palmar array; D, dorsal array (D32); P48 and P64, palmar arrays with 48 and 64 electrodes, worn by different participants (P is P48 or P64, depending on the participant); $n$, participants.

\clearpage
\section*{Supplementary Table 7: Statistical comparison of the regression models, joints and gestures}\label{si:regr_tests}
{\footnotesize\setlength{\tabcolsep}{4pt}\setlength{\LTleft}{0pt}\setlength{\LTright}{0pt}\setlength{\LTcapwidth}{\linewidth}
\begin{longtable}{@{\extracolsep{\fill}}llrrrrrr@{}}
\toprule
\itshape Contrast & \itshape Metric & \itshape n & \itshape Test & \itshape $P$ & \itshape $P$ (Holm) & \itshape Difference [95\% CI] & \itshape Effect [95\% CI] \\
\midrule
\endfirsthead
\toprule
\itshape Contrast & \itshape Metric & \itshape n & \itshape Test & \itshape $P$ & \itshape $P$ (Holm) & \itshape Difference [95\% CI] & \itshape Effect [95\% CI] \\
\midrule
\endhead
\bottomrule
\endlastfoot
\multicolumn{8}{@{}l}{\bfseries Models}\\
\hspace*{2mm}Ridge $\rightarrow$ MLP & NMAE (\%) & 60 & $W$ = 9 & <0.001 & \textbf{<0.001} & +2.5 [+2.2, +2.9] & $r$ = +0.99 [+0.96, +1.00] \\
\hspace*{2mm}Ridge $\rightarrow$ MLP & $\rho$ & 60 & $W$ = 173 & <0.001 & \textbf{<0.001} & +0.17 [+0.12, +0.22] & $r$ = +0.81 [+0.64, +0.95] \\
\hspace*{2mm}MLP $\rightarrow$ GRU & NMAE (\%) & 60 & $W$ = 22 & <0.001 & \textbf{<0.001} & +1.6 [+1.3, +2.0] & $r$ = +0.98 [+0.92, +1.00] \\
\hspace*{2mm}MLP $\rightarrow$ GRU & $\rho$ & 60 & $W$ = 328 & <0.001 & \textbf{<0.001} & +0.08 [+0.05, +0.11] & $r$ = +0.64 [+0.41, +0.84] \\
\hspace*{2mm}GRU $\rightarrow$ BiGRU & NMAE (\%) & 60 & $W$ = 830 & 0.537 & 0.537 & \textminus{}0.1 [\textminus{}0.2, +0.1] & $r$ = \textminus{}0.09 [\textminus{}0.38, +0.20] \\
\hspace*{2mm}GRU $\rightarrow$ BiGRU & $\rho$ & 60 & $W$ = 441 & <0.001 & \textbf{<0.001} & +0.04 [+0.02, +0.07] & $r$ = +0.52 [+0.26, +0.76] \\
\addlinespace[3pt]\multicolumn{8}{@{}l}{\bfseries Joints (BiGRU)}\\
\hspace*{2mm}Proximal \textminus{} distal & NMAE (\%) & 60 & $W$ = 354 & <0.001 & \textbf{<0.001} & +1.0 [+0.5, +1.4] & $r$ = +0.61 [+0.36, +0.82] \\
\hspace*{2mm}Proximal \textminus{} distal & $\rho$ & 60 & $W$ = 117 & <0.001 & \textbf{<0.001} & +0.14 [+0.10, +0.19] & $r$ = +0.87 [+0.73, +0.97] \\
\addlinespace[3pt]\multicolumn{8}{@{}l}{\bfseries Gestures (BiGRU)}\\
\hspace*{2mm}Multi- \textminus{} single-finger & NMAE (\%) & 20 vs 35 & $U$ = 613 & <0.001 & \textbf{<0.001} & +2.5 [+1.7, +3.6] & $r$ = +0.75 [+0.55, +0.91] \\
\hspace*{2mm}Multi- \textminus{} single-finger & $\rho$ & 20 vs 35 & $U$ = 555 & <0.001 & \textbf{<0.001} & +0.17 [+0.07, +0.28] & $r$ = +0.59 [+0.33, +0.81] \\
\end{longtable}}
Participant s04; unit, held-out repetition. Per repetition, NMAE is the mean over the joints in question and $\rho$ is the Fisher $z$-mean over the moved joints in question. Models: consecutive models evaluated on the 60 repetitions; a positive difference indicates the second model has a lower NMAE or higher $\rho$. Joints (BiGRU): proximal (MCP; CMC for the thumb) minus distal joints (DIP; IP for the thumb), averaged over the digits within each repetition. Gestures (BiGRU): pinches and fist (P2--P4, F; 20 repetitions) minus single-finger gestures (T-e, T-f, I-e, I-f, M-f, R-f, L-f; 35 repetitions). Paired contrasts, two-sided exact Wilcoxon signed-rank tests ($W$); gestures, two-sided Mann--Whitney $U$ tests. Difference, Hodges--Lehmann estimate (NMAE in percentage points) with 95\% confidence interval (CI); effect, rank-biserial correlation $r$ with 95\% bootstrap CI (2,000 resamples). $P$ (Holm), adjusted within each family (Models, six tests; Joints, two; Gestures, two); bold, $<0.05$. NMAE, mean absolute error as a percentage of the joint range of motion (ROM); $\rho$, Pearson correlation; CMC, carpometacarpal; MCP, metacarpophalangeal; IP, PIP and DIP, interphalangeal, proximal and distal interphalangeal joints.

\clearpage
\section*{Supplementary Table 8: Regression accuracy with the metrics of previous studies}\label{si:regr_bench}
\begin{longtable}{lccccc}
\toprule
& \multicolumn{3}{c}{$R$}
& \multirow{2}{*}{NRMSE (\%)}
& \multirow{2}{*}{RMSE ($^\circ$)} \\
\cmidrule(lr){2-4}
Model & MCP & PIP & DIP & & \\
\midrule
\endfirsthead

\toprule
& \multicolumn{3}{c}{$R$}
& \multirow{2}{*}{NRMSE (\%)}
& \multirow{2}{*}{RMSE ($^\circ$)} \\
\cmidrule(lr){2-4}
Model & MCP & PIP & DIP & & \\
\midrule
\endhead

\bottomrule
\endlastfoot

Ridge & 0.82$\,\pm\,$0.02 & 0.81$\,\pm\,$0.03 & 0.77$\,\pm\,$0.06 & 11.4--15.8 & 10.9$\,\pm\,$0.9 \\

MLP & 0.89$\,\pm\,$0.02 & 0.89$\,\pm\,$0.02 & 0.86$\,\pm\,$0.04 & 9.3--13.1 & 8.9$\,\pm\,$1.3 \\

GRU & 0.93$\,\pm\,$0.01 & 0.93$\,\pm\,$0.01 & 0.90$\,\pm\,$0.03 & 7.8--10.7 & 7.1$\,\pm\,$1.1 \\

\textbf{BiGRU} & \textbf{0.93$\,\pm\,$0.01} & \textbf{0.93$\,\pm\,$0.01} & \textbf{0.90$\,\pm\,$0.03} & \textbf{7.6--10.4} & \textbf{7.1$\,\pm\,$1.4} \\

\addlinespace[3pt]

Ngeo et al.\cite{ngeo2014jner} & 0.85$\,\pm\,$0.07 & 0.78$\,\pm\,$0.06 & 0.73$\,\pm\,$0.04 & 5--15 & -- \\

Quivira et al.\cite{quivira2018} & -- & -- & -- & -- & {\itshape c.} 6--15 \\

\end{longtable}

Participant s04, all held-out data, computed as in each study. $R$, Pearson correlation of each joint over the concatenated test data of a fold, averaged over the five folds, then mean$\,\pm\,$s.d. over the five digits of each joint level (MCP: thumb CMC and the MCP of the fingers; PIP: thumb MCP and PIP; DIP: thumb IP and DIP). NRMSE, root-mean-square error as a percentage of the joint ROM, range over the 15 joints. RMSE, root-mean-square error in degrees averaged over the 15 joints, mean$\,\pm\,$s.d. over the five folds. Bold, the BiGRU of the main text. Previous studies: values as reported (Ngeo et al., mean over ten participants; Quivira et al., range of the per-user values of their best model (R-MDN), extracted from their Fig.~5, seven users; mean about 10$^\circ$).

\clearpage
\section*{Supplementary Table 9: Regression accuracy per joint}\label{si:regr_joints}
{\footnotesize\setlength{\tabcolsep}{3pt}\setlength{\LTleft}{0pt}\setlength{\LTright}{0pt}
\begin{longtable}{@{\extracolsep{\fill}}llrrrr@{}}
\toprule
\itshape Digit & \itshape Joint & \itshape $n_{\rho}$ & \itshape NMAE (\%) & \itshape $\rho$ & \itshape MAE ($^\circ$) \\
\midrule
\endfirsthead
\toprule
\itshape Digit & \itshape Joint & \itshape $n_{\rho}$ & \itshape NMAE (\%) & \itshape $\rho$ & \itshape MAE ($^\circ$) \\
\midrule
\endhead
\bottomrule
\endlastfoot
\multicolumn{6}{@{}l}{\bfseries Ridge}\\\addlinespace[1pt]
Thumb & CMC & 35 & 8.9 [6.8,11.4] & 0.68 [0.35,0.78] & 5.3 [4.0,6.8] \\
 & MCP & 35 & 8.7 [6.5,11.8] & 0.59 [0.31,0.72] & 4.3 [3.3,5.9] \\
 & IP & 35 & 8.4 [6.2,10.2] & 0.41 [0.24,0.52] & 6.5 [4.8,8.0] \\
\addlinespace[1pt]Index & MCP & 35 & 10.5 [8.8,16.6] & 0.58 [0.41,0.74] & 10.7 [9.0,17.0] \\
 & PIP & 35 & 8.1 [7.1,11.4] & 0.53 [0.32,0.71] & 8.5 [7.5,11.9] \\
 & DIP & 35 & 7.6 [6.1,10.7] & 0.46 [0.11,0.61] & 4.3 [3.5,6.1] \\
\addlinespace[1pt]Middle & MCP & 20 & 9.5 [7.4,13.0] & 0.72 [0.55,0.76] & 8.0 [6.2,10.9] \\
 & PIP & 20 & 9.7 [7.0,12.8] & 0.74 [0.64,0.78] & 9.8 [7.0,12.8] \\
 & DIP & 20 & 7.3 [5.8,9.8] & 0.62 [0.47,0.72] & 4.4 [3.5,6.0] \\
\addlinespace[1pt]Ring & MCP & 15 & 8.3 [6.5,12.0] & 0.65 [0.40,0.75] & 6.7 [5.2,9.6] \\
 & PIP & 15 & 8.1 [6.1,13.3] & 0.69 [0.37,0.74] & 8.2 [6.1,13.5] \\
 & DIP & 15 & 6.3 [5.4,9.9] & 0.51 [0.29,0.66] & 3.7 [3.2,5.9] \\
\addlinespace[1pt]Little & MCP & 10 & 9.3 [6.6,13.2] & 0.65 [0.30,0.77] & 9.4 [6.7,13.3] \\
 & PIP & 10 & 8.7 [6.3,13.4] & 0.62 [0.22,0.68] & 8.9 [6.4,13.7] \\
 & DIP & 10 & 6.9 [5.5,10.0] & 0.35 [0.03,0.49] & 4.1 [3.3,5.9] \\
\addlinespace[1pt]\multicolumn{2}{@{}l}{\textbf{All joints}} & 60 & \textbf{8.8 [8.0,10.9]} & \textbf{0.37 [0.18,0.65]} & \textbf{7.2 [6.5,8.9]} \\
\multicolumn{6}{@{}l}{\bfseries MLP}\\\addlinespace[1pt]
Thumb & CMC & 35 & 7.1 [4.3,10.2] & 0.82 [0.70,0.86] & 4.2 [2.6,6.2] \\
 & MCP & 35 & 6.3 [4.2,10.0] & 0.78 [0.72,0.83] & 3.1 [2.1,4.9] \\
 & IP & 35 & 5.3 [3.7,8.7] & 0.66 [0.55,0.72] & 4.1 [2.9,6.9] \\
\addlinespace[1pt]Index & MCP & 35 & 9.7 [6.5,11.7] & 0.78 [0.53,0.83] & 9.9 [6.6,11.9] \\
 & PIP & 35 & 6.0 [3.8,8.7] & 0.73 [0.48,0.81] & 6.3 [4.0,9.1] \\
 & DIP & 35 & 5.6 [3.8,8.6] & 0.64 [0.41,0.74] & 3.2 [2.1,4.9] \\
\addlinespace[1pt]Middle & MCP & 20 & 6.5 [4.6,10.9] & 0.79 [0.73,0.87] & 5.5 [3.8,9.1] \\
 & PIP & 20 & 5.6 [3.0,10.8] & 0.81 [0.71,0.83] & 5.6 [3.0,10.8] \\
 & DIP & 20 & 4.8 [3.1,8.4] & 0.71 [0.64,0.77] & 2.9 [1.9,5.0] \\
\addlinespace[1pt]Ring & MCP & 15 & 5.5 [4.1,10.5] & 0.80 [0.58,0.83] & 4.4 [3.3,8.4] \\
 & PIP & 15 & 5.3 [3.3,10.1] & 0.78 [0.55,0.81] & 5.3 [3.4,10.2] \\
 & DIP & 15 & 4.0 [3.0,8.1] & 0.58 [0.46,0.71] & 2.3 [1.8,4.8] \\
\addlinespace[1pt]Little & MCP & 10 & 5.5 [3.6,9.9] & 0.72 [0.55,0.83] & 5.5 [3.7,9.9] \\
 & PIP & 10 & 4.4 [2.8,8.0] & 0.65 [0.55,0.77] & 4.5 [2.9,8.2] \\
 & DIP & 10 & 5.4 [3.6,7.4] & 0.47 [0.15,0.68] & 3.2 [2.2,4.4] \\
\addlinespace[1pt]\multicolumn{2}{@{}l}{\textbf{All joints}} & 60 & \textbf{6.8 [5.2,8.5]} & \textbf{0.67 [0.39,0.77]} & \textbf{5.5 [4.1,6.8]} \\
\multicolumn{6}{@{}l}{\bfseries GRU %(1,000~ms past context)
}\\\addlinespace[1pt]
Thumb & CMC & 35 & 6.4 [3.9,8.4] & 0.87 [0.73,0.91] & 3.8 [2.4,5.0] \\
 & MCP & 35 & 5.2 [3.1,7.7] & 0.86 [0.69,0.90] & 2.6 [1.6,3.8] \\
 & IP & 35 & 4.6 [3.5,8.0] & 0.72 [0.55,0.81] & 3.6 [2.7,6.1] \\
\addlinespace[1pt]Index & MCP & 35 & 6.4 [3.6,9.5] & 0.86 [0.68,0.90] & 6.5 [3.7,9.7] \\
 & PIP & 35 & 3.8 [2.1,6.9] & 0.77 [0.71,0.89] & 4.0 [2.2,7.2] \\
 & DIP & 35 & 3.6 [2.8,6.9] & 0.71 [0.45,0.84] & 2.0 [1.6,3.9] \\
\addlinespace[1pt]Middle & MCP & 20 & 5.4 [3.9,7.4] & 0.88 [0.77,0.91] & 4.5 [3.2,6.2] \\
 & PIP & 20 & 4.2 [2.3,8.5] & 0.86 [0.76,0.90] & 4.3 [2.3,8.5] \\
 & DIP & 20 & 4.0 [2.2,6.7] & 0.80 [0.73,0.82] & 2.4 [1.3,4.1] \\
\addlinespace[1pt]Ring & MCP & 15 & 5.1 [3.1,7.9] & 0.86 [0.74,0.90] & 4.1 [2.5,6.4] \\
 & PIP & 15 & 4.1 [2.2,8.5] & 0.84 [0.67,0.89] & 4.1 [2.3,8.7] \\
 & DIP & 15 & 3.4 [2.4,7.0] & 0.72 [0.57,0.84] & 2.0 [1.4,4.1] \\
\addlinespace[1pt]Little & MCP & 10 & 3.6 [2.7,6.4] & 0.88 [0.74,0.90] & 3.6 [2.7,6.4] \\
 & PIP & 10 & 3.6 [2.2,5.4] & 0.84 [0.61,0.89] & 3.7 [2.2,5.5] \\
 & DIP & 10 & 4.3 [3.2,6.8] & 0.37 [0.29,0.79] & 2.6 [1.9,4.0] \\
\addlinespace[1pt]\multicolumn{2}{@{}l}{\textbf{All joints}} & 60 & \textbf{5.0 [3.9,6.5]} & \textbf{0.74 [0.54,0.84]} & \textbf{4.0 [3.1,5.4]} \\
\multicolumn{6}{@{}l}{\bfseries BiGRU %(1,062.5~ms past and 500~ms future context)
}\\\addlinespace[1pt]
Thumb & CMC & 35 & 6.1 [3.7,9.2] & 0.87 [0.72,0.93] & 3.7 [2.2,5.5] \\
 & MCP & 35 & 5.5 [3.1,7.5] & 0.87 [0.75,0.90] & 2.7 [1.5,3.7] \\
 & IP & 35 & 4.3 [3.2,8.0] & 0.78 [0.62,0.83] & 3.4 [2.4,6.3] \\
\addlinespace[1pt]Index & MCP & 35 & 6.1 [4.3,9.6] & 0.85 [0.76,0.92] & 6.1 [4.4,9.9] \\
 & PIP & 35 & 4.1 [2.2,6.8] & 0.84 [0.73,0.90] & 4.3 [2.3,7.2] \\
 & DIP & 35 & 4.2 [3.1,7.1] & 0.75 [0.54,0.82] & 2.4 [1.8,4.0] \\
\addlinespace[1pt]Middle & MCP & 20 & 5.0 [3.9,7.3] & 0.92 [0.85,0.93] & 4.2 [3.3,6.1] \\
 & PIP & 20 & 3.9 [2.3,8.1] & 0.89 [0.87,0.93] & 3.9 [2.3,8.1] \\
 & DIP & 20 & 4.1 [2.2,6.8] & 0.82 [0.73,0.88] & 2.5 [1.3,4.0] \\
\addlinespace[1pt]Ring & MCP & 15 & 4.9 [2.8,8.2] & 0.85 [0.72,0.92] & 3.9 [2.2,6.6] \\
 & PIP & 15 & 4.1 [2.1,7.6] & 0.88 [0.63,0.93] & 4.2 [2.1,7.7] \\
 & DIP & 15 & 3.5 [2.2,7.0] & 0.77 [0.52,0.86] & 2.0 [1.3,4.1] \\
\addlinespace[1pt]Little & MCP & 10 & 3.4 [2.3,6.4] & 0.91 [0.69,0.93] & 3.4 [2.3,6.4] \\
 & PIP & 10 & 3.1 [2.1,6.2] & 0.92 [0.61,0.93] & 3.1 [2.1,6.4] \\
 & DIP & 10 & 4.4 [3.3,6.7] & 0.60 [0.43,0.84] & 2.6 [1.9,3.9] \\
\addlinespace[1pt]\multicolumn{2}{@{}l}{\textbf{All joints}} & 60 & \textbf{5.3 [4.0,6.4]} & \textbf{0.78 [0.62,0.87]} & \textbf{4.2 [3.3,5.1]} \\
\end{longtable}}
Metrics for participant s04, for each of the 15 joints of each finger and for the four models (Ridge, MLP, GRU with 1,000~ms of past context, and BiGRU with 1,062.5~ms of past and 500~ms of future context). MAE and NMAE are computed on 60 held-out repetitions (5 for each gesture), while $\rho$ only on $n_{\rho}$ repetitions in which the performed gesture actually moves that joint, since it is undefined when the joint remains still. NMAE and MAE are also reported as average over the 15 joints, while $\rho$ is obtained as the Fisher $z$-mean over the joints moved in that repetition, before taking the median across repetitions. Values are reported as median [Q1, Q3]. 

\clearpage
\section*{Supplementary Table 10: BiGRU regression performance per digit.}\label{si:regr_digit}
{\footnotesize\setlength{\tabcolsep}{4pt}\setlength{\LTleft}{0pt}\setlength{\LTright}{0pt}\setlength{\LTcapwidth}{\linewidth}
\begin{longtable}{@{\extracolsep{\fill}}lrrr@{}}
\toprule
\itshape Digit & \itshape $n_{\rho}$ & \itshape NMAE (\%) & \itshape $\rho$ \\
\midrule
\endfirsthead
\toprule
\itshape Digit & \itshape $n_{\rho}$ & \itshape NMAE (\%) & \itshape $\rho$ \\
\midrule
\endhead
\bottomrule
\endlastfoot
Thumb & 35 & 5.0 [3.4, 8.1] & 0.84 [0.71, 0.89] \\
Index & 35 & 5.4 [3.5, 7.9] & 0.80 [0.71, 0.90] \\
Middle & 20 & 4.6 [3.0, 7.6] & 0.88 [0.83, 0.92] \\
Ring & 15 & 4.6 [2.8, 7.2] & 0.85 [0.62, 0.91] \\
Little & 10 & 3.8 [2.7, 6.1] & 0.85 [0.63, 0.91] \\
\end{longtable}}
Metrics for participant s04, averaged over the joints of each digit. NMAE is computed on 60 held-out repetitions, while $\rho$ only on $n_{\rho}$ repetitions in which the performed gesture moves that joint.

\clearpage
\section*{Supplementary Table 11: Classifier hyperparameters}\label{si:class_hyper}
{\footnotesize\setlength{\tabcolsep}{4pt}\setlength{\LTleft}{0pt}\setlength{\LTright}{0pt}\setlength{\LTcapwidth}{\linewidth}
\begin{longtable}{@{\extracolsep{\fill}}p{24mm}p{48mm}p{80mm}@{}}
\toprule
\itshape Model & \itshape Hyperparameter & \itshape Value \\
\midrule
\endfirsthead
\toprule
\itshape Model & \itshape Hyperparameter & \itshape Value \\
\midrule
\endhead
\bottomrule
\endlastfoot
All classifiers & Input & 11 features per channel, single windows (250 or 500~ms, 0\% or 75\% overlap) \\
 & Test split & leave-one-repetition-out, 5 folds \\
 & Feature preprocessing & constant features removed; $\log(x+10^{-6})$ of non-negative features with skewness $>2$; standardisation; all fitted on the training repetitions \\
 & Temporal smoothing & none; per-repetition prediction by majority vote over windows \\
\midrule
LDA & Solver & eigenvalue decomposition \\
 & Shrinkage & automatic (Ledoit--Wolf) \\
\midrule
MLR & Loss & multinomial cross-entropy \\
 & Solver & L-BFGS, at most 5,000 iterations \\
 & Regularisation & L2, $C=1$ \\
 & Class weights & balanced \\
\midrule
RF & Trees & 100 \\
 & Features per split & square root of the number of features \\
 & Tree size & fully grown (minimum 2 samples to split, 1 per leaf) \\
 & Split criterion, sampling & Gini impurity, bootstrap samples \\
 & Class weights & balanced \\
\midrule
MLP & Hidden layers, units, activation & 1, 64, GELU, with batch normalisation \\
 & Dropout & 0.2 \\
 & Loss & class-weighted cross-entropy \\
 & Optimiser & AdamW, learning rate $10^{-3}$ (constant), weight decay $10^{-4}$ \\
 & Batch size & 64 (incomplete last batch dropped) \\
 & Selection split & leave-one-repetition-out within the 4 training repetitions \\
 & Early stopping & validation loss, patience 15 epochs, at most 300 epochs \\
 & Training epochs & mean of the 4 inner stopping epochs, then refitted on the 4 training repetitions \\
\end{longtable}}
% E HYPERPARAMETERS
All values were fixed before the analysis; only the number of MLP training epochs was set on the training repetitions. LDA, linear discriminant analysis; MLR, multinomial logistic regression; MLP, multilayer perceptron; RF, random forest.

\clearpage
\section*{Supplementary Table 12: Regression model hyperparameters}\label{si:regr_hyper}
{\footnotesize\setlength{\tabcolsep}{4pt}\setlength{\LTleft}{0pt}\setlength{\LTright}{0pt}\setlength{\LTcapwidth}{\linewidth}
\begin{longtable}{@{\extracolsep{\fill}}p{20mm}p{45mm}p{87mm}@{}}
\toprule
\itshape Model & \itshape Hyperparameter & \itshape Value \\
\midrule
\endfirsthead
\toprule
\itshape Model & \itshape Hyperparameter & \itshape Value \\
\midrule
\endhead
\bottomrule
\endlastfoot
All models & Input & 11 features per electrode, 250~ms windows, 75\% overlap \\
 & Test split & leave-one-repetition-out, 5 folds \\
 & Selection split & leave-one-repetition-out within the 4 training repetitions \\
 & Targets & 15 joint angles, scaled to 0--1 \\
\midrule
Ridge & Regularisation strength $\alpha$ & tuned per fold (Optuna, 25 trials, log-uniform $10^{-2}$--$10^{5}$, objective validation NMAE) \\
 & Intercept & fitted \\
\midrule
MLP & Hidden layers, units, activation & 1, 64, GELU \\
 & Dropout & 0.2 \\
 & Loss & mean squared error \\
 & Optimiser & AdamW, learning rate $10^{-3}$, weight decay $10^{-4}$ \\
 & Batch size & 128 \\
 & Maximum epochs & 200 \\
 & Early stopping & patience 25 epochs, minimum improvement $10^{-4}$ (validation NMAE) \\
 & Gradient clipping (norm) & 1.0 \\
\midrule
GRU & Context & 16 windows, the current one included (1,000~ms) \\
 & Architecture & linear projection to 64 units (GELU, dropout 0.2), 1 GRU layer of 64 units, linear output \\
 & Loss & mean squared error on the second half of each training crop (windows 9--16); the last window at test \\
 & Optimiser & AdamW, learning rate $10^{-3}$, weight decay $10^{-4}$ \\
 & Training & 1,024 windows per step; evaluation every 200 steps; at most 100 evaluations (20,000 steps) \\
 & Early stopping & patience 20 evaluations, minimum improvement $10^{-4}$ (validation NMAE) \\
 & Gradient clipping (norm) & 1.0 \\
\midrule
BiGRU & Context & the current, 16 past and 8 future windows (500~ms of future) \\
 & Loss & as GRU, on the second half of the past windows (windows 9--17 of 25) \\
 & Training & 60 crops of 25 windows per step (1,500 windows); otherwise as GRU \\
 & Architecture, optimiser, early stopping, clipping & as GRU, with a bidirectional GRU layer \\
\end{longtable}}

Ridge, ridge regression; MLP, multilayer perceptron; GRU, gated recurrent unit; BiGRU, bidirectional GRU. Windows, 250~ms with 75\% overlap (one every 62.5~ms).

\clearpage
\section*{Supplementary Figure 1: t-SNE plots for representative subjects}\label{si:fig_tsne}
\begin{figure}[!htbp]
    \centering
    \includegraphics[width=1\linewidth]{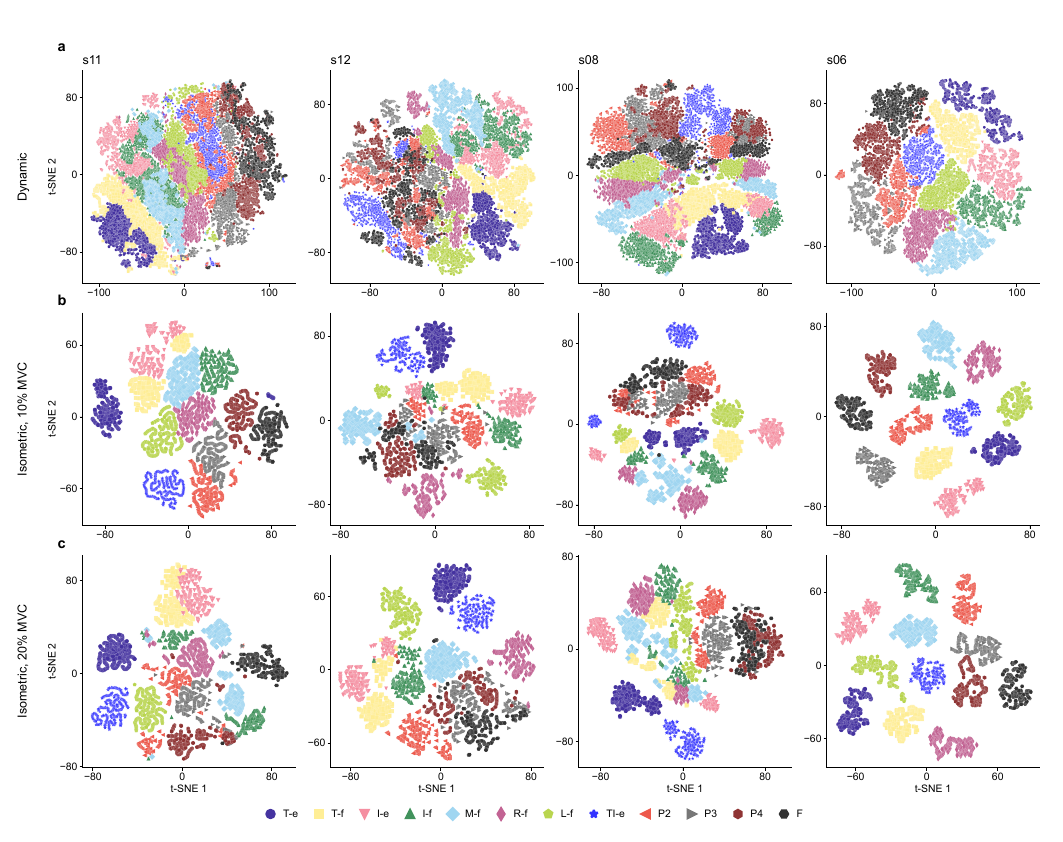}
\end{figure}
t-SNE projections of the HD-sEMG features of single windows for representative participants for dynamic gestures (a), and isometric gestures at 10\% MVC (b) and 20\% MVC (c). Subjects were selected by window-wise classification accuracy, averaged over classifiers and window configurations: subject 11 is the lowest (s11), subject 12 is the first quartile (s12), subject 8 is the median (s08), and subject 6 is the third quartile (s06). The participant with the highest accuracy (s01) is shown in Fig.~4c of the main text. Colour and marker indicate gesture, abbreviated as in Fig.~3b of the main text.

\clearpage
\section*{Supplementary Figure 2: Regression performance for the 12 gestures}\label{si:fig_regr_gestures}
\begin{figure}[!htbp]
    \centering
    \includegraphics[width=1\linewidth]{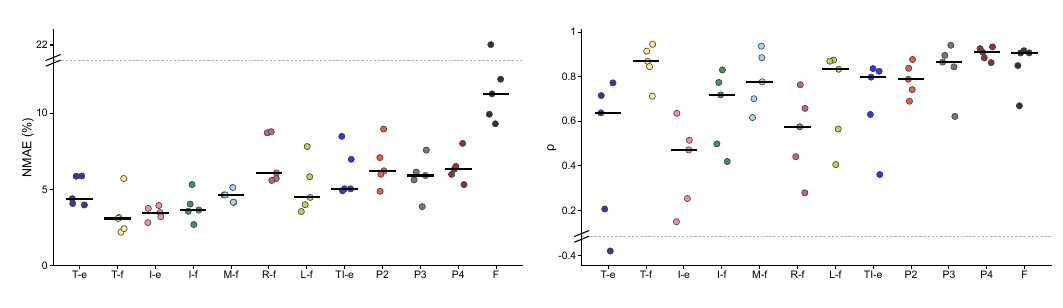}
\end{figure}
BiGRU predictions for participant s04, evaluated on the five test repetitions for each gesture. 
Normalised mean absolute error (NMAE, left) is computed over the 15 joints, while Pearson's correlation coefficient ($\rho$, right) is computed over the joints moved by each gesture. Each test repetition is indicated by a dot, and black bars indicate median values. Gestures are abbreviated as in Fig. 3b of the main text. The y-axes are broken to show one outlying value in each panel.

\clearpage
\phantomsection\label{si:refs}